\documentclass[twocolumn]{aastex701}
\usepackage{amsmath}
\usepackage{comment}
\usepackage{CJKutf8}
\graphicspath{{./}{figures/}}

\newcommand{\total}{105~} 
\newcommand{\unflagged}{80~}
\newcommand{\flagged}{25~} 

\newcommand{\nons}{46~} 

\newcommand{\unite}{\texttt{unite}~}
\newcommand{\nii}{[N~\textsc{ii}]}
\newcommand{\oiii}{[O~\textsc{iii}]}
\newcommand{\siii}{[S~\textsc{iii}]}
\newcommand{\sii}{[S~\textsc{ii}]}
\newcommand{\hei}{He~\textsc{i}~}
\newcommand{\fps}{$f_{\rm ps}$~}
\newcommand{\sersic}{S\'{e}rsic}
\newcommand{\halpha}{H$\alpha$}

\defcitealias{Hviding2025}{H25}

\begin{document}
\title{Beyond Little Red Dots: a RUBIES Census of Broad-line AGN at $3<z<9$}

\author[0000-0003-0660-9776]{Helena Treiber}

\altaffiliation{NSF Graduate Research Fellow}
\affiliation{Department of Astrophysical Sciences, Princeton University, 4 Ivy Lane, Princeton, NJ 08544, USA}
\email{lena.treiber@princeton.edu}

\author[0000-0002-5612-3427]{Jenny E. Greene}
\affiliation{Department of Astrophysical Sciences, Princeton University, 4 Ivy Lane, Princeton, NJ 08544, USA}
\email{jgreene@astro.princeton.edu}

\author[orcid=0000-0003-4075-7393]{David J. Setton}\thanks{NHFP Hubble Fellow}
\email{davidsetton@jhu.edu}
\affiliation{The William H. Miller III Department of Physics and Astronomy, The Johns Hopkins University, Baltimore, MD 21218, USA}

\author[orcid=0000-0002-4684-9005]{Raphael E.\ Hviding}
\email{hviding@mpia.de}
\affiliation{Max-Planck-Institut f{\"u}r Astronomie, K{\"o}nigstuhl 17, D-69117, Heidelberg, Germany}

\author[orcid=0000-0002-2380-9801]{Anna de Graaff}
\email{degraaff@mpia.de}
\affiliation{Max-Planck-Institut f{\"u}r Astronomie, K{\"o}nigstuhl 17, D-69117, Heidelberg, Germany}

\author[0000-0003-2680-005X]{Gabriel Brammer}
\email{gabriel.brammer@nbi.ku.dk}
\affiliation{Cosmic Dawn Center (DAWN), Niels Bohr Institute, University of Copenhagen, Jagtvej 128, K{\o}benhavn N, DK-2200, Denmark}

\author[0000-0001-8367-6265]{Tim B. Miller}
\email{timothy.miller@northwestern.edu}
\affiliation{Center for Interdisciplinary Exploration and Research in Astrophysics (CIERA) and Department of Physics \& Astronomy, Northwestern University, IL 60201, USA}

\author[0000-0001-5063-8254]{Rachel Bezanson}
\email{rachel.bezanson@pitt.edu}
\affiliation{Department of Physics \& Astronomy and PITT PACC, University of Pittsburgh, Pittsburgh, PA 15260, USA}

\author[0000-0001-7151-009X]{Nikko J. Cleri}
\email{cleri@psu.edu}
\affiliation{Department of Astronomy \& Astrophysics, The Pennsylvania State University, University Park, PA 16802, USA}
\affiliation{Institute for Computational \& Data Sciences, The Pennsylvania State University, University Park, PA 16802, USA}
\affiliation{Institute for Gravitation and the Cosmos, The Pennsylvania State University, University Park, PA 16802, USA}

\author[0000-0003-4700-663X]{Andy D. Goulding}
\affiliation{Department of Astrophysical Sciences, Princeton University, 4 Ivy Lane, Princeton, NJ 08544, USA}
\email{goulding@astro.princeton.edu}

\author[0000-0002-3301-3321]{Michaela Hirschmann}
\email{michaela.hirschmann@epfl.ch}
\affiliation{Institute of Physics, GalSpec laboratory, EPFL, Observatory of Sauverny, Chemin Pegasi 51, 1290 Versoix, Switzerland}

\author[0000-0002-2057-5376]{Ivo Labbe}
\email{ilabbe@swin.edu.au}
\affiliation{Centre for Astrophysics and Supercomputing, Swinburne University of Technology, Melbourne, VIC 3122, Australia}

\author[0000-0001-6755-1315]{Joel Leja}
\email{joel.leja@psu.edu}
\affiliation{Department of Astronomy \& Astrophysics, The Pennsylvania State University, University Park, PA 16802, USA}
\affiliation{Institute for Computational \& Data Sciences, The Pennsylvania State University, University Park, PA 16802, USA}
\affiliation{Institute for Gravitation and the Cosmos, The Pennsylvania State University, University Park, PA 16802, USA}

\author[0000-0002-0463-9528]{Yilun Ma (\begin{CJK*}{UTF8}{gbsn}马逸伦\end{CJK*})}
\affiliation{Department of Astrophysical Sciences, Princeton University, 4 Ivy Lane, Princeton, NJ 08544, USA}
\email{yilun@princeton.edu}

\author[0000-0003-2871-127X]{Jorryt Matthee}
\email{jorryt.matthee@ist.ac.at}
\affiliation{Institute of Science and Technology Austria (ISTA), Am Campus 1, 3400 Klosterneuburg, Austria}

\author[0000-0002-2446-8770]{Ian McConachie}
\affiliation{Department of Astronomy, University of Wisconsin-Madison, 475 N. Charter St., Madison, WI 53706 USA}
\email{ian.mcconachie@wisc.edu}

\author[0000-0003-3997-5705]{Rohan P. Naidu}
\affiliation{Institute for Astronomy, University of Hawai'i, 2680 Woodlawn Drive, Honolulu, HI 96822, USA}
\email{rohan.naidu@hawaii.edu}

\author[0000-0001-5851-6649]{Pascal A. Oesch}
\affiliation{Department of Astronomy, University of Geneva, Chemin Pegasi 51, 1290 Versoix, Switzerland}
\affiliation{Cosmic Dawn Center (DAWN), Niels Bohr Institute, University of Copenhagen, Jagtvej 128, K{\o}benhavn N, DK-2200, Denmark} 
\email{pascal.oesch@unige.ch}

\author[0000-0002-6807-9611]{Rana Osman}
\affiliation{Department of Astrophysical Sciences, Princeton University, 4 Ivy Lane, Princeton, NJ 08544, USA}
\email{ro7932@princeton.edu}

\author[0000-0001-6454-1699]{Yunchong Zhang} 
\affiliation{Department of Physics \& Astronomy and PITT PACC, University of Pittsburgh, Pittsburgh, PA 15260, USA}
\email{yuz369@pitt.edu}

\begin{abstract}
JWST has extended black hole demographics at $z>3$ to faint broad-line AGN, but these samples are dominated by little red dots (LRDs), whose nature remains debated.
How common are more typical broad-line AGN, and how does each population evolve?
We present \total broad-line AGN at $z>3.1$ from RUBIES. Combining its simple targeting function with injection--recovery tests, we measure completeness-corrected luminosity functions and LRD fractions over $3.1<z<7.3$.
Our inclusive LRD selection recovers nearly all sources that published LRD selections would identify, leaving a clean sample of \nons non-LRD broad-line AGN.
At broad \halpha\ luminosities of ${\sim}2\times10^{42}$--$10^{44}\,{\rm erg\,s^{-1}}$, half ($54\%\pm9\%$) of broad-line AGN are compact, and nearly all of these are LRDs. Thus, if LRDs are obscured compact blue AGN, the obscuring material must cover $\gtrsim75\%$ of sightlines.
Quasars and galaxies grow more abundant from $z\sim7$ to $z\sim3$, but these broad-line AGN do not: the non-LRD density stays flat, and LRDs are 2.6 times more abundant at $4.6<z<7.3$ than at $3.1<z<4.6$ (${\sim}2\sigma$).
Even after removing LRDs from the broad-line sample, the number density is $\sim$1 dex higher than extrapolated UV-selected quasar luminosity functions. However, it is comparable to the number density of MIRI-selected AGN in the narrow range of luminosity overlap, with potentially striking implications for the obscured fraction at moderate luminosity.
These measurements are critical to understanding how LRDs relate to other broad-line AGN and offer a benchmark for models of early black hole growth.
\end{abstract}
\section{Introduction}
\label{sec:intro}

Locally, correlations between supermassive black hole (SMBH) and host galaxy properties suggest that SMBHs play an important role in galaxy evolution, despite their relatively limited gravitational spheres of influence \citep[e.g.,][]{Kormendy1995,Richstone1998,Ho2008,Heckman2014,Kormendy2013}. 
However, it remains unclear how these SMBHs formed in the first place, and how they subsequently coevolved with their host galaxies. Distinguishing between seeding channels, and the growth histories they imply \citep[e.g.,][]{Volonteri2016,Dayal2019,Greene2020,Inayoshi2020,Bhowmick2022,Li2023,Zhang2023}, requires measuring not just whether high-redshift AGN exist, but how abundant they are, their masses, what fraction of galaxies host them, and how those numbers evolve to the present.

Before JWST, the $z > 3$ AGN census relied on rest-UV color selection of luminous quasars over wide fields, reaching its faint end with HSC \citep{Akiyama2018,Matsuoka2018,Niida2020} and summarized in quasar luminosity function compilations across $3 < z < 6$ \citep{Kulkarni2019,Fan2023}. This approach is efficient at $M_{1450} \lesssim -22$ but breaks down at moderate luminosity. The required point-source criterion fails when the host is no longer negligible, purity drops (leaving the $z \sim 5$--$6$ faint-end slope uncertain by an order of magnitude; \citealt{Giallongo2015,Parsa2018}), and reddened sources are entirely missed. X-ray surveys remain too shallow to compensate \citep{Vito2018}.

With the advent of JWST \citep{Gardner2023}, 
the selection of sources with broad Balmer emission
has identified large samples of high-redshift AGN \citep{Harikane2023,Kocevski2023,Maiolino2024,Lin2024,Taylor2025,Hviding2025,Fei2025,Baccus2025,Juodzbalis2025,Zhuang2025}.  
These samples, which are often red and host-dominated, reach the regime that UV selection misses. The resulting conclusions have often
been in conflict with pre-JWST expectations.
Perhaps the most striking of these surprises are the Little Red Dots (LRDs), an abundant population first identified in early JWST imaging \citep{Labbe2023,Greene2024,Kokorev2024,Matthee2024,Kocevski2025,Barro2026}. LRDs are puzzling in several respects: they are extremely red in the rest-optical yet blue in the rest-UV, giving rise to the characteristic ``V-shaped'' SED; they are remarkably compact, often consistent with a point source \citep[e.g.,][]{Furtak2023}; they exhibit high equivalent-width broad Balmer lines \citep{Hviding2025,deGraaff2026}; they are largely undetected in the X-ray \citep{Yue2024,Ananna2024}; and virial mass estimates place their black holes well above the local $M_{\rm BH}-M_*$ relation \citep{Furtak2024,Jones2025,Geris2026}. 
Together, these properties have been interpreted as evidence for a distinctive mode of SMBH growth, perhaps sustained by super-Eddington accretion of high-density gas \citep{Lambrides2024,deGraaff2025b,Inayoshi2025a,Liu2025,Naidu2025}. 
However, there is not yet consensus that SMBHs are required to power LRD emission \citep{Baggen2024,Chisholm2026,Zwick2026,Nandal2026} nor that the population is powered by a single mechanism \citep{PerezGonzalez2026}.

Whatever their physical nature, reliable population statistics for these JWST broad-line samples---number densities, active fractions, LRD fractions---have not yet been possible, because their selection was rarely designed to be quantified in the first place.
The galaxies with spectroscopic observations are generally not representative of the underlying photometric population, and the selection functions that produced them are too complex to invert. 
Grism-based searches are a notable exception, since their line-flux-limited selection over a contiguous volume is straightforward to characterize \citep{Matthee2024,Sun2025,Lin2024,Lin2026}, but each filter samples a narrow redshift window and the resulting samples are small, shallow, and less sensitive to the continuum than targeted multi-object spectroscopy.

In this paper, we present a broad-line selected sample in RUBIES \citep{deGraaff2025}, extending that of \citet{Hviding2025} by loosening the broad-line FWHM threshold in both directions and adding rest-NIR lines to the fits. 
RUBIES employed a simple, quantifiable procedure to select spectroscopic targets in the Extended Groth Strip (EGS) and Ultra Deep Survey (UDS) fields, based principally on F444W magnitude, F150W$-$F444W color, and photometric redshift, with every source's priority class and weight recorded in the parent catalog \citep{deGraaff2025}.
The selection can therefore be inverted. Combined with an empirical characterization of our own broad-line selection, this invertibility allows us to present completeness-corrected luminosity functions and other population statistics. 
Because of the extensive multi-wavelength coverage in these fields, the sample is also particularly well positioned for analysis of host galaxy properties and for empirical constraints on the effectiveness of other AGN selection methods at high redshift; we present these analyses in a companion paper (Treiber et al., in prep.), hereafter Paper II.

Our goal is a systematic completeness-corrected separation of LRDs from the rest of the broad-line population at $z>3.1$. Since we do not yet know whether LRDs are powered by accreting SMBHs, or how they relate to more typical broad-line AGN, we treat the two as separate sub-populations and measure luminosity functions, number densities, and redshift evolution for each. Throughout, we use ``broad-line AGN'' (BLAGN) for every source in our broad-line sample, whether or not it is an LRD; ``non-LRDs'' for BLAGN outside our LRD selection; and ``active fraction'' for the fraction of galaxies above a given UV luminosity that host a BLAGN above our \halpha\ luminosity floor (Section~\ref{sec:active_fraction_z}).
Motivated by our goal, we perform a deliberately inclusive LRD selection within the broad-line sample, designed to approximate the union of literature LRD criteria. The complement of this selection is therefore a pure sample of objects that would not be considered LRDs by literature definitions, although it may still contain LRDs whose light is diluted by their hosts \citep[e.g.,][]{Sun2026}. We test each LRD fraction against the spectroscopically pure \citetalias{Hviding2025} and \citet{deGraaff2026} selections and the photometric \citet{Kocevski2025} criteria applied to the same sample. 
There may well be continuity across the full broad-line sample, but this selection provides a well-defined starting point for asking what remains once LRDs are aggressively removed, how these non-LRD $z>3.1$ BLAGN compare to expectations for ordinary AGN, and how the LRD population itself evolves.

This paper is organized as follows. In Section \ref{sec:data}, we describe the RUBIES spectroscopy and the corresponding JWST photometry and morphological decomposition. Section \ref{sec:bl-fitting} presents our broad-line fitting approach and the resulting broad-line sample. In Section \ref{sec:lrd-selection}, we construct our inclusive LRD selection. Section \ref{sec:lf} presents the RUBIES and broad-line selection functions and the resulting completeness-corrected luminosity functions, LRD fractions, and active fractions. We discuss redshift evolution and compare to the broader AGN census in Section \ref{sec:discussion}, and summarize in Section \ref{sec:conclusions}.
Throughout, we assume the \citet{Planck2020} cosmology.

\section{Data}
\label{sec:data}
RUBIES (GO-4233; PIs: de Graaff \& Brammer) is a Cycle 2 JWST spectroscopic survey covering $\sim150\,\rm arcmin^2$ in the UDS and EGS fields. The survey has a simple selection function, defined using a three-dimensional parameter space constructed from public JWST/NIRCam Cycle 1 imaging. \citet{deGraaff2025} detail the parent catalogs, the selection and observing strategy, and the data reduction; we summarize the aspects most relevant to this work below. As we describe in Section \ref{sec:photometry}, the UDS and EGS fields benefit from extensive multi-wavelength coverage, yielding exquisite photometric redshifts and well-sampled SEDs. 

\subsection{Photometry}
\label{sec:photometry}
The UDS and EGS fields have extensive multi-wavelength data, including 
from CANDELS and 3D-HST \citep{Grogin2011,Koekemoer2011,Brammer2012,Skelton2014}, making them prime targets for further analysis with JWST.
Both fields have JWST/NIRCam imaging in eight filters: in UDS through PRIMER (GO-1837; PI: Dunlop), and in EGS through the combination of CEERS (GO-1345; PI: Finkelstein; \citealt{Finkelstein2025}) and GO-2234 (PI: Ba\~nados; Khusanova et al., in prep.). At $4\,\mu\rm m$, the $5\sigma$ point-source depth is $\sim$28.6 mag in both fields. Because of this similarity in depth and filter coverage, it is straightforward to combine UDS and EGS into a single, sufficiently homogeneous dataset for spectroscopic follow-up.

The imaging data, reduced with \texttt{grizli} \citep{Brammer2023,Valentino2023}, are publicly available through the DAWN JWST Archive\footnote{\url{https://dawn-cph.github.io/dja/}} (DJA). The RUBIES targeting used version 7.2 of the image mosaics and we use versions 7.2 (UDS) and 7.4 (EGS) for modeling galaxy morphologies (Section \ref{sec:morphology}).
Following \citetalias{Hviding2025}, we use the photometric catalog of \citet{Weibel2024}, which accounts for the wavelength dependence of the JWST point spread function (PSF).

The Cycle 4 program MINERVA \citep{Muzzin2025} extends the imaging coverage in these fields (and two others) with NIRCam medium-band imaging and two MIRI bands, F1280W and F1500W; the $5\sigma$ depth in F1280W is 23.9 mag. In UDS, MIRI coverage is also available in F770W and F1800W through PRIMER. In EGS, the MIRI EGS Galaxy and AGN survey (MEGA; GO-3794, PI: Kirkpatrick;
\citealt{Backhaus2025}) includes F770W, F1000W, F1500W, and F2100W imaging over
much of the CEERS footprint. We make use of the MIRI coverage in Paper II. 

\subsection{Spectroscopy}
\label{sec:spectroscopy}

RUBIES obtained NIRSpec multi-object spectroscopy using the micro-shutter assembly (MSA) across 12 pointings in UDS and six in EGS. 
Targets were assigned to priority classes. A few Priority 0 sources were used to decide between possible pointings. 
Two selections followed, red sources and bright high-redshift candidates, which were defined by cuts in color, magnitude, and photometric redshift together with visual inspection, and split into Priority 1 and Priority 2 tiers. The remaining sources form a census sample, ranked by a weight computed in a three-dimensional parameter space defined by F444W magnitude, F150W$-$F444W color, and photometric redshift. The weight decreases logarithmically with the local source density in this 3D space, so that rarer sources are more likely to be targeted (Section~\ref{sec:lf_rubies_selfunc}).

Photometric redshifts were computed with \texttt{eazy} \citep{Brammer2008}, 
and have an overall outlier fraction of $f_{\rm outlier}=0.06$, where an outlier is defined as $\Delta z/(1+z)>0.15$. 
The outlier fraction is several times higher for red sources, including LRDs; we show how this enters our completeness corrections in Section \ref{sec:lf_rubies_selfunc}.

In total, RUBIES targeted 4444 unique spectroscopic targets, achieving $>70\%$ completeness in the rarest regions of the 3D selection space. Approximately 3000 targets were observed with both PRISM/CLEAR ($0.6$--$5.5\,\mu\rm m$; $R\sim50$--$500$) and G395M/F290LP ($2.7$--$5.5\,\mu\rm m$; $R\sim1000$--$1500$), while the remaining targets were observed with G395M/F290LP only. 
For each disperser, the exposure time was 48 minutes.

We use spectra from version 4.4 of the DAWN JWST Archive (DJA) NIRSpec
release \citep{Brammer2025}, reduced with \texttt{msaexp}
\citep{Brammer2023} as described in \citet{Heintz2025} and
\citet{deGraaff2025}. 
The v4 reductions adopt updated flux-calibration reference files that extend the extraction to the red edge of the PRISM/CLEAR and G395M/F290LP disperser/filter throughput at $\sim5.5\,\mu$m. 

Spectroscopic redshifts were measured via \texttt{msaexp} template fitting, with each fit subsequently assigned a quality grade through visual inspection. 
Of the RUBIES targets, $\sim$2300 have a vetted redshift (i.e., $\texttt{grade}=3$). The remainder are mostly continuum-faint or single-line spectra and are therefore disproportionately G395M-only targets. Of the sources with vetted redshifts,  $\sim$750 are at $z<3.1$. Our parent sample therefore consists of 1551 sources with a vetted redshift at $z>3.1$.
Of these, 963 are in UDS and 588 are in EGS. From these we select the broad-line (BL) sample (Section~\ref{sec:sample_cuts}), and our population analysis uses its gold subset at $3.1<z<7.3$ (Section~\ref{sec:lf}).

\subsection{Morphological Decomposition} 
\label{sec:morphology}
Several parts of our analysis rest on separating compact, potentially AGN-dominated light from extended host emission. We therefore fit each source's NIRCam morphology with \texttt{pysersic} \citep{Pasha2023}, using a point source plus \sersic\ model. 
We define $f_{\rm ps}$ as the fraction of the total flux contained in the point-source component. 
Recent works have likewise done point-source plus \sersic\ decompositions for JWST BLAGN and LRDs \citep[e.g.,][]{Hviding2025,Rinaldi2025,deGraaff2026,Zhuang2026}. 

We use these fits in two ways. In Section \ref{sec:lrd-selection}, \fps at 5100\,\AA\ serves as our compactness criterion for the LRD selection. 
In Section \ref{sec:lf_lfs}, we use the point-source component for the rest-UV and rest-optical luminosities, so that the extended host component is excluded and the luminosities track our best estimate of the AGN continuum.
Because the rest-frame wavelength of interest falls at a different observed wavelength for every source, we interpolate the point-source photometry between two filters bracketing that observed wavelength, and adopt the F090W point-source flux directly when rest-frame 1450\,\AA\ falls blueward of it.
We propagate the uncertainty on the interpolated flux by Monte Carlo.

A handful of sources have more complex morphologies that are not well described by a point source plus
\sersic\ model; 
even for these, the derived quantities (point-source fraction, effective radius, and total
flux) remain physically meaningful.
Residual host contamination in the point-source
component is possible where the decomposition is poorly constrained, particularly in the rest-UV, where the point source is a smaller fraction of the light. 
The point-source fraction can also be overestimated because of unresolved host substructure near the nucleus \citep{Zhuang2026}.
We compare to
two alternative photometric approaches and test adding an additional \sersic\ in Appendix~\ref{app:decomposition}.

\section{BL Sample}
\label{sec:bl-fitting}

\begin{figure*}
    \centering
    \includegraphics[width=1\linewidth]{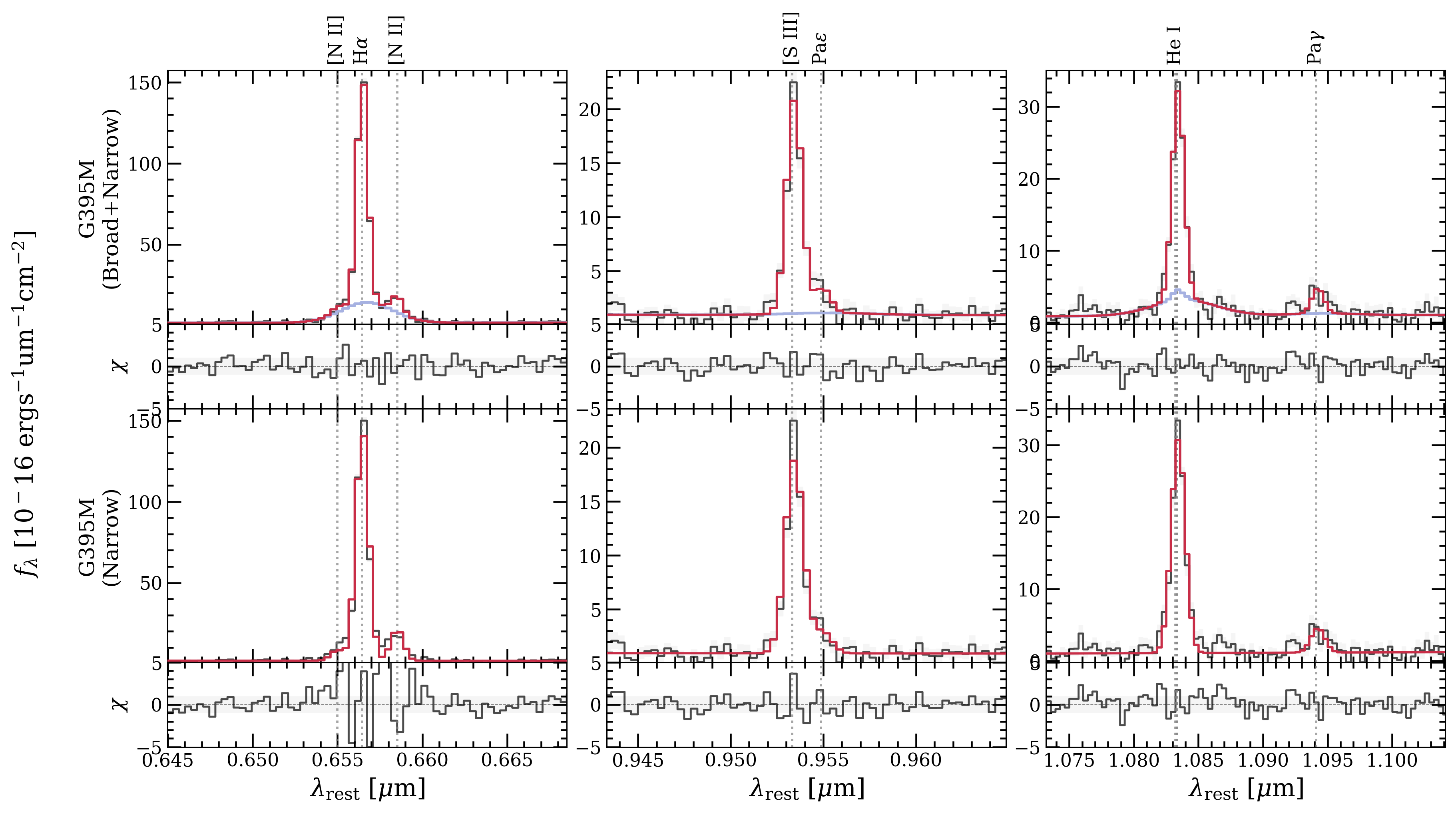}
    \caption{Example narrow-only (bottom) and narrow+broad (top) fits for a $z=3.8$ source in our (non-LRD) broad-line sample with a G395M spectrum and no PRISM. 
    Residual panels highlight the substantial fit improvement for the left and center panels when the broad component (purple, $\rm FWHM\sim 1600 \,km/s$) is introduced. The narrow+broad model is preferred by $\Delta{\rm WAIC}=335$, well above our threshold of 11.8, and the broad \halpha\ flux is detected at $17\sigma$.
    Additional lower-SNR NIR lines are included in the fit but not plotted here.}
    \label{fig:main_example}
\end{figure*}
To identify and characterize broad-line AGN (BLAGN) in our sample, we fit the PRISM and G395M spectra using a framework built on \unite \citep[][]{Hviding2025,unite}. 
\unite is a public Bayesian line-fitting package with native handling of the NIRSpec dispersion curves and line-spread functions.
It fits multiple dispersers simultaneously, consistently forward-modeling the line-spread function of each.
We adopt the core fitting machinery of \citetalias{Hviding2025} but introduce several modifications that allow us to push to broad-line detections with $\rm FWHM < 1200\,km/s$, and that increase our sensitivity at the low-redshift end of our sample, where \oiii\ falls outside the G395M grating coverage. 
Sections~\ref{sec:bl_fitting_continuum}--\ref{sec:bl_fitting_models} describe the fitting: the continuum and line model, our treatment of instrumental effects, the emission lines included and the motivation for our line list, how line parameters are tied across the spectrum, and the four models we fit to every source. Section \ref{sec:sample_cuts} then applies those fits, defining the cuts that yield our sample of \total broad-line AGN as well as the gold sample of 84 sources. Separately, comparing the broad and outflow models flags \flagged of the \total sources for which we cannot rule out an outflow origin for the broad component; we call these ``outflow-flagged'' and the other \unflagged ``unflagged.''
Appendix~\ref{app:bl_fits} shows additional example fits.

\subsection{Continuum and Line Modeling} \label{sec:bl_fitting_continuum}

When both PRISM and G395M spectra are available from the same mask, we fit them jointly. The continuum is modeled as a separate linear function in each fitting region, and we fit the continuum and lines simultaneously over a set of regions defined as $\pm 15{,}000\,\rm km/s$ around each line of interest, with overlapping regions merged into a single fitting window. We first use a preliminary linear fit in each region to set the scales of the continuum and line-flux priors. This fit excludes a $5000\,\rm km/s$-wide interval around every line of our line list (Section~\ref{sec:bl_fitting_lines}) that falls in the region. The final fit then jointly models the continuum and all lines together over the full region.

Unlike \citetalias{Hviding2025}, we do not apply error scaling within each region. In that approach, the pipeline uncertainties in each region are multiplied by $\sqrt{\chi^2_\nu}$ of the preliminary continuum fit, to correct for over- or underestimated uncertainties. We instead simply use the pipeline uncertainties. 
We find that this change prevents a small number of apparent false positive broad-line detections in our sample, while not causing any genuine broad-line sources to be excluded.

We use MCMC sampling using four chains of 500 warmup and 500 post-warmup samples each, implemented efficiently using \texttt{NumPyro} \citep{Phan2019}. 
This is generally more than is needed to constrain parameter uncertainties, but the additional samples reduce the Monte Carlo noise in the difference in the Widely Applicable Information Criterion \citep[WAIC,][]{Watanabe2010}, which is computed from the posterior samples and which we use to compare models (Section~\ref{sec:sample_cuts}).
Of the 119 sources passing our first four cuts (Table~\ref{tab:cut_flow}), all but one narrow+broad fit and all but two narrow-only fits have $\hat{R}<1.1$ for every parameter, where $\hat{R}$ compares the variance between chains to the variance within them, approaching unity when the chains have converged to the same distribution \citep{Gelman2013}. 
The effective sample size of the broad \halpha\ flux exceeds 400 in 95\% of fits.

\subsection{Instrumental Effects} \label{sec:bl_fitting_instrumental}

We account for line broadening due to the NIRSpec line-spread function (LSF) using the \texttt{msafit} point-source LSF curves \citep{deGraaff2024}. 
Because the true LSF for a given source and shutter configuration can differ
from the point-source curves, we include a multiplicative scale factor on the
resolving power, with a Gaussian prior
centered at 1.0 with a width of 0.1, truncated to 0.6--1.4. Marginalizing over
this nuisance parameter propagates the LSF uncertainty into the line widths, fluxes, and
model comparisons.
\unite also accounts for undersampling of the LSF by integrating the model over each detector pixel rather than evaluating it at pixel centers.

Following \citetalias{Hviding2025}, when jointly fitting PRISM and G395M spectra, we include two additional parameters to account
for disagreement between the two dispersers: (1) a single, wavelength-independent multiplicative factor on the G395M flux density relative to PRISM, with a Gaussian prior centered at 1.1 \citep{deGraaff2025} with a width of 0.2, truncated
at $\pm3\sigma$ (i.e., 0.5--1.7); and (2) a pixel offset for the PRISM wavelength solution,
with a uniform prior spanning $-0.7$ to $+0.7$ pixels.

\subsection{Emission Line List} \label{sec:bl_fitting_lines}

We fit the same core set of optical lines as \citetalias{Hviding2025} and as is standard in BLAGN selections: \oiii~$\lambda\lambda$5008.24, 4960.295 (fixed flux ratio of 2.98), H$\beta$~$\lambda$4862.68, H$\alpha$~$\lambda$6564.61, \nii~$\lambda\lambda$6585.27, 6549.86 (fixed flux ratio of 2.95), and \sii~$\lambda\lambda$6718.29, 6732.67.

In addition, we include several rest-NIR lines. We add \siii~$\lambda\lambda$9533.20, 9071.09, the \hei triplet ($\lambda\lambda\lambda$10832.057, 10833.217, 10833.306), Pa$\gamma$~$\lambda$10941.1, Pa$\epsilon$~$\lambda$9548.6, Pa$\delta$~$\lambda$10052.1, and Pa$\beta$~$\lambda$12821.6. These lines fall below the $5.5\,\mu$m red edge of our data only for the lower-redshift sources in our sample, from $z<5.1$ for \siii~$\lambda$9071 and $z<4.8$ for \siii~$\lambda$9533 and Pa$\epsilon$, to $z<4.5$ for Pa$\delta$, $z<4.0$ for \hei and Pa$\gamma$, and $z<3.3$ for Pa$\beta$. Where available, they provide additional leverage on the shared narrow and broad FWHMs (Section \ref{sec:bl_fitting_tying}).

\subsection{Tying of Line Parameters} \label{sec:bl_fitting_tying}

We tie parameters across lines based on the SNR of the RUBIES spectra and physical expectations for the narrow-line region (NLR) and broad-line region (BLR).

We assume a single shared FWHM for all narrow lines and a single shared FWHM for all broad lines. In general, any intrinsic differences in FWHM between different narrow (or different broad) lines are expected to be smaller than our fitting uncertainties. 
While LRDs may deviate from this expectation, they tend to have particularly broad, high-EW broad components, so their selection does not suffer from this constraint.

We allow the broad and narrow lines to be offset by up to $200\,\rm km/s$, and require this offset to be the same in every fitting region.
This tolerance reflects the expectation that BLR lines can show a systematic velocity offset relative to the NLR, due to gravitational redshift, inflows or outflows, or disk asymmetry in the BLR. 
To account for wavelength calibration uncertainty across the spectrum, rather than fitting a single narrow-line redshift we fit three independent narrow redshifts, one for each of three line groups: (1) \oiii\ and H$\beta$, (2) \halpha, \nii, and \sii, and (3) the rest-NIR lines. Each of these three redshifts is required to lie within 0.005 (i.e., 1.5--4 pixels)
of the systemic redshift, which we take to be the \texttt{msaexp} G395M redshift reported for that source in DJA.

We also require the ratio of broad-to-narrow flux to be shared across all lines.
This constraint forces the broad and narrow lines to share a Balmer decrement, despite evidence that the decrement is much more extreme in the broad components of LRDs.
Still, this shared ratio helps to stabilize the fits at low S/N, where the broad component in any individual line can be poorly constrained. We do not use the decrement or H$\beta$ measurements in this work.

\subsection{Model Variants} \label{sec:bl_fitting_models}
For every source we fit a narrow-only model and a narrow+broad model, and compare them to
determine whether a broad component is required. The broad component is restricted to
the permitted lines: because of the high densities in the BLR, virialized broad emission is
expected only in permitted lines, whereas gas driven by outflows should produce broader
emission in the forbidden lines as well. 

We therefore repeat both fits with an outflow component in all lines, such that there are four models per source.
We describe the specific comparisons and thresholds in Section \ref{sec:sample_cuts} and summarize them here. Each source falls into one of three cases. (i) If either model with a broad component confined to the permitted lines (narrow+broad or narrow+outflow+broad) is preferred over narrow+outflow at $\Delta\rm WAIC>11.8$ (a $\sim$$3\sigma$ preference; Section~\ref{sec:sample_cuts}), the source is unflagged. (ii) Otherwise, the data cannot rule out an outflow, and we keep the source as outflow-flagged. (iii) We remove a flagged source from the BL sample only if the outflow is detected as broadening in the forbidden lines, which requires all three of the following. The narrow+outflow model is preferred over narrow+broad at $\Delta\rm WAIC<-11.8$, in converged fits in which the outflow and broad components have the same velocity freedom. The forbidden lines carry most of the second component when their share of it is fit freely. Adding a permitted-only broad component to the outflow model gives no significant broad \halpha\ detection. Only one source is removed following these tests (Appendix~\ref{app:outflows}).
The four models are:
\begin{enumerate}
    \item \textbf{Narrow-only model.} A single velocity component is fit to all lines, with
    FWHM allowed up to $1000\,\rm km/s$. The G395M spectral resolution is $R \sim 1000$, i.e., a FWHM of $\sim 300\,\rm km/s$.
    \item \textbf{Narrow+broad model.} The same component as above, plus a second component
    present only in the permitted lines, required to be at least $100\,\rm km/s$ broader than
    the first. Unlike \citetalias{Hviding2025}, we allow the broad FWHM to extend up to
    $5000\,\rm km/s$.
    \item \textbf{Narrow+outflow model.} Nearly identical in structure to the narrow+broad
    model, but the second component is present in all lines rather than only the
    permitted lines: one component with FWHM up to $1000\,\rm km/s$, and a second, broader
    component, with the velocity offset and flux ratio between the two components held fixed
    across all lines. The outflow offset is allowed to reach $500\,\rm km/s$, rather than the
    $200\,\rm km/s$ tolerance adopted for the broad-line redshift in
    Section \ref{sec:bl_fitting_tying}.
    \item \textbf{Narrow+outflow+broad model.} The same structure as the outflow model, with
    an additional broad component restricted to the permitted lines, as in the narrow+broad
    model.
\end{enumerate}
All components are Gaussian, and we do not include any absorption components. For the LRDs in Osman et al. (in prep.), whose fits use exponential profiles and include absorption, our broad \halpha\ luminosities are systematically lower by only $0.09$\,dex, with absorption not contributing to the offset.

\subsection{Selection Cuts} \label{sec:sample_cuts}
Applying the cuts below, we identify a total of \total broad-line sources at $3.1<z<8.7$, listed in Tables \ref{tab:blagn_sample} and \ref{tab:blagn_properties}. Of these, 84 also pass stricter gold cuts, defined at the end of this section.
Table~\ref{tab:cut_flow} lists the number of sources remaining after each cut.
Within this sample, we distinguish \unflagged unflagged sources from \flagged outflow-flagged sources, which we keep in the sample but for which we cannot rule out the outflow solution (Section \ref{sec:bl_fitting_models}).
The outflow flag is independent of the gold cuts: the gold cuts test the significance of the broad component, while the outflow flag depends mainly on whether the spectrum covers \oiii\ (Section \ref{sec:contaminants}).

\begin{deluxetable}{lc}
\tabletypesize{\footnotesize}
\tablewidth{0pt}
\setlength{\tabcolsep}{3pt}
\tablecaption{Broad-line selection steps\label{tab:cut_flow}}
\tablehead{\colhead{Step} & \colhead{$N$}}
\startdata
Fit with narrow and narrow+broad models & 1551 \\
$\Delta{\rm WAIC}>11.8$ & 167 \\
Broad flux $>3\sigma$ & 148 \\
Central broad-to-narrow flux ratio $>0.05$ & 137 \\
Broad FWHM $>600$\,km\,s$^{-1}$ & 119 \\
Data quality (Appendix~\ref{app:data_quality}) & 106 \\
Outflow removed (Appendix~\ref{app:outflows}) & 105 \\
\cutinhead{Gold}
$\Delta{\rm WAIC}>19.3$, flux $>4\sigma$, FWHM $>800$\,km\,s$^{-1}$ & 84
\enddata
\end{deluxetable}

We use the narrow-only and narrow+broad model fits described in Section \ref{sec:bl_fitting_models} to identify sources with a statistically significant broad-line component.
Following \citetalias{Hviding2025}, our first cut compares the two models using WAIC. WAIC is computed from the full posterior. For each pixel it takes the log of the posterior-averaged likelihood and subtracts the posterior variance of the log-likelihood, which supplies an effective number of parameters. A more flexible model is preferred only when its fit improvement outweighs the added complexity.
We define $\Delta{\rm WAIC}$ as ${\rm WAIC}_{\rm narrow} - {\rm WAIC}_{\rm narrow+broad}$; positive values favor a broad component. 
We adopt the threshold of \citetalias{Hviding2025}, $\Delta{\rm WAIC} > 11.8$, which corresponds to a nominal $3\sigma$ preference.
For the gold sample (below) we raise it to 19.3, equivalent to requiring an extra $\sigma$ of significance. 

We impose two additional requirements on the broad component, neither of which were used in \citetalias{Hviding2025}. First, we require the broad-line flux to be detected at $>3\sigma$ significance. Second, at the pixel where the broad \halpha\ model peaks (H$\beta$ where \halpha\ is not covered), we require the broad component's model flux density to be above 5\% of the narrow component's. Both components are evaluated from the posterior median model, 
so this is a ratio of the observed rather than intrinsic line peaks. This requirement removes 11 sources with very low central flux that can nevertheless appear significant when integrated. This cut accounts for very broad components that are effectively fitting residual continuum structure rather than a broad line.

We also cut sources with fitted broad components with $\rm FWHM < 600\,km/s$. 
This floor balances minimizing contamination from non-AGN broad-line sources with probing lower FWHMs than typical broad-line AGN selections. 
Outflows are the dominant
contaminant in this regime, reaching FWHMs of a few hundred km/s in star-forming galaxies \citep[300--600\,km/s;][]{Freeman2019}. Mergers can produce similar components through the superposition of components separated by $\sim$100--200\,km/s
\citep{Soto2012}. 
However, transient stellar sources such as Type IIn supernovae can reach
FWHMs of $\sim$1000\,km/s or more, though their broad \halpha\ luminosities ($\lesssim 10^{42}\,\rm erg\,s^{-1}$) should limit contamination to the faintest sources in our sample \citep[][]{Izotov2007,Baldassare2016}.
Other BLAGN selections have adopted comparable FWHM floors of 500--800 km/s \citep{Zhuang2025,Taylor2025,Juodzbalis2025,Pan2026}.
Our gold sample (below) raises this floor to 800\,km/s, so the seven sources at 600--800\,km/s, where contamination is most plausible, are kept in the catalog but do not enter our population statistics.

Finally, we check for data quality problems, refitting problematic sources and keeping them only if the refit still passes the cuts above (Appendix~\ref{app:data_quality}). This step removes 13 sources that would otherwise enter the sample.

We then use the outflow models of Section \ref{sec:bl_fitting_models} to see whether the extra width is better modeled by emission confined to the permitted lines or by an outflow present in all lines.
A source is then unflagged if, according to $\Delta\rm WAIC$, either the narrow+broad fit is significantly preferred over narrow+outflow or the narrow+outflow+broad fit is significantly preferred over narrow+outflow. 
For the outflow-flagged sources, we cannot distinguish between the broad component being only in the permitted lines or present in all lines. 
The lack of a clear preference is largely driven by narrow-line coverage and signal-to-noise. It therefore does not necessarily reflect a physical difference between these sources and the unflagged sample.

Nine sources prefer the narrow+outflow model with $\Delta\rm WAIC<-11.8$. Four of them (RUBIES-EGS-9809, RUBIES-EGS-8488, RUBIES-UDS-40579 and RUBIES-EGS-15825) also significantly prefer the narrow+outflow+broad model over narrow+outflow, so they are unflagged. We test the other five for significant evidence of an outflow and only one, RUBIES-UDS-46885, passes these tests.
We remove it and the other four are retained but flagged (Appendix~\ref{app:outflows}).
Its broad component ($737\,{\rm km\,s^{-1}}$) is also below the FWHM threshold of our gold sample, so this removal does not affect our population results.

\textbf{Gold sample.} The cuts above are designed to reach broad components as narrow as $600\,{\rm km\,s^{-1}}$. For population statistics, where a single spurious source can carry a large $1/V_{\rm eff}$ weight, we also define a gold sample with stricter cuts: $\Delta{\rm WAIC}>19.3$ (a nominal $4\sigma$ preference for the narrow+broad model), broad-line flux detected at $>4\sigma$, and FWHM $>800\,{\rm km\,s^{-1}}$. Of the \total broad-line sources, 84 are gold, 82 of them in the $3.1<z<7.3$ range of our population analysis (Section~\ref{sec:lf}). 
Of the 21 sources that fail the gold cuts, 12 are non-LRDs, and all nine of those at $3.1<z<4.6$ are non-LRDs. All but one of the 21 (RUBIES-UDS-928474) are fainter in broad \halpha\ than the luminosity floor of our redshift-evolution analysis (Section~\ref{sec:z_evolution}). We expect only a handful of them to be spurious or other contamination; seven are in the \citetalias{Hviding2025} broad-line sample.
We therefore keep them in Tables~\ref{tab:blagn_sample} and \ref{tab:blagn_properties}. The choice of gold over the full sample matters in two places: the faint end of the $3.1<z<4.6$ non-LRD luminosity functions ($\log_{10}(L_{\rm H\alpha}/{\rm erg\,s^{-1}})=41.6$--$42.2$), where these sources would enter with large $1/V_{\rm eff}$ weights, and the depth of the broad-line selection, which sets the \halpha\ floor above which we compare redshift bins. We show how including them changes the luminosity functions in Appendix~\ref{app:gold_full}.

Two other broad-line samples have been selected from RUBIES, by \citetalias{Hviding2025} and \citet{Taylor2025}, using different reductions and fitting choices.
Agreement with both is very good, and our sample is substantially larger: of the sources with a robust redshift in our parent sample, we recover all but 9 of the \citetalias{Hviding2025} broad-line sources and all but 15 of the \citet{Taylor2025} sources, while adding 35 and 67 sources respectively.
Our lower FWHM threshold and the extended wavelength coverage of v4 are critical to these additions.
We expand on this comparison in Appendix~\ref{app:bl_comparison}.

\subsubsection{Contaminants}
\label{sec:contaminants}
Together these cuts are designed to select a sample in which the broad components trace broad-line region gas. Broadening present only in the permitted lines requires gas dense enough to collisionally suppress the forbidden transitions, which is a defining property of a BLR and is difficult to produce on the required scale in other ways. 

The two contaminants most likely to survive the cuts are outflows and transient stellar sources such as Type IIn supernovae (Appendix~\ref{app:contaminants}), and neither can account for a significant share of the sample. When the data can distinguish an outflow from a broad line confined to the permitted lines, an outflow is rarely preferred. Whether an outflow can be ruled out depends mostly on whether the grating covers \oiii, so the \flagged outflow-flagged sources are concentrated in our lower-redshift bin. Supernovae are limited by their short duty cycle, and their broad \halpha\ luminosities lie below the floor of our redshift-evolution analysis (Section~\ref{sec:z_evolution}). Both are most plausible at low FWHM, where six of the seven sources below $800\,{\rm km\,s^{-1}}$ are non-LRDs and none are gold. If we drop every source where an outflow cannot be ruled out, our key results are qualitatively unchanged (Appendix~\ref{app:confident_only}). A separate question remains: whether virial motion actually drives the broad lines, since several models produce the broad Balmer wings of LRDs without it \citep[e.g.,][]{Rusakov2026,Chang2026,Sneppen2026,Matthee2026}.

\begin{figure}
    \centering
    \includegraphics[width=\columnwidth]{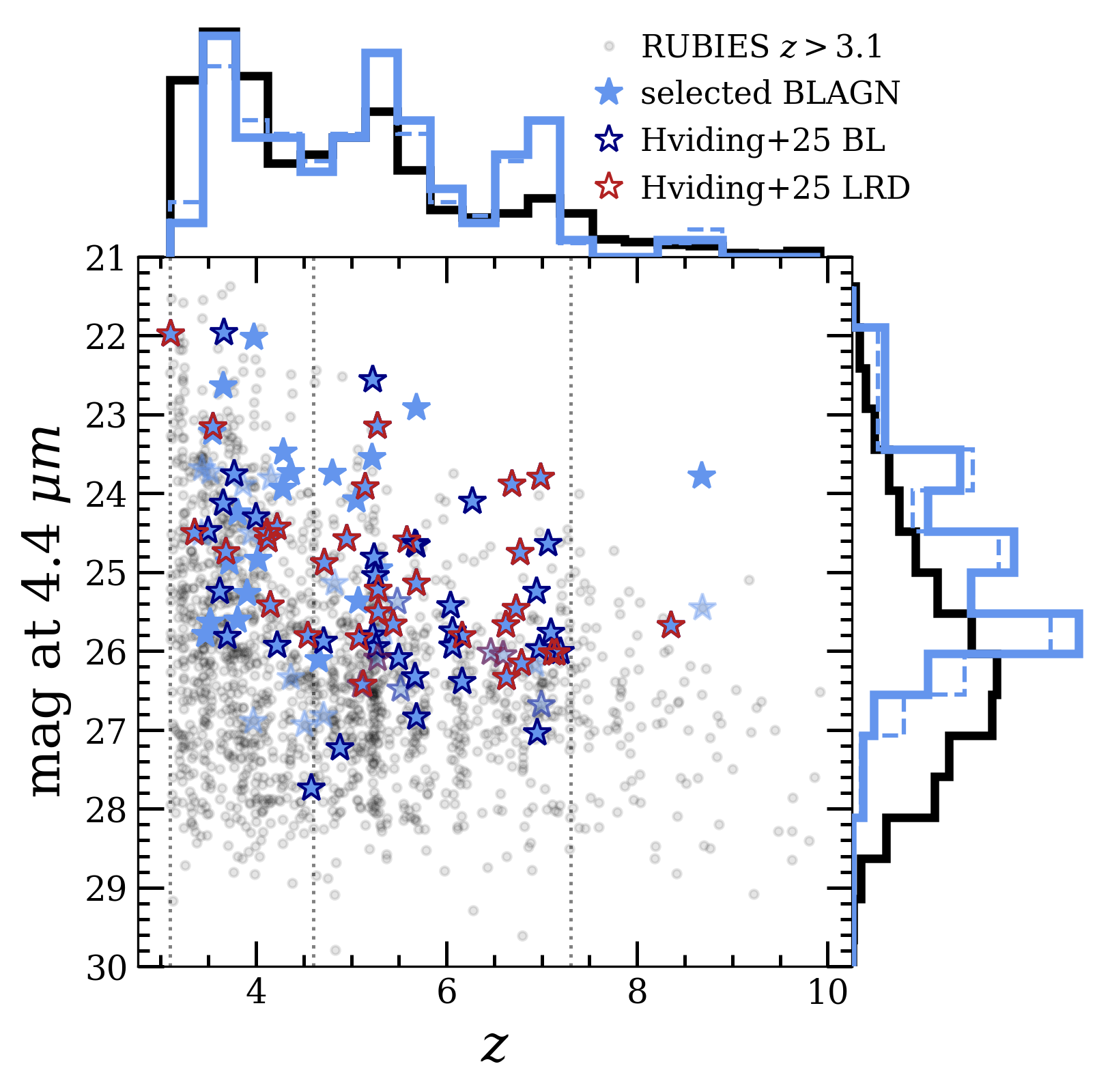}
    \caption{F444W magnitude vs. redshift for the parent $z>3.1$ spectroscopic sample from RUBIES (black points) and our broad-line sample (blue stars). A star is outlined in navy if the source is also in the \citetalias{Hviding2025} broad-line sample and in red if it is in their LRD sample. Faded stars fail the gold cuts (Section~\ref{sec:sample_cuts}). Dotted lines mark the redshift intervals of our luminosity functions, $3.1<z<4.6$ and $4.6<z<7.3$. Marginal histograms, each normalized to unit area, compare the parent sample (black) to the gold (solid blue) and full (dashed blue) broad-line samples.}
    \label{fig:444_z}
\end{figure}

\begin{deluxetable*}{lcccccccccc}
\tabletypesize{\scriptsize}
\tablewidth{0pt}
\setlength{\tabcolsep}{3pt}
\tablecaption{Broad-line AGN sample: photometry and LRD selection\label{tab:blagn_sample}}
\tablehead{\colhead{ID} & \colhead{R.A.} & \colhead{Decl.} & \colhead{$z$} & \colhead{F444W} & \colhead{F150W$-$F444W} & \colhead{Opt. color\tablenotemark{a}} & \colhead{$f_{\rm ps,5100}$} & \colhead{$\beta_{\rm UV}$} & \colhead{$\beta_{\rm opt}$} & \colhead{LRD} \\ \colhead{} & \colhead{(deg)} & \colhead{(deg)} & \colhead{} & \colhead{(mag)} & \colhead{(mag)} & \colhead{(mag)} & \colhead{} & \colhead{} & \colhead{} & \colhead{}}
\startdata
RUBIES-UDS-40579\tablenotemark{b} & 34.24420 & -5.24587 & 3.107 & $22.19$ & $3.55$ & $1.39\pm0.00$ & $0.72\pm0.07$ & $-0.31\pm0.23$ & $2.14\pm0.01$ & Y \\
RUBIES-UDS-144195 & 34.32516 & -5.14369 & 3.354 & $24.76$ & $4.36$ & $1.24\pm0.04$ & $0.95\pm0.03$ & $-2.17\pm0.73$ & $-0.75\pm0.03$ & Y \\
RUBIES-EGS-18464 & 214.99317 & 52.87907 & 3.429 & $24.66$ & $0.50$ & $-0.14\pm0.08$ & $0.01\pm0.00$ & $-1.65\pm0.11$ & $-2.22\pm0.12$ & N \\
RUBIES-EGS-60052 & 214.86379 & 52.88037 & 3.436 & $23.87$ & $-0.28$ & $-0.61\pm0.08$ & $0.02\pm0.01$ & $-2.34\pm0.11$ & $-2.96\pm0.12$ & N \\
RUBIES-UDS-39136 & 34.39517 & -5.25538 & 3.470 & $25.82$ & $-0.48$ & $-0.63\pm0.04$ & $0.29\pm0.03$ & $-2.18\pm0.08$ & $-2.88\pm0.05$ & N \\
RUBIES-UDS-44043 & 34.24182 & -5.23944 & 3.499 & $24.70$ & $4.62$ & $1.70\pm0.12$ & $0.87\pm0.08$ & $-2.48\pm1.17$ & $-0.19\pm0.08$ & Y \\
RUBIES-EGS-50812 & 214.84549 & 52.84828 & 3.520 & $25.93$ & $1.56$ & $0.73\pm0.08$ & $0.33\pm0.08$ & $-2.31\pm0.21$ & $-0.83\pm0.11$ & Y \\
RUBIES-UDS-23489 & 34.37519 & -5.28087 & 3.521 & $23.86$ & $0.93$ & $0.06\pm0.03$ & $0.15\pm0.02$ & $-1.32\pm0.12$ & $-2.00\pm0.04$ & N \\
RUBIES-UDS-46566 & 34.29354 & -5.23459 & 3.538 & $23.37$ & $0.74$ & $0.10\pm0.01$ & $0.02\pm0.01$ & $-1.36\pm0.05$ & $-1.96\pm0.02$ & N \\
RUBIES-UDS-154183\tablenotemark{c} & 34.41075 & -5.12966 & 3.546 & $23.33$ & $3.52$ & $1.39\pm0.01$ & $0.63\pm0.03$ & $-1.15\pm0.35$ & $-0.56\pm0.01$ & Y
\enddata
\tablecomments{F444W and F150W$-$F444W are from the RUBIES v7.2 parent photometric catalog used for targeting. $f_{\rm ps,5100}$ is the point-source fraction from the \texttt{pysersic} PS+S\'ersic fits, interpolated to rest-frame 5100\,\AA\ between the bracketing bands (Section~\ref{sec:morphology}). $\beta_{\rm UV}$ and $\beta_{\rm opt}$ are photometric slopes following \citet{Kocevski2025}. LRD marks our inclusive LRD selection (optical color $\geq0.7$ and $f_{\rm ps,5100}\geq0.25$; Section~\ref{sec:lrd_space}). Tables~\ref{tab:blagn_sample} and \ref{tab:blagn_properties} are published in their entirety (105 sources) as a single machine-readable table; a portion is shown here for guidance regarding its form and content.}
\tablenotetext{a}{F200W$-$F356W at $z<5$ and F277W$-$F444W at $z\geq5$ (Section~\ref{sec:lrd_space}).}
\tablenotetext{b}{RUBIES-BLAGN-1; \citet{Wang2025}; see also \citet{Setton2025, Greene2026}.}
\tablenotetext{c}{``The Cliff''; \citet{deGraaff2025a}.}
\end{deluxetable*}
\begin{deluxetable*}{lcccccccccccc}
\tabletypesize{\tiny}
\tablewidth{0pt}
\setlength{\tabcolsep}{2pt}
\tablecaption{Broad-line AGN sample: broad H$\alpha$, continuum luminosities, and effective-volume components\label{tab:blagn_properties}}
\tablehead{\colhead{ID} & \colhead{$z$} & \colhead{$M_{1450}$} & \colhead{$M_{1450}^{\rm PS}$\tablenotemark{a}} & \colhead{$M_{5100}$} & \colhead{$M_{5100}^{\rm PS}$\tablenotemark{a}} & \colhead{FWHM$_{\rm H\alpha,b}$} & \colhead{$\Delta$WAIC} & \colhead{$\log L_{\rm H\alpha,b}$} & \colhead{EW$_{\rm H\alpha,b}$} & \colhead{$\log V_{\rm eff}$\tablenotemark{b}} & \colhead{$p_{\rm targ}$\tablenotemark{e}} & \colhead{$p_{\rm det}(z)$\tablenotemark{e}} \\ \colhead{} & \colhead{} & \colhead{(mag)} & \colhead{(mag)} & \colhead{(mag)} & \colhead{(mag)} & \colhead{(km\,s$^{-1}$)} & \colhead{} & \colhead{(erg\,s$^{-1}$)} & \colhead{(\AA)} & \colhead{(cMpc$^3$)} & \colhead{} & \colhead{}}
\startdata
RUBIES-UDS-40579 & 3.107 & $-18.04$ & $-16.50\pm0.58$ & $-22.28$ & $-21.93\pm0.11$ & $3975^{+34}_{-37}$ & $14311.5$ & $43.52\pm0.01$ & $706^{+15}_{-15}$ & $5.82^{+0.02}_{-0.02}$ & 0.96 & 0.95 \\
RUBIES-UDS-144195 & 3.354 & $-15.81$ & $-13.98\pm1.02$ & $-20.31$ & $-20.26\pm0.04$ & $2431^{+333}_{-242}$ & $72.5$ & $42.17\pm0.07$ & $202^{+29}_{-33}$ & $5.59^{+0.04}_{-0.05}$ & 0.98 & 0.65 \\
RUBIES-EGS-18464\tablenotemark{d} & 3.429 & $-20.20$ & $-14.45\pm1.09$ & $-21.27$ & $-15.66\pm0.74$ & $618^{+200}_{-116}$ & $28.4$ & $41.76\pm0.12$ & $104^{+34}_{-31}$ & \nodata & \nodata & \nodata \\
RUBIES-EGS-60052\tablenotemark{d} & 3.436 & $-22.40$ & $-16.84\pm1.09$ & $-22.50$ & $-18.05\pm0.67$ & $783^{+184}_{-134}$ & $32.2$ & $41.92\pm0.10$ & $64^{+15}_{-13}$ & \nodata & \nodata & \nodata \\
RUBIES-UDS-39136 & 3.470 & $-20.62$ & $-19.47\pm0.30$ & $-20.51$ & $-19.16\pm0.12$ & $884^{+186}_{-137}$ & $41.1$ & $41.85\pm0.07$ & $252^{+47}_{-47}$ & $4.39^{+0.08}_{-0.09}$ & 0.24 & 0.17 \\
RUBIES-UDS-44043\tablenotemark{c} & 3.499 & $-17.36$ & $-15.91\pm1.01$ & $-19.17$ & $-19.01\pm0.11$ & $2459^{+201}_{-182}$ & $214.4$ & $42.43\pm0.03$ & $940^{+253}_{-174}$ & $5.70^{+0.03}_{-0.03}$ & 0.96 & 0.76 \\
RUBIES-EGS-50812 & 3.520 & $-18.75$ & $-16.27\pm0.80$ & $-19.45$ & $-18.26\pm0.26$ & $1768^{+463}_{-333}$ & $41.4$ & $41.84\pm0.07$ & $382^{+71}_{-68}$ & $4.62^{+0.08}_{-0.10}$ & 0.28 & 0.25 \\
RUBIES-UDS-23489\tablenotemark{c}\tablenotemark{d} & 3.521 & $-20.51$ & $-17.22\pm1.27$ & $-21.67$ & $-19.64\pm0.13$ & $726^{+245}_{-146}$ & $25.2$ & $42.22\pm0.11$ & $211^{+61}_{-50}$ & \nodata & \nodata & \nodata \\
RUBIES-UDS-46566 & 3.538 & $-21.03$ & $-18.24\pm0.27$ & $-22.18$ & $-17.68\pm0.87$ & $920^{+80}_{-67}$ & $91.2$ & $42.21\pm0.05$ & $130^{+16}_{-14}$ & $4.60^{+0.04}_{-0.04}$ & 0.27 & 0.22 \\
RUBIES-UDS-154183 & 3.546 & $-18.49$ & $-13.25\pm1.09$ & $-21.59$ & $-21.08\pm0.05$ & $3689^{+206}_{-197}$ & $525.8$ & $42.51\pm0.03$ & $172^{+11}_{-10}$ & $5.78^{+0.02}_{-0.02}$ & 0.98 & 0.87
\enddata
\tablecomments{$M_{1450}$ and $M_{5100}$ are total (point source plus host). FWHM$_{\rm H\alpha,b}$ is the intrinsic broad-component FWHM; it and the rest-frame EW$_{\rm H\alpha,b}$ are posterior medians with 16th/84th-percentile uncertainties. $\Delta$WAIC compares the narrow+broad and narrow-only models. 
UV and optical magnitudes for RUBIES-EGS-15825 and RUBIES-EGS-41926, which lack F200W, are estimated from the remaining bands and calibrated against sources with full coverage. Tables~\ref{tab:blagn_sample} and \ref{tab:blagn_properties} are published in their entirety (\total sources) as a single machine-readable table.}
\tablenotetext{a}{Point-source component, $M - 2.5\log_{10} f_{{\rm ps},\lambda}$, with $f_{{\rm ps},\lambda}$ interpolated to rest-frame 1450 or 5100\,\AA\ between the bracketing bands (Section~\ref{sec:morphology}). The quoted uncertainty propagates only the $f_{{\rm ps},\lambda}$ uncertainty, to first order. 
For RUBIES-UDS-148866, the \texttt{pysersic} total flux in F090W and F115W is 4--5 times its catalog flux. Combining them places it $1.7$ mag fainter in $M_{1450}$ than any other source. We therefore adopt its fitted point-source fluxes directly at both 1450 and 5100\,\AA.
}
\tablenotetext{b}{Effective volume in the redshift bin the source falls in ($3.1<z<4.6$ or $4.6<z<7.3$); not computed at $z>7.3$ or outside the gold sample.}
\tablenotetext{c}{Outflow-flagged (\flagged sources): the outflow comparison cannot distinguish a broad component confined to the permitted lines from one present in all lines (Section~\ref{sec:sample_cuts}). Outflow-flagged sources are retained in the sample; Appendix~\ref{app:confident_only} repeats the analysis without them.}
\tablenotetext{d}{Not in the gold sample (21 sources; $\Delta$WAIC$\,>19.3$, broad-flux S/N$\,>4$, FWHM$\,>800$\,km\,s$^{-1}$; Section~\ref{sec:sample_cuts}). Listed here but excluded from the number densities; Appendix~\ref{app:gold_full} compares the results with them included and excluded.}
\tablenotetext{e}{$C(z) = p_{\rm targ}\,p_{\rm det}(z)$, and $V_{\rm eff}$ integrates $C(z)$ over the redshift bin. $p_{\rm targ}$ is the probability of a fitted spectrum given the source is in the footprint, normalized to $N_{\rm spec}/N_{\rm phot}$ of its bin; it is computed per RUBIES APT catalog and priority, with Priority~0 pooled over catalogs (Section~\ref{sec:lf_rubies_selfunc}). $p_{\rm det}(z)$ is the fraction of the $N_{\rm spec}$ spectra in the bin in which the source's broad line, injected at redshift $z$, is recovered. It is quoted here at the source's own redshift only, linearly interpolated between the injection redshifts; it varies across the bin, so $p_{\rm targ}\,p_{\rm det}$ times the bin volume does not reproduce $V_{\rm eff}$.}
\end{deluxetable*}

\section{Inclusive LRD Selection}
\label{sec:lrd-selection}
Selections of Little Red Dots generally combine two ingredients: a measure of compactness, quantified either with simple aperture photometry or with a full morphological fit, and a measure of the characteristic ``V-shape'' SED, identified through an explicit fit for the break or through a set of broadband colors that capture whether a source is both blue in the rest-UV and red in the rest-optical. 

Motivating the compactness requirement, LRDs are dominated by a compact, point-source-like component, though a growing body of work has identified LRDs with off-center or extended UV emission suggestive of a host galaxy or other associated structure \citep{Matthee2024,Greene2024,Ma2025,Rinaldi2025,Zhuang2026,Baggen2026,Pacucci2026,Whalen2026}. 
In NEXUS, for instance, \citet{Zhuang2026} find extended rest-UV emission in roughly two thirds of LRDs.
We therefore want a compactness criterion that favors point-source-dominated systems without excluding sources with a more significant host galaxy contribution.

Unlike most LRD selections in the literature, we begin from our broad-line sample (Section \ref{sec:sample_cuts}) rather than from the parent photometric or spectroscopic sample. \citetalias{Hviding2025} show that essentially all of their LRDs are broad-line sources, and \citet{deGraaff2026} detect broad Balmer lines in 52 of the 53 LRDs in their sample with grating coverage of H$\alpha$, so starting from the BL sample should not cause us to miss real LRDs. 
However, it does mean that our specific selection criteria, defined below, are not necessarily sufficient to recover LRDs starting from a sample that has not already been restricted to broad-line sources.

The aim of this section is to divide our broad-line sample into LRDs and non-LRDs. For our purposes, the division matters most for the non-LRDs, which we use as our closest approximation to normal AGN. We therefore prioritize completeness of the LRD class over purity. We construct an inclusive LRD selection designed to approximate the union of several literature selections, and test our results against the pure LRD sample of \citetalias{Hviding2025}. We emphasize that this is an empirical division; whether these sources have properties similar to lower-redshift broad-line AGN, or are themselves LRDs viewed with a larger host contribution and/or at a different orientation, cannot be determined from the selection alone. 
In Paper II, we use the MIRI photometry to help distinguish these scenarios.
Section~\ref{sec:lrd_space} defines the selection, Section~\ref{sec:lrd_comparison} compares it to literature selections, and Section~\ref{sec:lrd_beta} places the resulting LRDs and non-LRDs in the UV and optical slope space of \citet{Kocevski2025}.

\subsection{A Two-Dimensional Selection Space} \label{sec:lrd_space}

\begin{figure}
    \centering
    \includegraphics[width=\linewidth]{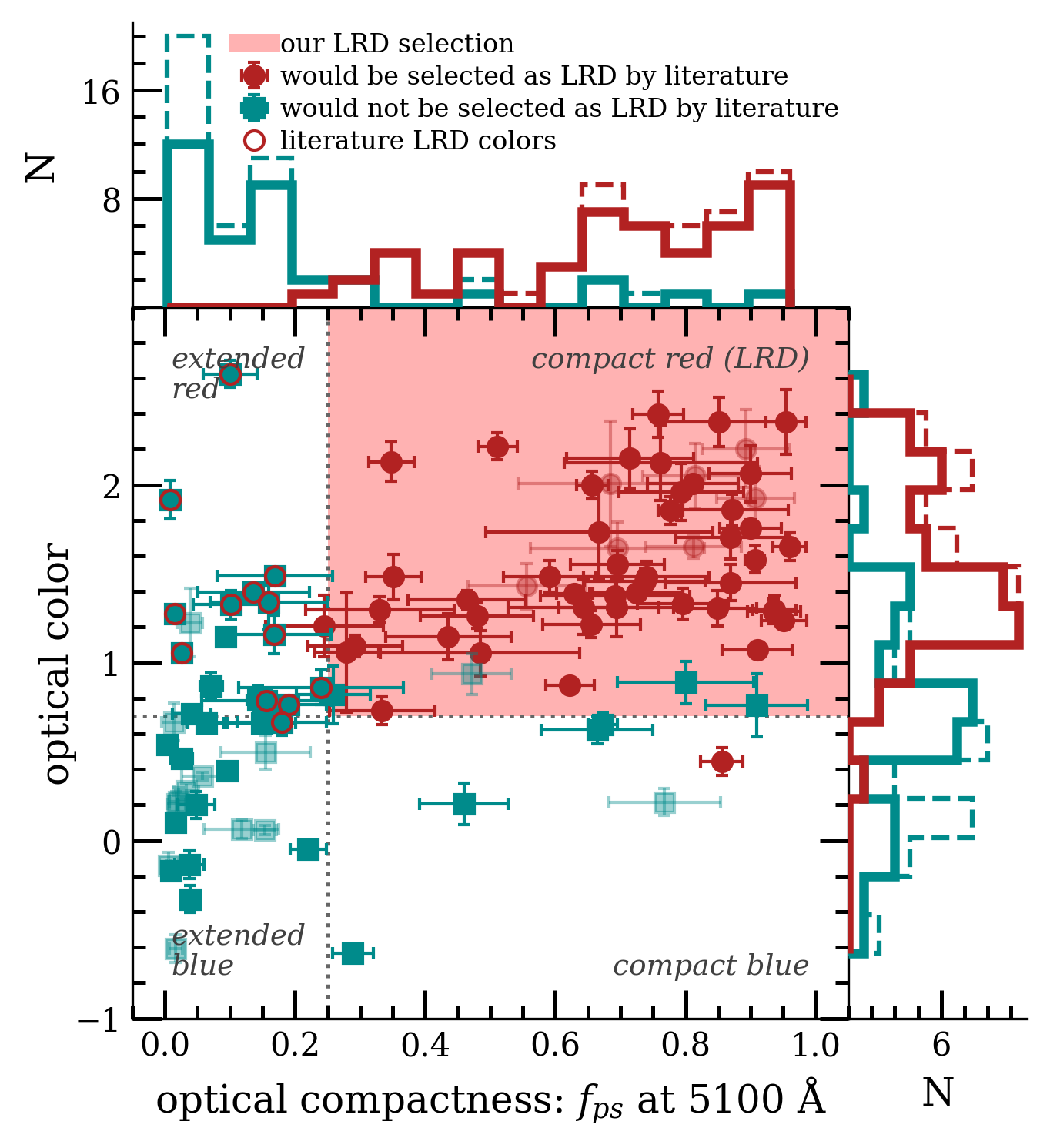}
    \caption{LRD selection space for this work. We select broad-line sources as LRDs if they have rest-optical color $\geq0.7$ and a point-source fraction at rest-frame 5100\,\AA\ of $f_{\rm ps}\geq0.25$ (shaded red box). Dotted lines extend these two cuts to divide the space into the four quadrants labeled in each corner (Section~\ref{sec:lrd_space}). Filled red points are compact sources that are LRDs in \citetalias{Hviding2025} or would be selected by one of the major literature photometric selections \citep[][or $\rm F277W-F444W>1.5$]{Greene2024,Kokorev2024,Kocevski2025,Barro2026}. Open red circles meet one of those criteria but are extended. Faded points fail the gold cuts. Marginal histograms count the red and cyan points in the gold (solid) and full (dashed) samples.}
    \label{fig:lrd_selection}
\end{figure}

We select LRDs in the two-dimensional space of rest-optical compactness and rest-optical color (Figure~\ref{fig:lrd_selection}). 
Compactness is the point-source fraction $f_{\rm ps}$ at rest-frame 5100\,\AA\ (Section~\ref{sec:morphology}), and color is F200W$-$F356W at $z<5$ and F277W$-$F444W at $z\geq5$, matching the ``optical color'' used in Figure 5 of \citetalias{Hviding2025}.
Our LRDs are the compact red sources with $f_{\rm ps}\geq0.25$ and optical color $\geq0.7$, the upper right quadrant of Figure~\ref{fig:lrd_selection}.
We find that this simple approach recovers nearly all sources flagged by individual literature LRD selections (Section \ref{sec:lrd_comparison}). UV information is not required, at least when the selection begins from a spectroscopic BL identification. 

We interpolate \fps at rest-frame 5100\,\AA\ between the two filters that bracket it. This approach is similar to the dominant point-source requirement used by \citetalias{Hviding2025}, who apply a threshold of 0.5 in a filter chosen to match the rest-frame wavelength appropriate for the source's redshift. A fixed rest-frame wavelength is necessary because of line contamination. Broad \halpha\ falls in F444W at $4.9<z<6.6$, and because the broad line comes from the unresolved nucleus, it raises the F444W point-source fraction of a source whose rest-optical continuum is extended. Selecting on F444W compactness would therefore classify more sources as LRDs in this redshift window, resulting in spurious redshift evolution of the LRD fraction. In particular, among the gold sources, moving from F444W to 5100\,\AA\ removes six sources from the LRD class and adds one that is borderline in each. 

Our $f_{\rm ps}\geq0.25$ criterion is more inclusive than the conventional aperture-ratio cut: with the flux ratio between $0\farcs4$ and $0\farcs2$ diameter apertures at rest-frame 5100\,\AA, normalized to the PSF and with a threshold equivalent to 1.7 in F444W, every aperture-compact gold source has $f_{\rm ps}\geq0.35$; $f_{\rm ps}\geq0.25$ adds 15 more.

This upper right quadrant is our inclusive LRD selection. The resulting classification of each source is given in Table \ref{tab:blagn_sample}. For the four sources without a 5100\,\AA\ point-source fraction, either because they lack morphological coverage or because rest-frame 5100\,\AA\ falls redward of F444W at $z>8.3$, we use F444W compactness instead. This gives 59 LRDs and 46 non-LRDs, of which 50 and 34 are gold. This classification defines the LRD and non-LRD samples used throughout the rest of this work. 

The $f_{\rm ps}$ threshold could correspond to a different physical compactness at different redshifts. The PSF FWHM grows from $0\farcs07$ at $z=3.1$ to $0\farcs16$ at $z=7.3$, but that corresponds to a change of just 0.6 to 0.8\,kpc.
Surface brightness dimming is therefore the primary change. To test its effect, we place the gold sources at $3.1<z<4.6$ at $z=5.5$ and $6.5$. We scale the size and flux of each source's best-fit point-source+\sersic\ model, render it with the PSFs of the two filters that bracket 5100\,\AA\ at that redshift, add noise from the source's own error maps in those filters, and refit. $f_{\rm ps}$ then changes by a median of $+0.001$ at $z=5.5$ and $+0.006$ at $z=6.5$, with 16th to 84th percentile scatter of 0.06 and 0.10. One source crosses $f_{\rm ps}=0.25$ in each direction. Within each class, $f_{\rm ps}$ also shows no significant trend with redshift. Therefore, we are not concerned about a significant redshift bias in this measurement.

It is often interesting to separately consider BLAGN in the three non-LRD quadrants, labeled in Figure~\ref{fig:lrd_selection}: ones that are extended and red, extended and blue, and compact and blue. We show an example from each quadrant in Appendix~\ref{app:lrd_examples}.
Figure~\ref{fig:lrd_selection} shows that the two classes separate primarily in compactness. Most non-LRDs are extended (median $f_{\rm ps}=0.09$), while most LRDs are strongly point-source dominated (median $f_{\rm ps}=0.72$, with 41 of 57 above 0.6). Compact sources are also nearly all red: 59 of the 65 sources with $f_{\rm ps}\geq0.25$ have optical color $\geq0.7$. 

Neither quantity is entirely line-free. At $5\leq z<6.6$ the color includes \halpha\ in F444W. Removing the line flux measured from the PRISM spectra moves only 10\% of the gold sources across the color cut.
Two of these are above the \halpha\ floor of our population analysis (Section~\ref{sec:z_evolution}), but both are extended, so neither changes class.
The bands that bracket rest-frame 5100\,\AA\ still carry some line flux, mainly H$\beta$+\oiii, with median line fractions above the floor of 0.12 at $3.1<z<4.6$ and 0.30 at $4.6<z<7.3$. Even if all of this flux were point-like, only two of the 20 LRDs above the floor at $4.6<z<7.3$ would fall below $f_{\rm ps}=0.25$, lowering the LRD fraction there from 0.56 to 0.48, and the low-redshift fraction would not change. If the line flux were instead entirely extended, one non-LRD would enter and the fraction would rise to 0.60. The residual line contamination of our selection is therefore smaller than the statistical uncertainties.

Our selection has no luminosity cut. Our LRDs have broad \halpha\ luminosities of $10^{41.6}$--$10^{43.8}\,\rm erg\,s^{-1}$, which the standard AGN conversion of Section~\ref{sec:disc_bol_lf} puts at $L_{\rm bol}\approx10^{44.0}$--$10^{46.0}\,\rm erg\,s^{-1}$ (median $10^{44.7}\,\rm erg\,s^{-1}$), with only four above $10^{45.5}\,\rm erg\,s^{-1}$, consistent with the sharp cutoff in the LRD optical luminosity function \citep{Ma2026a}. Our non-LRDs reach $10^{45.3}\,\rm erg\,s^{-1}$ ($10^{44.0}$--$10^{45.3}\,\rm erg\,s^{-1}$), well below that of known dust-reddened quasars \citep{Glikman2012}. A moderate-luminosity reddened AGN whose host is faint in the rest-frame optical would also be compact and red, and so could be selected as an LRD here. 

\subsection{Comparison to Literature LRD Selections} \label{sec:lrd_comparison}

\begin{table*}
    \centering
    \footnotesize
    \setlength{\tabcolsep}{4pt}
    \caption{Literature LRD selections applied to this work's broad-line sample, with our own selection in the first row for reference. For the photometric selections we apply only the color or slope criteria, replacing each selection's compactness criterion with our own (Section~\ref{sec:lrd_comparison}); \citetalias{Hviding2025} and \citet{deGraaff2026} are their published classification. ``Compact'' is the compactness criterion of our LRD class: $f_{\rm ps}\geq0.25$ at rest-frame 5100\,\AA, or F444W $f_{\rm ps}$ for sources without a 5100\,\AA\ measurement. Counts are for the full sample of \total sources, with the gold sample in parentheses. The last column counts sources that pass both the literature criteria and our compactness cut and are LRDs in our selection.}
    \label{tab:lrd_lit}
    \begin{tabular}{llccc}
    \hline
    Selection & Criteria as applied here & Pass & $+$ compact & Our LRDs \\
    \hline
    This work & Compact, optical color $\geq0.7$ & 59 (50) & 59 (50) & 59 (50) \\
    \hline
    \citetalias{Hviding2025} & PRISM V-shape, broad Balmer lines, & 35 (31) & 35 (31) & 35 (31) \\
     & dominant point source near rest-frame 5500\,\AA & & & \\
    \citet{deGraaff2026} & PRISM V-shape, F444W aperture-flux ratio & 31 (28) & 29 (26) & 29 (26) \\
     & or dominant point source in F444W & & & \\
    \citet{Greene2024} & F115W$-$F150W$<0.8$, F200W$-$F277W$>0.7$, F200W$-$F356W$>1.0$; or & 50 (46) & 43 (39) & 43 (39) \\
     & F150W$-$F200W$<0.8$, F277W$-$F356W$>0.7$, F277W$-$F444W$>1.0$ & & & \\
    \citet{Kokorev2024} & As \citet{Greene2024}, with F277W$-$F356W$>0.6$, & 53 (49) & 43 (39) & 43 (39) \\
     & F277W$-$F444W$>0.7$ in the second set & & & \\
    \citet{Kocevski2025} & $\beta_{\rm UV}<-0.37$, $\beta_{\rm opt}>0$ & 47 (39) & 41 (33) & 41 (33) \\
    \citet{Barro2026} & F200W$-$F444W$>1$, F200W$-$F444W$>$F115W$-$F200W$+0.25$, & 64 (57) & 51 (44) & 50 (43) \\
     & F115W$-$F200W$>-0.5$; or F277W$-$F444W$>1$ & & & \\
    Red F277W$-$F444W & F277W$-$F444W$>1.5$ & 17 (12) & 16 (11) & 16 (11) \\
    \hline
    Any of the above & & 70 (62) & 56 (48) & 55 (47) \\
    \hline
    \end{tabular}
\end{table*}

Table~\ref{tab:lrd_lit} summarizes how our selection compares to each literature selection. For these photometric selections we apply only the color or SED-shape criteria, replacing each selection's compactness measure with our own. Aperture-based thresholds, such as the F444W aperture-flux ratios of \citet{Greene2024} and \citet{Barro2026}, are tied to each survey's aperture-corrected photometry and do not transfer to our cutouts. For instance, measured on our F444W cutouts, one source with $f_{\rm ps}=0.97$ fails the \citet{Barro2026} threshold. A common compactness measure also means that these comparisons test the color criteria directly, keeping broad \halpha\ out of the compactness at $4.9<z<6.6$. The comparisons to \citetalias{Hviding2025} and \citet{deGraaff2026} instead use their published classifications, including their own compactness criteria. That of \citetalias{Hviding2025} is likewise measured near rest-frame 5500\,\AA, while \citet{deGraaff2026} use F444W.

The upper right quadrant of our selection space contains all 35 \citetalias{Hviding2025} LRDs, 29 of the 31 \citet{deGraaff2026} LRDs in our sample, and 20 of the 21 (95\%) additional sources that pass our compactness cut and satisfy the color criteria of at least one of several literature photometric LRD selections \citep{Barro2026,Kocevski2025,Greene2024,Kokorev2024}. The one exception, RUBIES-EGS-50052 (CEERS 2782 in \citealt{Kocevski2023}), is slightly bluer than our optical color cut.  
The two \citet{deGraaff2026} LRDs outside the quadrant, RUBIES-UDS-47509 and RUBIES-UDS-139709, are at $z\approx5.7$, where broad \halpha\ falls in F444W, and are extended at 5100\,\AA\ ($f_{\rm ps}=0.14$ and $0.17$, compared with $0.51$ in F444W).
Conversely, four of our 59 LRDs (7\%, the cyan squares in the red selection box) are selected by none of these literature criteria and all of them sit close to the optical color boundary. We track these four sources, together with RUBIES-EGS-50052 (equivalent to 8\% of our LRD sample), when assessing the systematics of our selection in later analysis (Appendix~\ref{app:lrd_borderline}).

The literature color criteria also select sources outside our LRD box, almost all of them in the extended red quadrant (upper left of Figure~\ref{fig:lrd_selection}). Restricting only to the literature color criteria, 13 of the 18 extended red sources in our sample (72\%) would be selected by at least one of these literature selections. Among the non-LRDs, the extended blue (22) and extended red (18) quadrants hold most of the sources, and only six are compact and blue (lower right). 

Compact blue sources are the most straightforwardly interpreted as genuine non-LRDs, although even these could in principle have a significant but compact host galaxy contribution that could dilute LRD-like signatures.
However, these may be LRDs viewed along sightlines with less dust or gas \citep[e.g.,][]{Mascia2026,MadauMaiolino2026a}.

We do not claim that every source in the upper-right quadrant of our space is a confident LRD. Because our goal is a pure non-LRD sample (Section~\ref{sec:lrd-selection}), we accept some ambiguous sources in the LRD class in order to include essentially all sources that literature criteria would select. The large majority are very likely LRDs by some reasonable definition, and all are appropriate to exclude from our non-LRD analysis. At the opposite extreme, the \citetalias{Hviding2025} LRD sample is designed to be pure. 
We therefore test the sensitivity of our downstream results to the choice of LRD selection with the \citetalias{Hviding2025} and \citet{deGraaff2026} LRDs, the spectroscopically pure extreme, and with the photometric \citet{Kocevski2025} slope criteria applied to the same sample, with compactness from our $f_{\rm ps}$ at 5100\,\AA. Because \citetalias{Hviding2025} and \citet{deGraaff2026} require PRISM coverage, sources without PRISM cannot be LRDs in either. Their LRD fractions are therefore lower limits, but very few sources lack PRISM, and therefore it is worth checking against these selections, provided we incorporate the uncertainty from the G395M-only BLAGN.  
We further note that the non-LRDs tend to show more typical broad \halpha\ equivalent widths relative to the low-redshift broad-line AGN population, and are disproportionately found among our lower-FWHM sources. These differences underscore that the specific choices made in our broad-line fitting and selection (Section~\ref{sec:bl-fitting}) directly shape the resulting LRD fraction, independent of the LRD selection method adopted here.

\subsection{LRDs and Non-LRDs in Slope Space} \label{sec:lrd_beta}

\begin{figure}
    \centering
    \includegraphics[width=1\linewidth]{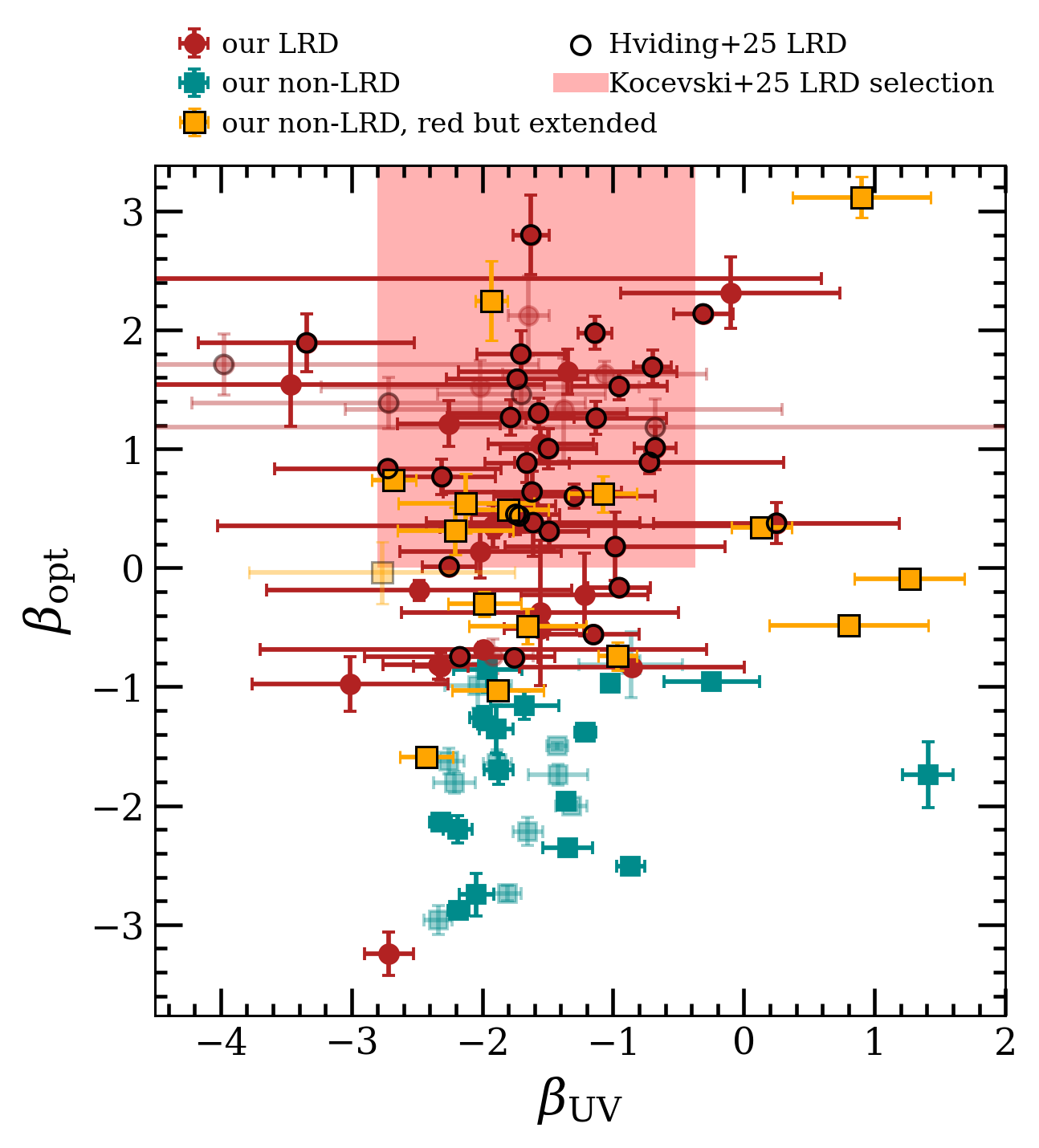}
    \caption{Photometric $\beta_{\rm opt}$ vs.\ $\beta_{\rm UV}$ for our BL sample (including the extended sources), following \citet{Kocevski2025}. The shaded red box covers the \citet{Kocevski2025} selection. Our LRDs (selected by the box in Figure~\ref{fig:lrd_selection}) are red, and we outline \citetalias{Hviding2025} LRDs in black. Orange squares mark non-LRDs that have optical color $\geq0.7$, i.e., the extended red quadrant of Figure~\ref{fig:lrd_selection}, which are non-LRDs in our selection only because they are extended at 5100\,\AA. 
    Some have $\beta_{\rm opt}<0$ because our color cut is more inclusive than $\beta_{\rm opt}>0$ (Figure~\ref{fig:beta_opt_color}).
    Other non-LRDs are cyan squares. Faded points fail the gold cuts.
    }
    \label{fig:betas}
\end{figure}

In Figure \ref{fig:betas} we show the sample in the photometric $\beta_{\rm UV}$--$\beta_{\rm opt}$ space of \citet{Kocevski2025}; the non-LRDs in orange are excluded from our LRD sample only because they are extended. Our optical color tracks $\beta_{\rm opt}$ closely, and our color cut of 0.7 corresponds to $\beta_{\rm opt}\approx-0.8$, more inclusive than the \citet{Kocevski2025} $\beta_{\rm opt}>0$ requirement (Appendix~\ref{app:lrd_selection}, Figure~\ref{fig:beta_opt_color}).
Fifteen of our 59 LRDs have photometric $\beta_{\rm opt}<0$ and therefore would roughly correspond to the ``little blue dots" of \cite{Brazzini2026} and \cite{Geris2026} (Section~\ref{sec:disc_highfrac}). Notably, this group includes four \cite{Hviding2025} LRDs, which have $\beta_{\rm opt}>0$ when measured with PRISM, meaning the classification depends on whether the slope is measured from photometry or spectroscopy.

\section{Selection Function and Luminosity Functions}
\label{sec:lf}
A major advantage of RUBIES is that the survey has a well-characterized, invertible selection function. In this section we invert both the RUBIES spectroscopic selection function and our own broad-line selection in order to present completeness-corrected luminosity functions (LFs), LRD fractions, and active fractions. Throughout, we use two redshift bins, $3.1 < z < 4.6$ and $4.6 < z < 7.3$, and further split these bins to investigate redshift evolution. 
We determined the bounds of the higher redshift interval based on where both \oiii\ (the strongest unblended narrow line in our fits) and \halpha\ fall in the grating.

This section uses the $3.1<z<7.3$ gold sample. We measure the completeness of our broad-line selection by injecting broad components into RUBIES spectra and refitting them (Section~\ref{sec:lf_bl_selfunc}), and we apply the same gold cuts to these injections so that the completeness matches this sample. Because the sources that fail the gold cuts are all faint in broad \halpha\ (Section~\ref{sec:sample_cuts}), the choice affects mainly the faint-end luminosity function bins and the \halpha\ floor of Section~\ref{sec:z_evolution}. We note below which results depend on it.

We describe the RUBIES selection function in Section \ref{sec:lf_rubies_selfunc} and our empirical broad-line selection function in Section \ref{sec:lf_bl_selfunc}, and combine them into a total completeness (Section \ref{sec:lf_completeness}) and effective volume (Section \ref{sec:lf_veff}). We then present the luminosity functions (Section \ref{sec:lf_lfs}) and LRD fractions (Section \ref{sec:lf_other}), before splitting the sample in redshift and investigating how each of these evolves (Section \ref{sec:z_evolution}).

\subsection{The RUBIES Selection Function} \label{sec:lf_rubies_selfunc}
RUBIES allocated MSA shutters first by priority class and then by weight within each class \citep{deGraaff2025}.
Priority 0 sources were used to choose between otherwise equivalent sets of pointings \citep{deGraaff2025}. In our two redshift bins there are nine such sources each, and all of them, by design, also meet the red or high-redshift criteria below.
The next highest-priority targets are red sources (F150W$-$F444W $>2$ and F444W$\,<27$) and high-redshift candidates.
\citet{deGraaff2025} further divide each selection into Priority 1 (F150W$-$F444W$>3$ for the red sources, F444W$\,<\,$26.5 for the high-redshift candidates) and Priority 2 (the rest).
All other sources form a census sample, ranked by a weight $W$ that decreases logarithmically with the local source density in the space of F150W$-$F444W color, F444W magnitude, and photometric redshift, estimated from the distance to the eighth-nearest neighbor, so that rarer sources receive higher weight \citep{deGraaff2025}. The census is further divided at $z_{\rm phot}=3$, with $z_{\rm phot}>3$ sources placed on a mask before $z_{\rm phot}<3$ sources. Because we define our photometric samples by the photometric redshift, every census source in our bins is at $z_{\rm phot}>3$.

Here, the photometric sample in each redshift bin consists of the parent-catalog sources in the RUBIES footprint with F444W$\,<\,$28, a measured F150W$-$F444W color, and a photometric redshift (the one RUBIES targeted on) inside the bin. This magnitude limit is $\sim$0.6 mag above the $5\sigma$ point-source depth (Section~\ref{sec:photometry}; we test a limit of 27 in Appendix~\ref{app:mag_limit}).

For each priority, we empirically measure $p_{\rm targ}$, the probability that a source received a spectrum with a robust redshift, so $p_{\rm targ}$ also includes the average redshift success. BLAGN may have a higher redshift success than typical sources, but when we remove the broad components and refit the redshifts, $\gtrsim90\%$ of the gold BLAGN still have a secure one. 
In Appendix~\ref{app:targeting_zsuccess}, we demonstrate that our results are robust to how we treat sources without robust redshifts.

For census sources the priority is the integer part of $W$.
For Priorities 0, 1, and 2, we measure a single $p_{\rm targ}$ per tier, without subdividing by $W$. 
Averaged over the photometric sample, $p_{\rm targ}=N_{\rm spec}/N_{\rm phot}$ is $0.13$--$0.20$ in the two redshift bins, and $0.48$--$0.51$ for the high-priority classes.
Within them, Priority 1 sources are targeted at $0.51$--$0.69$ and Priority 2 sources at $0.42$--$0.44$ while Priority 0 sources are targeted at $0.89$--$1.0$. 
The high-priority classes make up only $3\%$ and $9\%$ of the photometric sample in our two redshift bins, but they contain the majority of our broad-line sources. The fraction is significantly different for LRDs vs. non-LRDs: 80\% and 45\% are high-priority, respectively. 
Our gold sample includes three Priority 0 sources per redshift bin, all LRDs.

A coarser description, the spectroscopic fraction in 1-mag cells of F444W and F150W$-$F444W \citep{Lewis2025,Zhang2026}, predicts less well which sources received spectra, since it mixes the priority classes. We compare it with our rates, together with other variants of the targeting model, in Appendix~\ref{app:targeting}.

\subsection{The Broad-Line Selection Function} \label{sec:lf_bl_selfunc}

We characterize our broad-line selection function through injection and recovery.
The parent spectra differ in slit position, wavelength coverage (including detector gaps), continuum level, and narrow-line strength, so we cannot use a single flux limit.
Injecting broad components directly into the observed spectra captures these effects.
In a given redshift bin, for each BLAGN, we take its measured broad component flux and FWHM and inject a corresponding broad component into every RUBIES spectrum in the footprint with a robust spectroscopic redshift in that bin and F444W$\,<\,$28, the same magnitude limit as the photometric sample (Section~\ref{sec:lf_rubies_selfunc}). We refer to these spectra as the injection hosts.
We generate the injected component with the forward model of the host's own fit, so it is convolved with that spectrum's LSF, including its fitted scale factor, and integrated over pixels exactly as in our fits.
To prepare other BLAGN to be injection hosts, we first subtract the broad component. For a few of the most extreme LRDs, the two-component model does not provide a sufficiently good fit, so, for injections, we instead use the modeled continuum plus narrow lines, with a noise realization from the observed uncertainties.
We then run the fitting and selection procedure (Section~\ref{sec:bl-fitting}) on these injected spectra exactly as we do for the real selection, which tells us in how many of the spectra the injected broad component would have been recovered ($N_{\rm det}/N_{\rm spec}$).

This approach differs from that of \citet{Taylor2025}, who measure the completeness of their broad-line selection using synthetic G395M spectra drawn from a grid of \halpha\ and \nii\ properties, and compute it as a function of black hole mass. Their completeness therefore depends on the assumed distribution of line and continuum properties within each mass bin, and on the assumed single-epoch scaling relation. Their approach has the advantage, though, of mapping completeness across the full grid, including in regions of parameter space without detected broad lines.

Because each source is injected at its own FWHM, the resulting effective volume accounts for any dependence of recovery on line width. At fixed broad \halpha\ flux, recovery is nearly independent of FWHM at $4.6<z<7.3$ but rises with FWHM at $3.1<z<4.6$ (Appendix~\ref{app:fwhm_recovery}). 
In that range, narrower broad components are more degenerate with narrow \halpha\ and \nii~(Section~\ref{sec:sample_cuts}). Our uncorrected sample is therefore biased against the narrowest broad lines, including the narrower lower-redshift non-LRDs (Section~\ref{sec:disc_selection}), so $V_{\rm eff}$ upweights them accordingly.

To map out the completeness as a function of redshift, $C(z)$, we fix the broad-line luminosity of the injected source and vary only the observed flux with redshift, in steps of $\Delta z = 0.4$.
We inject each broad component at the host's own redshift, so wavelength-dependent effects enter $C(z)$ as an average over the hosts in the bin.
We do, however, split at $z=4.6$ to separate the regime with \oiii\ coverage in G395M.
To test that averaging, we also compute the recovery at each redshift using only the hosts within the same window of width $\Delta z\approx0.5$. This approach would change every broad \halpha\ luminosity function bin by $\leq0.09$\,dex ($\leq0.4\sigma$) and every quantity in Section~\ref{sec:z_evolution} by $\leq0.11\sigma$. We are therefore sufficiently robust to this choice and keep the bin-averaged recovery to benefit from the higher host number.
We interpolate between the $\Delta z$ steps to obtain a continuous $C(z)$, and propagate the resulting uncertainty in $C(z)$. 

\subsection{Total Completeness} \label{sec:lf_completeness}

\begin{figure*}
    \centering
    \includegraphics[width=1\linewidth]{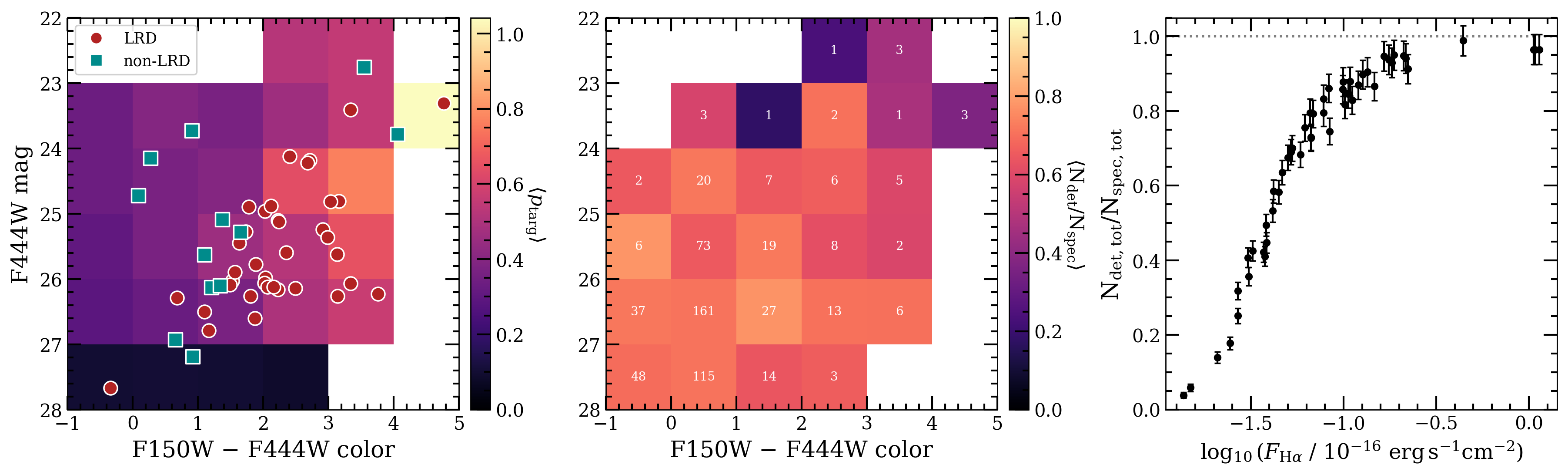}
    \caption{Summary of completeness results for the $4.6<z<7.3$ bin, including the two factors of Equation~\ref{eq:completeness}: RUBIES targeting (left) and broad-line recovery based on injection--recovery tests (center, right).
    \textit{Left:} Mean RUBIES targeting probability $p_{\rm targ}$ of the photometric sources in each F444W--(F150W$-$F444W) bin. Red circles and cyan squares mark our LRDs and non-LRD BL sources at their own magnitude and color. Bins with F150W$-$F444W$\,>2$ and F444W$\,<27$ are dominated by the red, high-priority class ($p_{\rm targ}\approx0.4$--$0.8$); bluer bins are set by the census weights, at $0.3$--$0.5$ for F444W$\,<27$ and $\approx0.1$ for $27<{\rm F444W}<28$.
    \textit{Center:} Fraction of host spectra in which the injected broad component is recovered, $N_{\rm det}/N_{\rm spec}$, averaged over the 51 gold BL sources, as a function of the F444W magnitude and F150W$-$F444W color of the host spectrum. White numbers give $N_{\rm spec}$ in each bin. The lowest-completeness bin contains only one spectrum.
    \textit{Right:} Recovery fraction over all host spectra, $N_{\rm det,tot}/N_{\rm spec,tot}$, vs. broad \halpha\ flux for each BL source in this redshift bin. 
    }
    \label{fig:completeness}
\end{figure*}

The total completeness of a BL source is the probability that a source like it would have been both targeted by RUBIES and recovered by our BL selection. We write it for each BL source $i$ as
\begin{equation}
    C_i(z) = \underbrace{p_{{\rm targ},i}}_{\text{RUBIES targeting}} \times \underbrace{\frac{N_{{\rm det},i}(z)}{N_{\rm spec}}}_{\text{BL recovery}},
    \label{eq:completeness}
\end{equation}
where $N_{{\rm det},i}(z)$ is the number of the $N_{\rm spec}$ RUBIES spectra in the redshift bin in which a broad \halpha\ component with source $i$'s luminosity and FWHM, injected at redshift $z$, is recovered (Section~\ref{sec:lf_bl_selfunc}), and $p_{{\rm targ},i}$ is source $i$'s RUBIES targeting probability, set by its priority and $W$ (Section~\ref{sec:lf_rubies_selfunc}).
Figure \ref{fig:completeness} shows both factors for the $4.6<z<7.3$ bin: the mean $p_{\rm targ}$ and $N_{\rm det}/N_{\rm spec}$ across color--magnitude space, and the recovery fraction $N_{\rm det,tot}/N_{\rm spec,tot}$ vs. injected \halpha\ flux.

In Equation~\ref{eq:completeness}, $p_{{\rm targ},i}$ is specific to the continuum properties of source $i$, while the recovery fraction uses every spectrum in the redshift bin. 
Catalog quantities alone determine targeting for each source, so each source's targeting probability is known and equivalent to the value for similar objects. 
On the other hand, BL recovery depends on the continuum into which the BL falls, and the host dominates that continuum for most of our sources. 
Averaging over all hosts makes $N_{{\rm det},i}/N_{\rm spec}$ the completeness of our BL selection for a broad line like that of source $i$: the fraction of the RUBIES spectra in which that line would have been recovered. Hosts in which the line would be missed lower this completeness, since they would have hidden a real broad line of the same strength. The choice matters because recovery does depend on the host: at $3.1<z<4.6$, lines injected into the brightest hosts (F444W$\,<23$) are recovered in only $\sim$$5$--$30\%$ of trials, compared with $40$--$55\%$ in the well-populated cells at F444W$\,>24$.
It also cannot be made fully source-specific with our injections, because the bright, red color--magnitude cells occupied by many LRDs contain only $1$--$11$ host spectra each. 
Moreover, a handful of hosts cannot necessarily represent the cell, because these cells are highly heterogeneous \citep{deGraaff2025}.
Nevertheless, our results are robust to this choice.
Restricting the recovery fraction to hosts with the same RUBIES priority as each source changes every luminosity function bin by $\leq0.21$\,dex and every LRD fraction by $\leq0.09$. 
Restricting instead to hosts in each source's own color--magnitude bin scatters effective volumes by $\lesssim0.2$\,dex.
The targeting term matters most at $3.1<z<4.6$, where 17 of our 31 BL sources are census sources with $p_{\rm targ}<0.3$. However, scaling their rates by $\pm30\%$ changes the luminosity functions by $\leq0.06$\,dex (Appendix~\ref{app:targeting_extremes}).

Of the two factors in Equation~\ref{eq:completeness}, only $p_{\rm targ}$ depends on photometric redshifts, through the bin each photometric source is placed in. 
The photometric redshifts are least reliable for red sources: among RUBIES targets with robust redshifts in our two bins, $23\%$ of those with F150W$-$F444W$\,\geq2$ are photometric-redshift outliers (Section \ref{sec:spectroscopy}), compared to $6\%$ of bluer targets. Our LRDs fare worse, with 19 of 49 gold ones being outliers. 
A source with a photometric redshift that placed it in a lower priority was less likely to be targeted, and its $p_{\rm targ}$ reflects this, meaning our effective volumes upweight it accordingly.
For most outlier LRDs the photometric redshift did not affect the priority at all.
A source with $z_{\rm phot}<3$ provides the most extreme case, since that places a census source in the lower-ranked tier (Section~\ref{sec:lf_rubies_selfunc}). Five of our BL sources have $z_{\rm phot}<3$. Four of them are high-priority red sources, whose priority does not depend on the photometric redshift, and only one is a census source.
This color-based prioritization was a central motivation of RUBIES, as red sources were poorly sampled by Cycle 1 spectra \citep{deGraaff2025}.

Photometric redshift errors do, however, affect the number of photometric sources $N_{\rm phot}$ in each bin, which is the denominator of $p_{\rm targ}$. 
Among targets with robust redshifts, $87\%$ of those placed in a bin by their photometric redshift are also in it spectroscopically, while $15\%$ of those in a bin spectroscopically have photometric redshifts outside that bin.
A net error in $N_{\rm phot}$ scales $p_{\rm targ}$, and therefore every number density in the bin, by approximately the same factor, largely canceling in the LRD fractions.
In addition, spectra without a robust, vetted redshift are excluded from the injection hosts. Counting those with photometric redshifts in the bin as hosts, at the recovery rate of their color--magnitude cell, lowers the number densities by at most $0.06$\,dex and leaves the LRD fractions essentially unchanged. Altogether, photometric-redshift errors change the LRD fractions by at most $0.06$ and the number densities by $\lesssim0.08$\,dex, both much smaller than the statistical uncertainties on these quantities.

\subsection{Effective Volume} \label{sec:lf_veff}
We adopt a $1/V_{\rm eff}$ estimator, generalizing the standard $1/V_{\rm max}$ approach \citep{Schmidt1968,Avni1980} to a continuous, redshift-dependent selection function. 
Because the photometric sample is limited to F444W$\,<\,$28 (Section~\ref{sec:lf_rubies_selfunc}), a BL source placed at a redshift where it would be fainter than this limit could not have been targeted, and we set $C_i(z)=0$ there. We find these redshifts by moving each source's observed SED in redshift. Within our two bins this affects only one source, removing $\Delta z=0.07$ from its integral and lowering its effective volume by $<0.01$\,dex. For each BL source, the effective volume is
\begin{equation}
    V_{{\rm eff},i} = \Omega \int_{z_{\rm min}}^{z_{\rm max}} C_i(z)\, \frac{d^2V_C}{dz\,d\Omega}\, dz,
    \label{eq:veff}
\end{equation}
where $z_{\rm min}$ and $z_{\rm max}$ are the lower and upper limits of the redshift bin, $d^2V_C/dz\,d\Omega$ is the differential comoving volume per unit redshift and per steradian, $\Omega$ is the solid angle of the RUBIES footprint (150 arcmin$^2$), and $C_i(z)$ is the total completeness from Equation~\ref{eq:completeness}. 

The luminosity function in a given luminosity bin is then the sum over BL sources of the inverse effective volume,
\begin{equation}
    \Phi_k = \frac{1}{\Delta_k} \sum_{i \in k} \frac{1}{V_{{\rm eff},i}},
    \label{eq:lf}
\end{equation}
where $\Delta_k$ is the bin width in $\log L$ for the \halpha\ luminosity function and in magnitudes for the continuum luminosity functions.
Uncertainties on $\Phi_k$ combine two terms in quadrature:
\begin{equation}
    \sigma_{\Phi_k} = \sqrt{\sigma_{\rm Pois}^2 + \sigma_{V_{\rm eff}}^2}.
\end{equation}
The first term is a generalized Poisson uncertainty \citep{Marshall1985},
\begin{equation}
    \sigma_{\rm Pois} = \frac{1}{\Delta_k}\sqrt{\sum_{i \in k} w_i^2},
\end{equation}
where $w_i = 1/V_{{\rm eff},i}$. This reduces to the standard $\Phi_k/\sqrt{N_k}$ shot noise when all weights in the bin are equal, and inflates when one source dominates.

The second term propagates uncertainty in $C_i(z)$ into $V_{{\rm eff},i}$. At each tested redshift, $C_i(z)$ includes noise from the finite number of injection detections. Between tested redshifts, there is additional interpolation uncertainty, which we model as a parabolic profile peaking at the midpoint between adjacent steps. These two contributions are added in quadrature to form upper and lower envelopes $C_i^{\pm}(z)$, which are integrated to give $V_{{\rm eff},i}^{\pm}$. We then define
\begin{equation}
    \sigma_{V_{\rm eff}} = \frac{1}{2\,\Delta_k}
    \left| \sum_{i \in k} \frac{1}{V_{{\rm eff},i}^+} - \sum_{i \in k} \frac{1}{V_{{\rm eff},i}^-} \right|.
\end{equation}
In practice this term is small, as our redshift steps are chosen to be fine enough that $C_i(z)$ varies smoothly between adjacent values.  
A third term, from the point-source/host decomposition used to build the UV and optical continuum luminosities, enters $\sigma_{\Phi_k}$ in quadrature alongside these two, but only for the two continuum LFs; we describe it in Section \ref{sec:lf_lfs}.

We do not include a cosmic variance term in $\sigma_{\Phi_k}$. For a $\sim$$150\,{\rm arcmin}^2$ survey, field-to-field variance can be comparable to Poisson noise for massive, strongly clustered hosts \citep{Trenti2008, Moster2011}. For our sample, though, Poisson noise dominates. We verify this in two ways. First, the broad \halpha\ luminosity functions measured separately in EGS and UDS agree within $1.5\sigma$ in every bin. We also estimate the cosmic variance directly from the clustering of the dark matter halos, assuming host stellar masses $\lesssim10^{10}\,M_\odot$, finding that the resulting uncertainty is significantly smaller than what we already report (Appendix~\ref{app:cosmic_variance}).

\subsection{Luminosity Functions} \label{sec:lf_lfs}
\begin{figure*}
    \centering
    \includegraphics[width=\linewidth]{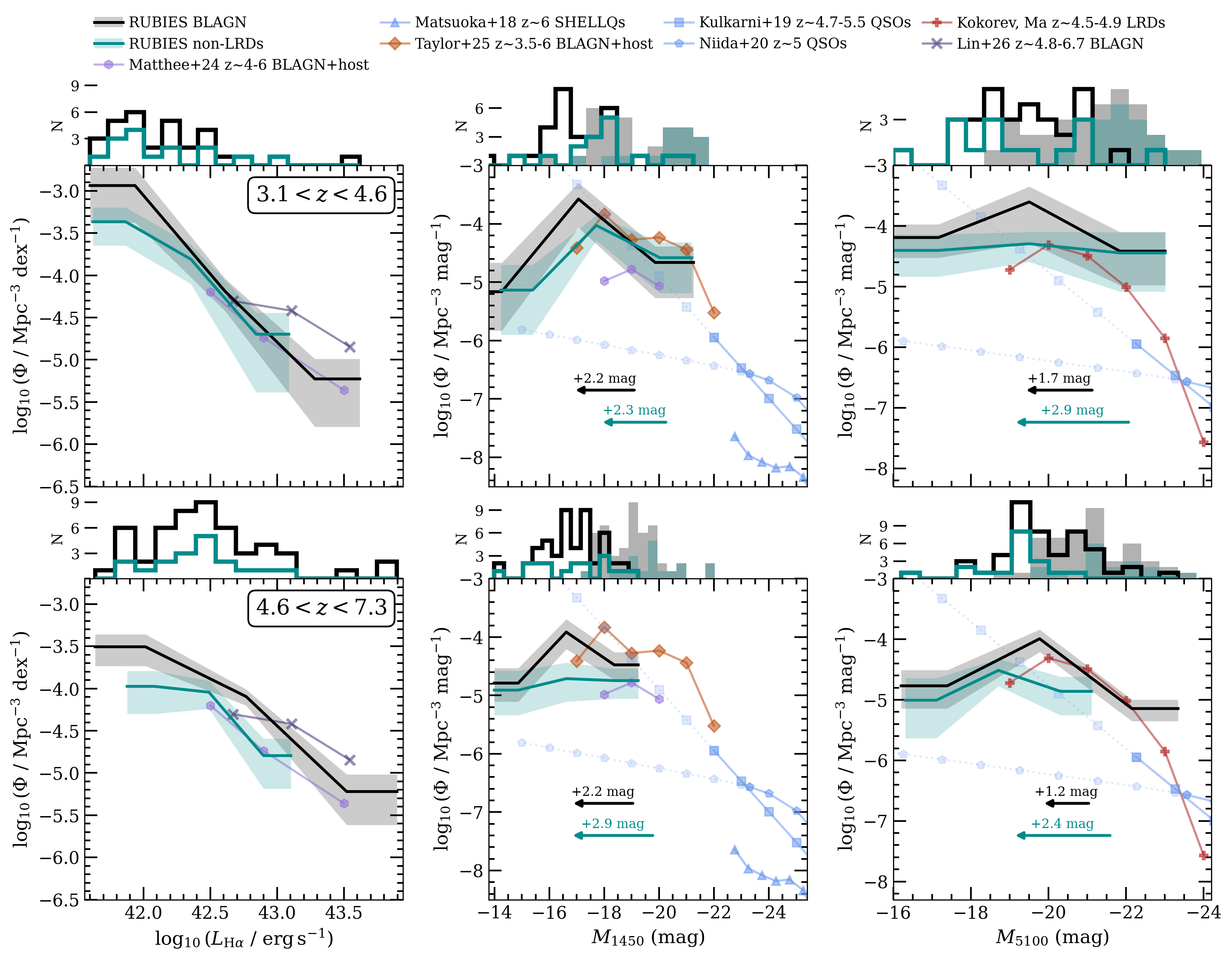}
    \caption{
    Three luminosity functions for all gold BLAGN (black) and the non-LRD subsample (teal) at $3.1<z<4.6$ (top) and $4.6<z<7.3$ (bottom).
    Marginal histograms show the luminosity or magnitude distributions of these two samples, with shaded ones showing host+BLAGN distributions from the total photometry.
    The unfilled UV (center) and optical (right) magnitudes use the PS contribution to the \texttt{pysersic} PS+\sersic\ fits and the resulting errors contribute to the shaded uncertainties through MC.
    We include high-redshift quasar \citep[][blue triangles, squares, and pentagons]{Matsuoka2018,Kulkarni2019,Niida2020}, BLAGN+host \citep[][purple hexagons and x's and orange diamonds]{Matthee2024,Lin2026,Taylor2025}, and LRD \citep[][red crosses]{Kokorev2024,Ma2026a} comparisons.
    The \cite{Kulkarni2019} and \citet{Niida2020} optical LFs are derived from the UV ones following \cite{Ma2026a}.
    Annotated arrows indicate the mean magnitude shift from total photometry to decomposed point-source-only.
    }
    \label{fig:lfs}
\end{figure*}

We present luminosity functions in three quantities: the broad \halpha\ luminosity, the rest-UV absolute magnitude at $1450\,\rm\AA$, and the rest-optical luminosity at $5100\,\rm\AA$ (Figure \ref{fig:lfs}; tabulated in Table \ref{tab:lfs}). For each, we present the LF both for all BLAGN and for the non-LRD subsample. 
Table~\ref{tab:lfs} also includes the LRD LFs.
We measure continuum luminosities from the point-source component of the \texttt{pysersic} decomposition, interpolated to the observed wavelength corresponding to the rest-frame wavelength of interest (Section \ref{sec:morphology}), so that host starlight captured by the extended component is excluded. Both the total and point-source magnitudes of each source are included in Table \ref{tab:blagn_properties}, along with each source's $V_{\rm eff}$. With a Monte Carlo, we propagate the continuum luminosity uncertainties. In each realization, we draw luminosities for each source based on the uncertainties and recompute the luminosity function. The resulting scatter across realizations provides this additional component to the LF uncertainty. In Appendix \ref{app:decomposition} we compare three photometry approaches: the total (BLAGN+host), the \texttt{pysersic}-based point source fluxes, and an approximate upper limit on the unresolved flux that comes from scaling the PSF to the brightest central pixel.

Each panel's x-axis is binned into three uniform-width bins spanning the sample range in that quantity. We bin all BLAGN and the non-LRD subsample independently. We require at least two sources per bin, so that no plotted $\Phi$ rests on a single object's $V_{\rm eff}$; Table \ref{tab:lfs} includes the bin edges and source counts.
Moving from total light to the decomposed point-source component dims $M_{1450}$ by an average of $2.2$ magnitudes for all BLAGN in both redshift bins, and by $2.3$ and $2.9$ magnitudes for the non-LRDs at $3.1<z<4.6$ and $4.6<z<7.3$, respectively (arrows in Figure~\ref{fig:lfs}). At 5100\,\AA\ the corresponding shifts are $1.7$ and $1.2$ magnitudes for all BLAGN and $2.9$ and $2.4$ for the non-LRDs.

\begin{deluxetable*}{lcccccc}
\tabletypesize{\footnotesize}
\tablewidth{0pt}
\tablecaption{Broad-line AGN luminosity functions\label{tab:lfs}}
\tablehead{\colhead{} & \multicolumn{3}{c}{$3.1<z<4.6$} & \multicolumn{3}{c}{$4.6<z<7.3$} \\ \cline{2-4}\cline{5-7} \colhead{Sample} & \colhead{Bin} & \colhead{$N$} & \colhead{$\log\Phi$} & \colhead{Bin} & \colhead{$N$} & \colhead{$\log\Phi$}}
\startdata
\cutinhead{Broad H$\alpha$}
All BLAGN & $41.60$ -- $42.27$ & 21 & $-2.94^{+0.21}_{-0.44}$ & $41.64$ -- $42.39$ & 23 & $-3.51^{+0.15}_{-0.23}$ \\
 & $42.27$ -- $42.95$ & 8 & $-4.19^{+0.15}_{-0.23}$ & $42.39$ -- $43.14$ & 25 & $-4.09^{+0.08}_{-0.11}$ \\
 & $42.95$ -- $43.62$ & 2 & $-5.23^{+0.24}_{-0.57}$ & $43.14$ -- $43.90$ & 3 & $-5.22^{+0.20}_{-0.40}$ \\
Non-LRD & $41.62$ -- $42.11$ & 8 & $-3.37^{+0.17}_{-0.28}$ & $41.88$ -- $42.29$ & 5 & $-3.97^{+0.18}_{-0.33}$ \\
 & $42.11$ -- $42.60$ & 5 & $-3.81^{+0.17}_{-0.29}$ & $42.29$ -- $42.69$ & 10 & $-4.04^{+0.13}_{-0.20}$ \\
 & $42.60$ -- $43.09$ & 2 & $-4.70^{+0.25}_{-0.69}$ & $42.69$ -- $43.10$ & 3 & $-4.79^{+0.20}_{-0.39}$ \\
LRD & $41.60$ -- $42.27$ & 10 & $-3.12^{+0.28}_{-1.00}$ & $41.64$ -- $42.39$ & 15 & $-3.63^{+0.18}_{-0.31}$ \\
 & $42.27$ -- $43.62$ & 6 & $-4.83^{+0.17}_{-0.29}$ & $42.39$ -- $43.14$ & 15 & $-4.35^{+0.11}_{-0.14}$ \\
 &  &  &  & $43.14$ -- $43.90$ & 3 & $-5.22^{+0.20}_{-0.40}$ \\
\cutinhead{Point-source $M_{1450}$}
All BLAGN & $-21.26$ -- $-18.46$ & 3 & $-4.66^{+0.28}_{-0.61}$ & $-19.24$ -- $-17.49$ & 13 & $-4.48^{+0.22}_{-0.26}$ \\
 & $-18.46$ -- $-15.67$ & 24 & $-3.58^{+0.28}_{-0.49}$ & $-17.49$ -- $-15.74$ & 30 & $-3.91^{+0.22}_{-0.29}$ \\
 & $-15.67$ -- $-12.87$ & 4 & $-5.16^{+0.50}_{-0.67}$ & $-15.74$ -- $-13.99$ & 8 & $-4.79^{+0.26}_{-0.32}$ \\
Non-LRD & $-21.19$ -- $-18.87$ & 3 & $-4.58^{+0.27}_{-0.61}$ & $-19.24$ -- $-17.49$ & 6 & $-4.75^{+0.21}_{-0.31}$ \\
 & $-18.87$ -- $-16.55$ & 10 & $-4.03^{+0.17}_{-0.26}$ & $-17.49$ -- $-15.74$ & 7 & $-4.71^{+0.27}_{-0.39}$ \\
 & $-16.55$ -- $-14.24$ & 2 & $-5.14^{+0.43}_{-0.76}$ & $-15.74$ -- $-13.99$ & 5 & $-4.91^{+0.33}_{-0.43}$ \\
LRD & $-18.30$ -- $-16.54$ & 2 & $-4.68^{+0.62}_{-3.13}$ & $-18.84$ -- $-17.23$ & 13 & $-4.04^{+0.28}_{-0.43}$ \\
 & $-16.54$ -- $-14.78$ & 12 & $-3.56^{+0.58}_{-1.23}$ & $-17.23$ -- $-14.02$ & 20 & $-4.67^{+0.22}_{-0.24}$ \\
 & $-14.78$ -- $-13.01$ & 2 & $-5.62^{+0.63}_{-0.81}$ &  &  &  \\
\cutinhead{Point-source $M_{5100}$}
All BLAGN & $-23.01$ -- $-20.67$ & 7 & $-4.41^{+0.32}_{-0.56}$ & $-23.34$ -- $-20.96$ & 9 & $-5.14^{+0.15}_{-0.21}$ \\
 & $-20.67$ -- $-18.34$ & 17 & $-3.60^{+0.26}_{-0.67}$ & $-20.96$ -- $-18.58$ & 37 & $-3.99^{+0.15}_{-0.22}$ \\
 & $-18.34$ -- $-16.00$ & 7 & $-4.19^{+0.22}_{-0.33}$ & $-18.58$ -- $-16.21$ & 5 & $-4.77^{+0.26}_{-0.37}$ \\
Non-LRD & $-23.01$ -- $-20.67$ & 4 & $-4.44^{+0.34}_{-0.64}$ & $-21.11$ -- $-19.51$ & 5 & $-4.86^{+0.24}_{-0.39}$ \\
 & $-20.67$ -- $-18.34$ & 6 & $-4.29^{+0.20}_{-0.30}$ & $-19.51$ -- $-17.91$ & 11 & $-4.51^{+0.19}_{-0.26}$ \\
 & $-18.34$ -- $-16.00$ & 5 & $-4.40^{+0.26}_{-0.43}$ & $-17.91$ -- $-16.31$ & 2 & $-5.01^{+0.37}_{-0.63}$ \\
LRD & $-22.12$ -- $-20.72$ & 3 & $-5.38^{+0.23}_{-0.42}$ & $-23.28$ -- $-21.33$ & 4 & $-5.36^{+0.20}_{-0.36}$ \\
 & $-20.72$ -- $-19.32$ & 7 & $-4.52^{+0.20}_{-0.31}$ & $-21.33$ -- $-19.38$ & 22 & $-4.25^{+0.17}_{-0.26}$ \\
 & $-19.32$ -- $-17.91$ & 6 & $-3.47^{+0.29}_{-1.27}$ & $-19.38$ -- $-17.43$ & 7 & $-4.31^{+0.27}_{-0.61}$
\enddata
\tablecomments{Bins are $\log L_{\rm H\alpha,broad}$ (erg\,s$^{-1}$) for H$\alpha$ and absolute magnitudes for the point-source UV and optical LFs; $\Phi$ is therefore in cMpc$^{-3}$\,dex$^{-1}$ or cMpc$^{-3}$\,mag$^{-1}$. LRDs and non-LRDs follow the selection of Section~\ref{sec:lrd_space}. Each sample is binned independently into three uniform bins spanning its own range; an LRD bin with a single source is merged with its neighbor, so every bin holds at least two sources. Uncertainties combine the generalized Poisson and $V_{\rm eff}$ terms (Section~\ref{sec:lf_veff}) and, for the UV and optical LFs, the $f_{\rm ps}$ Monte Carlo term (Section~\ref{sec:lf_lfs}).}
\end{deluxetable*}

We compare our luminosity functions to several samples in the literature. In point-source $M_{1450}$, our brightest BLAGN bin at $4.6<z<7.3$ is roughly three orders of magnitude more abundant than the faintest SHELLQs quasars \citep{Matsuoka2018}, and our brightest source is three and a half magnitudes fainter. However, the quasar number densities are strongly redshift-dependent, so the $z\sim5$ ones are significantly closer \citep{Kulkarni2019,Niida2020}. For the QSO optical LFs, we use the simple \cite{Ma2026a} 0.26 mag offset from the UV. We lighten the extrapolated parts of the LFs, which are clearly not well-constrained, as demonstrated by the divergence between \cite{Kulkarni2019} and \cite{Niida2020} in the regime of our sample. 

We also compare to the slitless spectroscopic BLAGN samples of \citet{Matthee2024} and \citet{Lin2026}, which have similarly well-defined selection functions but a lower sensitivity and fewer sources; the UV LF of the sample of \citet{Taylor2025}, which has significant parent sample overlap; and the LRD LF from \citet{Kokorev2024} and \cite{Ma2026a}. However, \cite{Taylor2025} and \cite{Matthee2024} each present the host+AGN UVLF, without any decomposition. That approach has the virtue of an unambiguous methodology but mostly measures host galaxies at the bright end. Of the ten brightest sources in total-light $M_{1450}$ in the $4.6 < z < 7.3$ bin, nine are non-LRDs and eight are extended. These are the sources with the most luminous hosts, not necessarily the most luminous AGN. We compare to these BLAGN+host UVLFs directly in Appendix~\ref{app:total_light_lfs}.

The decomposed UV LF is significantly above the extrapolated \citet{Niida2020} quasar LF and at or below that of \citet{Kulkarni2019}.
Including the 21 sources that fail the gold cuts changes the \halpha\ LFs by $\leq 0.17$\,dex in every bin except the faintest non-LRD bin at $3.1<z<4.6$ ($+0.35$\,dex, $2.1\sigma$; Appendix~\ref{app:gold_full}, Figure~\ref{fig:ha_lf_gold_full}). The decomposed continuum LFs of the non-LRDs are more sensitive, with the faintest $M_{1450}$ bin at $3.1<z<4.6$ rising by $1.4$\,dex ($3.1\sigma$, from two to six sources). Because the choice to limit to the gold sample is motivated by the expectation that some of the remaining sources are false positives, the full sample version serves as an upper limit and not our best estimate at the faint end.

\subsection{Intrinsic LRD Fractions} \label{sec:lf_other}
We compute the completeness-corrected LRD fraction overall and as a function of \halpha\ and decomposed UV and optical luminosity.
Above the matched-depth \halpha\ floor (Section~\ref{sec:z_evolution}), the LRD fraction is $0.51 \pm 0.09$, compared to a raw fraction of 0.61. Raw counts overestimate the fraction because of the prioritization of red sources in RUBIES targeting; the LRDs are also somewhat easier to recover in the broad-line selection.

The LRD fraction shows no significant trend with $L_{{\rm H}\alpha}$ (Appendix~\ref{app:lrd_fraction_luminosity}, Figure~\ref{fig:lrd_fraction_luminosity}). Still, the three most luminous sources at $4.6<z<7.3$ are all LRDs.
Measuring compactness at 5100\,\AA\ matters here, because in F444W \halpha\ can make a source appear more compact than it is in the rest-optical continuum, with this effect increasing with $L_{{\rm H}\alpha}$. Line contamination also affects the color or $\beta$ part of photometric selections.

With total (BLAGN+host) photometry, the LRD fraction falls steeply toward bright UV and optical magnitudes in both redshift bins (Figure~\ref{fig:lrd_fraction_luminosity}).
However, once we remove host light, the ten most optically luminous AGN are all LRDs at $4.6<z<7.3$.

\subsection{Redshift Evolution}
\label{sec:z_evolution}
We now split the sample in redshift and ask how these populations evolve.
Because our sensitivity to broad \halpha\ luminosity decreases with redshift, a raw comparison across these sub-bins would conflate evolution with the survey becoming shallower. 
We therefore impose a single \halpha\ luminosity floor on every sub-bin, set to the $50\%$ completeness limit recovered from the injection simulations (with the gold cuts applied) at the highest redshift we probe ($z = 7.3$), $\log_{10}(L_{\rm H\alpha}/{\rm erg\,s^{-1}}) = 42.33$. This is the shallowest point in our injection coverage, so applying it uniformly matches every sub-bin to at least that depth (Appendix~\ref{app:ha_floor}, Figure~\ref{fig:ha_floor}). All but one of the sources that fail the gold cuts are below this floor, so the quantities in this section change little if we use the completeness of the full selection instead. However, the floor would be lower for broad components down to $600\,{\rm km\,s^{-1}}$. The low-redshift non-LRDs just above such a lower floor carry large $1/V_{\rm eff}$ weights, so the results including the low-redshift non-LRD density depend on this choice, and we mention them in what follows. Both panels of Figure \ref{fig:z_evolution}, described below, are computed over this restricted population, and the values plotted in each are listed in Table \ref{tab:z_evolution}.

To check for statistical significance, we compare the two full redshift bins. For plots, we keep $3.1<z<4.6$ as a single bin and split $4.6<z<7.3$ into three sub-bins with equal numbers of sources above the \halpha\ floor ($4.6$--$5.29$, $5.29$--$6.55$, and $6.55$--$7.3$).
There are 9 sources above the floor at $3.1<z<4.6$ and 32 at $4.6<z<7.3$.
We check our reported uncertainties by bootstrapping the sources above the floor in each bin. For LRD fractions, the bootstrap intervals agree with ours to within 4\%. Moreover, the high-redshift LRD fraction exceeds the low-redshift one in 80\% of resamples, consistent with the $0.9\sigma$ difference below. For number densities and active fractions, a bootstrap at fixed sample size leaves out the uncertainty of the number of sources and therefore gives smaller intervals than our generalized Poisson errors.

\subsubsection{Number density}
The left panel of Figure~\ref{fig:z_evolution} shows the completeness-corrected comoving number density of BLAGN above the \halpha\ floor (values in Table~\ref{tab:z_evolution}).
The total BLAGN density is $(4.5 \pm 1.8)$ and $(7.7 \pm 1.5) \times 10^{-5}\,{\rm cMpc^{-3}}$ at $3.1<z<4.6$ and $4.6<z<7.3$, a factor of $\sim$1.7 higher at high redshift ($1.4\sigma$).
The LRD density is $(1.7 \pm 0.9)$ and $(4.3 \pm 1.0) \times 10^{-5}\,{\rm cMpc^{-3}}$, a factor of 2.6 higher at high redshift ($1.9\sigma$); with \citet{Hviding2025} it is $(1.5 \pm 0.9)$ and $(3.5 \pm 0.9) \times 10^{-5}\,{\rm cMpc^{-3}}$ ($1.5\sigma$), and with \citet{deGraaff2026} $(1.5 \pm 0.9)$ and $(3.6 \pm 0.9) \times 10^{-5}\,{\rm cMpc^{-3}}$ ($1.6\sigma$).
On the other hand, the non-LRD density is more consistent with being flat, at $(2.8 \pm 1.5)$ and $(3.4 \pm 1.0) \times 10^{-5}\,{\rm cMpc^{-3}}$, a $0.3\sigma$ difference. 
However, the flat non-LRD density depends more on our gold cuts than the rising LRD density does, because all nine sources at $3.1<z<4.6$ that fail those cuts are non-LRDs (Appendix~\ref{app:gold_full}).

The spectroscopic NEXUS LRD sample of \citet{Pan2026}, corrected for MSA targeting, has densities of $5.7^{+2.4}_{-1.8}$ and $6.9^{+3.0}_{-2.2}\times10^{-5}\,{\rm cMpc^{-3}}$ at $3.3<z<4.3$ and $4.3<z<5.3$ above $\log_{10}(L_{\rm H\alpha}/{\rm erg\,s^{-1}})=42$, in good agreement with our $(5.2\pm2.3)$ and $(7.1\pm2.2)\times10^{-5}\,{\rm cMpc^{-3}}$ in the same bins and above the same floor.

For reference we overlay the quasar number density integrated from the \citet{Kulkarni2019} QLF to $M_{1450} < -20.1$, and the density of MIRI-selected AGN, summed over the \citet{Bulichi2026} bolometric luminosity function above $\log_{10}(L_{\rm bol}/{\rm erg\,s^{-1}}) = 44.8$ (44.9 at $4.5<z<6$). 
Neither comparison is matched to our sample in luminosity range, so only the shapes of these curves are informative.
Both rise at lower redshift, the quasars steeply and the MIRI AGN by a factor of $\sim$3 from $4.5<z<6$ to $3.5<z<4.5$.
The left panel also shows the number density of galaxies brighter than the $M_{\rm lim}(z)$ used for the active fraction (Section \ref{sec:active_fraction_z}), from both the \citet{Bouwens2021} UV luminosity function and from the RUBIES parent catalog, counting galaxies in each sub-bin over the same survey volume without additional completeness correction. This gap does not directly trace active fraction, since only the \halpha\ floor restricts the BLAGN densities, leaving sources fainter than $M_{\rm lim}$ in each sub-bin (Section \ref{sec:active_fraction_z}).

\subsubsection{LRD fraction}
The right panel shows the fraction of BLAGN that we select as LRDs.
The LRD fraction is $0.38 \pm 0.18$ at $3.1<z<4.6$ and $0.56 \pm 0.10$ at $4.6<z<7.3$, a $0.9\sigma$ difference. In the three high-redshift sub-bins it is $0.57 \pm 0.16$, $0.46 \pm 0.16$, and $0.64 \pm 0.17$, also consistent with being constant.
The low-redshift value is the one that depends on the broad-line sample definition. A selection that extends to $600\,{\rm km\,s^{-1}}$, with its correspondingly fainter floor, includes additional low-redshift non-LRDs and lowers it, while the high-redshift value barely changes. The absence of evolution therefore applies to broad lines above $800\,{\rm km\,s^{-1}}$. 

Our LRD selection is designed to be inclusive (Section~\ref{sec:lrd-selection}), so we check the result with stricter ones.
\citet{Hviding2025} membership gives $0.33 \pm 0.18$ and $0.45 \pm 0.09$ in the two redshift bins, a $0.6\sigma$ difference, and is also flat across the sub-bins.
\citet{deGraaff2026} gives $0.33 \pm 0.18$ and $0.46 \pm 0.09$, also a $0.6\sigma$ difference, but within $4.6<z<7.3$ it rises from $0.24 \pm 0.12$ at $4.6<z<5.29$ to $0.63 \pm 0.16$ at $5.29<z<6.55$, where F444W includes broad H$\alpha$.
The \citet{Kocevski2025} selection, which we apply with our compactness at 5100\,\AA\ (Section~\ref{sec:lrd_comparison}), gives $0.26 \pm 0.17$ and $0.37 \pm 0.09$ in the two bins. It is highest, $0.46 \pm 0.16$, at $5.29<z<6.55$, where broad \halpha\ falls in F444W and boosts $\beta_{\rm opt}$. With compactness measured in F444W instead, which also carries the line, this sub-bin rises to $0.70 \pm 0.15$. 
Likewise, we see the effect of \halpha\ contamination in F444W when applying the \citet{Barro2026} and \citet{Hainline2025} color selections.
Thus, selections that use bands with \halpha\ can present unphysical trends with redshift evolution and with \halpha\ luminosity (Section \ref{sec:lf_other}).

\subsubsection{Active fraction}
\label{sec:active_fraction_z}
We define the active fraction as $\Phi_{\rm class}/\Phi_{\rm galaxies}$: our completeness-corrected BLAGN number density divided by the \citet{Bouwens2021} galaxy UV luminosity function, both integrated in total-light (host+AGN) $M_{1450}$ from the bright end down to a common limit. 
The numerator is therefore limited in both \halpha\ and UV luminosity, so the active fraction is the fraction of galaxies brighter than the limit that host a BLAGN with $\log_{10}(L_{\rm H\alpha}/{\rm erg\,s^{-1}}) > 42.33$. 
We evaluate the galaxy luminosity function at the center of each sub-bin using the evolving Schechter fit of \citet[][their Section 4.2]{Bouwens2021}, which describes the redshift dependence of $\phi^*$, $M^*_{\rm UV}$, and $\alpha$ continuously across our redshift range. Since the ratio depends on the integration limit, we set it at a fixed fraction of the characteristic luminosity of the galaxy UV LF so that every sub-bin is compared at the same point relative to the galaxy population's own knee, $M_{\rm lim}(z) = M^*_{\rm UV}(z) + 2.5\,\log_{10}(1/f)$ with $f = 0.05$, taking $M^*_{\rm UV}(z)$ from the same fit (Table~\ref{tab:z_evolution}). Brighter cuts leave few sources per sub-bin, while fainter ones put $M_{\rm lim}$ below the faintest observed source in most sub-bins.
In particular, eight of the nine sources above the floor at $3.1<z<4.6$ and 29 of the 32 at $4.6<z<7.3$ are brighter than $M_{\rm lim}$.

The total active fraction is $0.0031 \pm 0.0014$ at $3.1<z<4.6$ and $0.012 \pm 0.005$ at $4.6<z<7.3$ ($1.8\sigma$), and the non-LRD active fraction is $0.0020 \pm 0.0012$ and $0.0054 \pm 0.0025$, a $1.3\sigma$ difference. Because many of our BLAGN are faint in the rest-frame UV, we also measure the active fraction within RUBIES in rest-frame optical total light. We divide the density of BLAGN above the \halpha\ floor by the number of RUBIES parent-catalog sources in the same redshift bin and survey volume and use $M_{5100}<-19.05$ in each case, because it corresponds to F444W$\,=28$ at $z=7.3$. The active fraction is then $0.008\pm0.003$ at $3.1<z<4.6$ and $0.023\pm0.005$ at $4.6<z<7.3$, a factor of 2.7 higher ($2.3\sigma$ with both Poisson noise and cosmic variance included; Appendix \ref{app:cosmic_variance}). The rise is driven by the LRDs ($2.5\sigma$), while the non-LRD active fraction rises by a factor of 1.9 ($1.1\sigma$). A limit 1\,mag brighter gives a larger rise, by a factor of 4.6. The higher active fraction at $4.6<z<7.3$ therefore does not depend on comparing to a UV-selected galaxy population, but the actual fraction remains sensitive to the comparison sample.
Nevertheless, given our relatively bright H$\alpha$ floor, these active fractions are consistent with other JWST BL selections
\citep[][their Figure 15]{Harikane2023}.

Across these tests, we see that the composition of the broad-line population does not change significantly with redshift, while the abundance of LRDs, and with it the total density and active fraction, is higher at $4.6<z<7.3$ at the $\sim$2$\sigma$ level. Of these findings, the higher LRD density and total active fraction are robust to whether or not we include the sources that fail the gold cuts. The constant composition, the higher total density, and the rising non-LRD active fraction depend on the few faint non-LRDs at $3.1<z<4.6$ near the floor. 

\begin{figure*}
    \centering
    \includegraphics[width=1\linewidth]{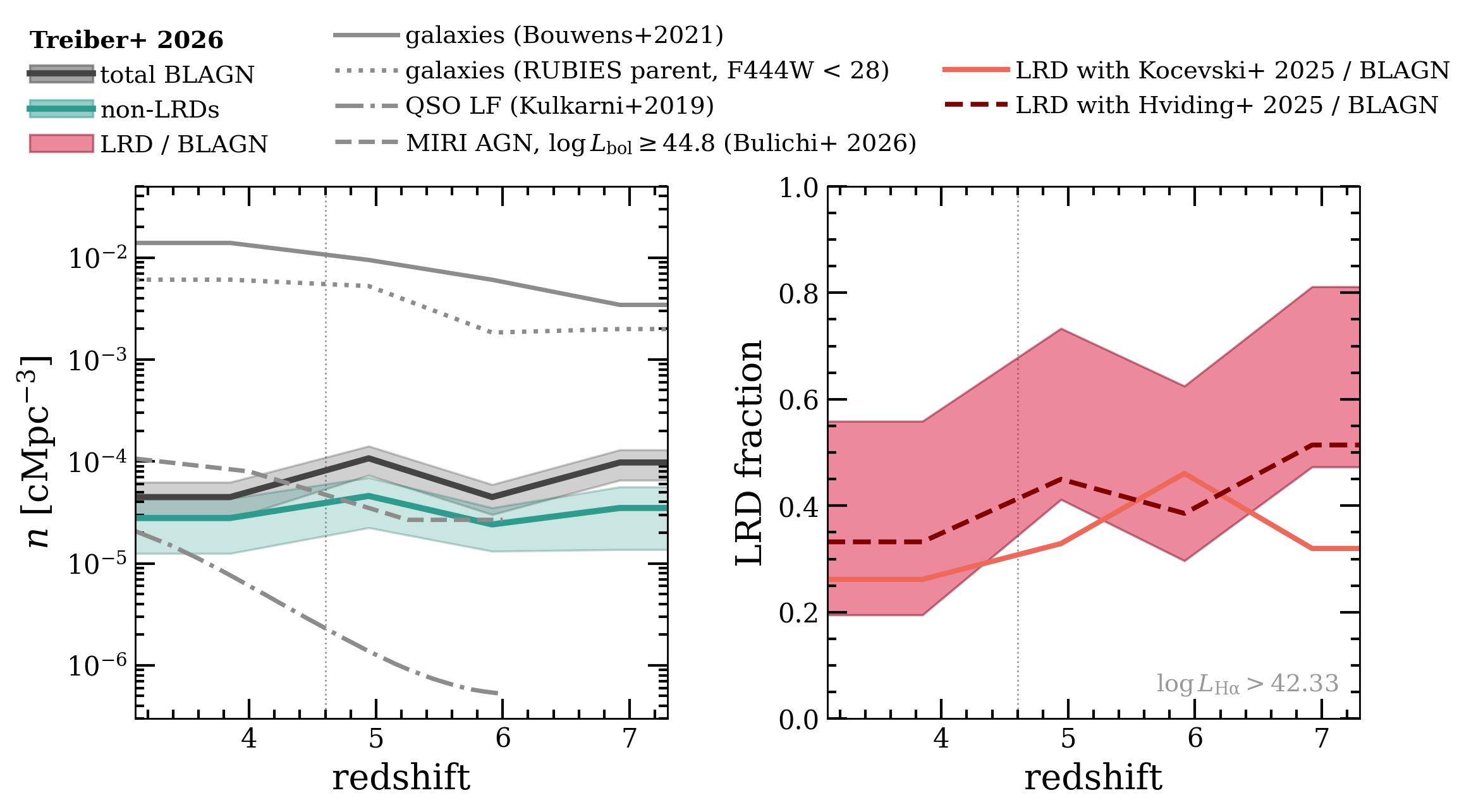}
    \caption{
    Redshift evolution of the BLAGN population across $3.1 < z < 7.3$, with $3.1<z<4.6$ as one bin and $4.6<z<7.3$ in three sub-bins; the dotted vertical line marks the boundary between our two independent selection runs.
    All quantities are completeness-corrected, and both panels are restricted to sources above a single \halpha\ luminosity floor ($\log_{10}(L_{\rm H\alpha}/{\rm erg\,s^{-1}}) = 42.33$), set by the 50\% recovery limit at the shallowest point of our injection grid ($z_{\rm test} = 7.3$) so that all sub-bins are matched to a common depth. Shaded bands span the $\pm 1\sigma$ uncertainty. \textit{Left:} comoving number density of the total BLAGN sample (black band) and of the non-LRD BLAGN alone (teal band). Gray lines show comparison populations: galaxies brighter than the active fraction limit $M_{\rm lim}(z)$ from the \citet{Bouwens2021} UV luminosity function (solid) and from the RUBIES parent catalog at F444W$\,<28$ without completeness correction (dotted), quasars from the \cite{Kulkarni2019} UV luminosity function integrated to $M_{1450}<-20.1$ (dash-dotted), and MIRI-selected AGN from the \citet{Bulichi2026} bolometric luminosity function above $\log_{10}(L_{\rm bol}/{\rm erg\,s^{-1}})=44.8$ (dashed, interpolated between their bin centers). The quasars and MIRI AGN span different luminosity ranges from our sample, so only the shapes of their curves should be compared to ours. \textit{Right:} LRD fraction of the BLAGN population using our own selection (red band), the \cite{Kocevski2025} slope criteria with our 5100\,\AA\ compactness cut, and \citet{Hviding2025} membership (dashed line) applied to the same sample.
    }
    \label{fig:z_evolution}
\end{figure*}
\begin{deluxetable*}{ccccccccccc}
\tabletypesize{\footnotesize}
\tablewidth{0pt}
\setlength{\tabcolsep}{2pt}
\tablecaption{Redshift evolution of the broad-line AGN population\label{tab:z_evolution}}
\tablehead{\colhead{$z$} & \colhead{$N$} & \colhead{$N_{\rm non\mbox{-}LRD}$} & \colhead{$n_{\rm BLAGN}$} & \colhead{$n_{\rm LRD}$} & \colhead{$n_{\rm non\mbox{-}LRD}$} & \colhead{$f_{\rm LRD}$} & \colhead{$f_{\rm LRD}^{\rm H25}$} & \colhead{$M_{\rm lim}$} & \colhead{$f_{\rm act}$} & \colhead{$f_{\rm act}^{\rm non\mbox{-}LRD}$} \\ \colhead{} & \colhead{} & \colhead{} & \colhead{($10^{-5}$\,cMpc$^{-3}$)} & \colhead{($10^{-5}$\,cMpc$^{-3}$)} & \colhead{($10^{-5}$\,cMpc$^{-3}$)} & \colhead{} & \colhead{} & \colhead{(mag)} & \colhead{($10^{-3}$)} & \colhead{($10^{-3}$)}}
\startdata
$3.10$ -- $4.60$ & 9 & 4 & $4.47\pm1.78$ & $1.68\pm0.90$ & $2.79\pm1.53$ & $0.38\pm0.18$ & $0.33\pm0.18$ & $-17.69$ & $3.07\pm1.38$ & $2.00\pm1.16$ \\
$4.60$ -- $7.30$ & 32 & 12 & $7.74\pm1.45$ & $4.34\pm1.04$ & $3.41\pm1.02$ & $0.56\pm0.10$ & $0.45\pm0.09$ & $-17.78$ & $11.83\pm4.56$ & $5.41\pm2.46$ \\
$4.60$ -- $5.29$ & 11 & 4 & $10.73\pm3.41$ & $6.14\pm2.47$ & $4.59\pm2.35$ & $0.57\pm0.16$ & $0.45\pm0.16$ & $-17.74$ & $10.32\pm4.27$ & $4.84\pm2.75$ \\
$5.29$ -- $6.55$ & 10 & 5 & $4.47\pm1.46$ & $2.06\pm0.96$ & $2.41\pm1.10$ & $0.46\pm0.16$ & $0.39\pm0.16$ & $-17.77$ & $6.81\pm3.26$ & $3.41\pm2.06$ \\
$6.55$ -- $7.30$ & 11 & 3 & $9.77\pm3.22$ & $6.27\pm2.42$ & $3.50\pm2.13$ & $0.64\pm0.17$ & $0.51\pm0.17$ & $-17.81$ & $26.01\pm15.39$ & $10.18\pm7.90$
\enddata
\tablecomments{All quantities are completeness-corrected and restricted to sources above the H$\alpha$ luminosity floor $\log_{10}(L_{\rm H\alpha}/{\rm erg\,s^{-1}}) = 42.33$ (Section~\ref{sec:z_evolution}). The last three rows split $4.6<z<7.3$ into sub-bins with equal numbers of sources. $n_{\rm LRD}$ is not shown in Figure~\ref{fig:z_evolution} but is included here. $f_{\rm LRD}$ uses our inclusive LRD selection and $f_{\rm LRD}^{\rm H25}$ the \citet{Hviding2025} spectroscopic LRD selection applied to the same sample. The active fraction $\Phi_{\rm class}/\Phi_{\rm galaxies}$ is integrated over $M_{1450}<M_{\rm lim}$, with $M_{\rm lim}$ corresponding to $0.05\,L^*(z)$ of the \citet{Bouwens2021} evolving galaxy UV luminosity function fit at the center of each sub-bin.}
\end{deluxetable*}
\section{Discussion}
\label{sec:discussion}
We have presented a sample of \total broad-line AGN over $3.1 < z < 8.7$ (Table~\ref{tab:blagn_sample}). Because we fit several lines simultaneously and leverage the SNR of PRISM when available (Section \ref{sec:bl_fitting_lines}), the sample reaches broad components down to $600\,{\rm km\,s^{-1}}$. Furthermore, the straightforward RUBIES targeting allows for reliable population conclusions.
We restrict the population analysis to $3.1<z<7.3$ and use only the gold sample of 82 sources in this range.
Since the excluded sources are faint, low-FWHM, and mostly low-redshift non-LRDs, this choice only drops one source above the \halpha\ floor. 
Still, it governs the faint end of the low-redshift non-LRD population (Sections~\ref{sec:sample_cuts} and \ref{sec:lf_lfs}).

However, the relationship between the LRDs and the remaining, non-LRD broad-line sources is unclear. It is possible that LRDs are not even accreting BHs \citep{Martins2026,Nandal2026,Zwick2026}. 
The non-LRDs may resemble low-redshift broad-line AGN, or they may be LRDs whose light is diluted by a more luminous host \citep[e.g.,][]{Sun2026}. They could also be LRDs viewed along less dust-obscured sightlines, in a picture in which LRDs are super-Eddington AGN \citep[e.g.,][]{MadauMaiolino2026a}. 
Because of these uncertainties, we present every quantity both for all BLAGN and for the non-LRD subsample. For the purposes of this discussion we largely treat the LRDs and non-LRDs as physically distinct, but we test this hypothesis in Paper II. We first ask how the LRD fraction and abundance change with redshift (Section~\ref{sec:disc_population}), and then compare the broad-line population, and the non-LRDs in particular as the closest analogs to ordinary AGN, to the wider AGN census (Section~\ref{sec:disc_literature}).

\subsection{The LRD Share of the Broad-Line Population}
\label{sec:disc_population}

\subsubsection{LRDs are about half of broad-line AGN, and nearly all compact ones}
\label{sec:disc_highfrac}
Two features of the LRD fraction deserve emphasis: it is roughly one half across the redshifts we probe, and it is close to unity among compact broad-line AGN.

First, above the \halpha\ floor of our redshift evolution analysis, LRDs account for 33--56\% of the broad-line population in both redshift bins, under both our inclusive definition and the spectroscopically pure \citet{Hviding2025} and \citet{deGraaff2026} ones (Section~\ref{sec:z_evolution}; Table~\ref{tab:z_evolution}). The photometric selections agree once we account for \halpha\ contamination (Section~\ref{sec:disc_selection}).

Second, the LRD fraction is close to unity among compact broad-line AGN.
Among broad-line AGN with $f_{\rm ps} \geq 0.25$, the LRD fraction is $0.87 \pm 0.13$ at $3.1<z<4.6$ and $0.96 \pm 0.04$ at $4.6<z<7.3$.

Compact blue non-LRDs are not the same set as the ``little blue dots'' \citep[LBDs;][]{Brazzini2026,Geris2026}. LBDs are defined by their continuum slopes ($\beta_{\rm UV}<-0.37$ and $\beta_{\rm opt}<0$), and most of our compact sources with $\beta_{\rm opt}<0$ still pass our color cut, so our inclusive class counts them as LRDs (Section~\ref{sec:lrd_space}). Of the 55 compact gold sources, 12 are LBDs with slopes measured from PRISM and 15 with photometric slopes, but only five and three of these, respectively, are non-LRDs. The LBDs therefore sit on both sides of our classification, but the majority are considered LRDs here. 

Regardless of the selection, compact blue BLAGN are rare: nearly every compact BLAGN is an LRD. This is difficult to reconcile with a picture in which non-LRDs are LRDs viewed along less dust-obscured sightlines \citep[e.g.,][]{MadauMaiolino2026a}, unless the obscuring material has a high covering factor. In such an orientation picture, an LRD seen along an unobscured sightline would appear as a compact, blue broad-line source, so the fair test is the compact subset, since the many clearly extended non-LRDs should not appear as LRDs from any viewing angle. 
Computing the covering factor as the completeness-corrected LRD fraction among compact broad-line AGN above the \halpha\ floor of Section~\ref{sec:z_evolution}, we get $\gtrsim 0.75$--$0.9$ ($1\sigma$ lower limits, with counting uncertainties). If we count LRDs with photometric LBD slopes as unobscured, this becomes $\gtrsim 0.5$--$0.7$. 
We assume that obscured and unobscured sightlines are equally likely to enter our sample at fixed intrinsic luminosity. Relaxing this assumption would, if anything, raise the required covering factor.

\subsubsection{The LRD share does not evolve significantly, but luminous LRDs become rarer}
\label{sec:disc_mix}
The composition of the broad-line population above $800\,{\rm km\,s^{-1}}$ does not change significantly over $3.1 < z < 7.3$: between our two redshift bins, the LRD fraction changes by $0.9\sigma$ ($0.6\sigma$ using \citealt{Hviding2025}). Including broad components down to $600\,{\rm km\,s^{-1}}$ adds low-redshift non-LRDs and would push the fraction toward a rise with redshift (Section~\ref{sec:z_evolution}). However, the LRD abundance has more evidence of change. The LRD density is a factor of 2.6 lower at $3.1<z<4.6$ ($1.9\sigma$; $1.5\sigma$ with \citealt{Hviding2025}; Section~\ref{sec:z_evolution}), while the non-LRD density is flat ($0.3\sigma$). 
The LRD decline holds regardless of which broad-line sample and corresponding floor we use, although its significance depends on the floor depth, so the decline toward lower redshifts is tentative.

Likewise, the total BLAGN active fraction is a factor of ${\sim}4$ higher at $4.6<z<7.3$ ($1.8\sigma$), and the non-LRD active fraction rises by a similar factor at $1.3\sigma$ (Section~\ref{sec:active_fraction_z}), although the non-LRD rise is sensitive to our gold cuts at low redshift.

The decline in LRD density is concentrated in the most luminous LRDs. Above the floor, LRDs with point-source $M_{5100} < -20.7$ (the brightest low-redshift optical LF bin; Table~\ref{tab:lfs}) have a density of $0.3^{+0.4}_{-0.2} \times 10^{-5}\,{\rm cMpc^{-3}}$ at $3.1<z<4.6$ (two sources) and $2.6^{+0.9}_{-0.7} \times 10^{-5}\,{\rm cMpc^{-3}}$ at $4.6<z<7.3$ (13 sources; 68\% Poisson intervals), a difference of a factor of 8 ($2.8\sigma$, or $2.6\sigma$ allowing for any threshold between $-22$ and $-19.7$), while there is no significant change among the fainter LRDs above the floor. This result holds using broad \halpha\ or total-light $M_{5100}$, and the \citet{Hviding2025} and \citet{Kocevski2025} classes also give factors of 5--9. The decline appears to continue to lower redshift, albeit with considerable uncertainty \citep[e.g.,][]{Kapoor2026}. At $2.10<z<2.55$, \citet{Ma2026b} find a number density $\sim35$ times below the $4\lesssim z\lesssim8$ value.
Luminous LRDs dominate their wide-area, ground-based selection, so this decline is most directly comparable to the one we find for our luminous subset.
The NIRSpec-selected \citet{Pan2026} LRDs also decline, with a density $\sim$2.5 times lower at $2.3<z<3.3$ than at $3.3<z<5.3$. 

This concentration is not smooth in redshift: seven of the 13 luminous LRDs at $4.6<z<7.3$ are at $6.7<z<7.3$. 
These seven fall in seven different MSA pointings, with four in UDS and three in EGS.
Poisson error still dominates over cosmic variance (Appendix~\ref{app:cosmic_variance}) in this context; adding it in quadrature lowers the significance by $0.1$--$0.2\sigma$. 
Excluding that sub-bin, changing the cut to $-21$, or removing H$\beta$+\oiii\ flux from the bands that bracket 5100\,\AA\ lowers the factor to 3--5, so the deficit is a $1.5$--$3\sigma$ result. 

Perhaps individual LRDs fade, so that sources luminous at $z \sim 5$--$7$ fall below our cut by $z \sim 3.5$ without leaving the class. 
However, this interpretation would require them to remain LRDs for 0.6--1 Gyr.
Alternatively, the lower-redshift LRDs may not have been LRDs at higher redshift, and vice versa.
Even if the LRD duty cycle is short, the luminous LRD phase may be confined to high redshift. A third possibility is that luminous LRDs at lower redshift are not selected because they are hidden by hosts that have grown around them \citep[e.g.,][]{Sun2026}, requiring a luminosity-dependent coevolution.

We note, though, that \citet{Bisigello2026} find \citet{Kocevski2025}-selected LRD candidates down to $z\approx0.3$ in \textit{Euclid} imaging, which covers $\sim$1500 times more area than RUBIES. Their volume densities at $1 < z < 2.5$ are comparable to JWST LRD densities at $4 < z < 6$, but their most robust candidates imply $\ll 1$ expected in the RUBIES footprint. Luminous LRDs may therefore persist to low redshift, but they are too rare per unit area for RUBIES to detect.

In summary, over the ${\sim}1.3$\,Gyr between $z\sim7$ and $z\sim3$, LRDs become less common by a factor of a few, at the $\lesssim2\sigma$ level, and this decline is carried by the most luminous sources. For broad lines above $800\,{\rm km\,s^{-1}}$, the LRD share of broad-line AGN does not clearly change. Whether the fraction varies depends on the faintest low-redshift non-LRDs, so the LRD result is the more robust one.

\subsubsection{How much of the LRD evolution is driven by selection?}
\label{sec:disc_selection}
Survey depth, minimum line width, and line contamination affect every selection of high-redshift broad-line AGN. Because our sample spans a wide range in $L_{{\rm H}\alpha}$ and FWHM and is corrected for completeness through $V_{\rm eff}$ (Section~\ref{sec:lf_veff}), we can test how much each drives the results above.

\paragraph{Targeting.} RUBIES prioritized red sources (Section \ref{sec:lf_rubies_selfunc}), so raw counts are skewed toward LRDs. The LRD and non-LRD mean targeting probabilities are 0.59 and 0.41, respectively.
The completeness correction lowers the LRD fraction from 0.61 to $0.51\pm0.09$ (Section \ref{sec:lf_other}), and targeting accounts for most of this change.

\paragraph{Depth and line width.} Slitless grism searches are mainly limited by depth, and some also impose compactness and color pre-selections \citep[e.g.,][]{Lin2026} that further disfavor non-LRDs. MSA searches reach fainter luminosities but often require FWHM $\gtrsim 800$--$1200$\,km\,s$^{-1}$ \citep[e.g.,][]{Hviding2025,Juodzbalis2025}.
Across the gold sample, line luminosity and FWHM do not separate the classes, so these selection effects should not strongly shape the split. However, in the lower-redshift bin, the non-LRDs have narrower broad H$\alpha$, and this difference is more dramatic when we include the sources that fail the gold cuts (Appendix~\ref{app:gold_full}), which are mostly low-redshift, low-FWHM non-LRDs. Higher FWHM thresholds could therefore preferentially remove non-LRDs, and the effect of depth remains unclear, especially because RUBIES spectra are relatively shallow. 

\paragraph{Line contamination.}
Because \halpha\ falls in F444W at $4.9<z<6.6$, LRD selections that use this filter for redness or compactness select more sources as LRDs in this redshift window, contributing to claims of redshift evolution and of a rising LRD fraction with $L_{{\rm H}\alpha}$ (Section~\ref{sec:lf_other}; Appendix~\ref{app:line_contamination}).
In our sample, the \citet{Kocevski2025} fraction at $5.29<z<6.55$ is $0.70 \pm 0.15$ with F444W compactness, and $0.46 \pm 0.16$ at 5100\,\AA, where only the $\beta_{\rm opt}$ boost remains (Figure~\ref{fig:z_evolution}).
\halpha\ enters our optical color, but with little effect on the classification: removing the line flux measured from the PRISM spectra moves only 10\% of the gold sources across the color cut, and none above the \halpha\ floor change class.

\subsubsection{The nature of the non-LRDs}
\label{sec:disc_interp}
The question remains: what are the non-LRDs? 
If non-LRDs were LRDs observed on less dusty or gas-rich sightlines, the rarity of compact blue BLAGN would imply a very high covering factor, and the extended non-LRDs would remain unexplained (Section~\ref{sec:disc_highfrac}).
A key alternative to the distinct-population interpretation is that many non-LRDs are LRDs with substantial host galaxies \citep[e.g.,][]{Sun2026}. 
For example, a strongly lensed pair of faint LRDs \citep{Yanagisawa2026} would be extended and red with our criteria. 
Host light lowers $f_{\rm ps}$, flattens the red rest-optical slope, and lowers the broad \halpha\ equivalent width. Those changes prevent LRD selection, and the non-LRDs are indeed less compact, bluer, and lower in broad \halpha\ equivalent width than the LRDs (Section \ref{sec:lf_other}; Appendix \ref{app:color_compactness}).

If some non-LRDs are host-diluted LRDs, the remaining non-LRDs may evolve more than their flat density suggests. The most likely contaminants are the red, extended non-LRDs, and they are most common where LRDs are more abundant: at $4.6<z<7.3$ they make up 9 of the 12 non-LRDs, while extended blue non-LRDs dominate at lower redshift. The flat non-LRD density (Section~\ref{sec:z_evolution}) combines these opposing trends: the extended red non-LRDs drop from $(2.5 \pm 0.9)$ to $(0.7 \pm 0.7) \times 10^{-5}\,{\rm cMpc^{-3}}$ toward lower redshift ($1.6\sigma$), while the extended blue ones, the closest to normal star-forming hosts, are more abundant at lower redshift ($0.8\sigma$). 
Which non-LRDs are host-diluted LRDs and which are more conventional AGN therefore remains unclear. The clearest candidates for conventional AGN are the compact blue non-LRDs, since host dilution cannot readily explain their color.

\begin{figure*}
    \centering
    \includegraphics[width=1\linewidth]{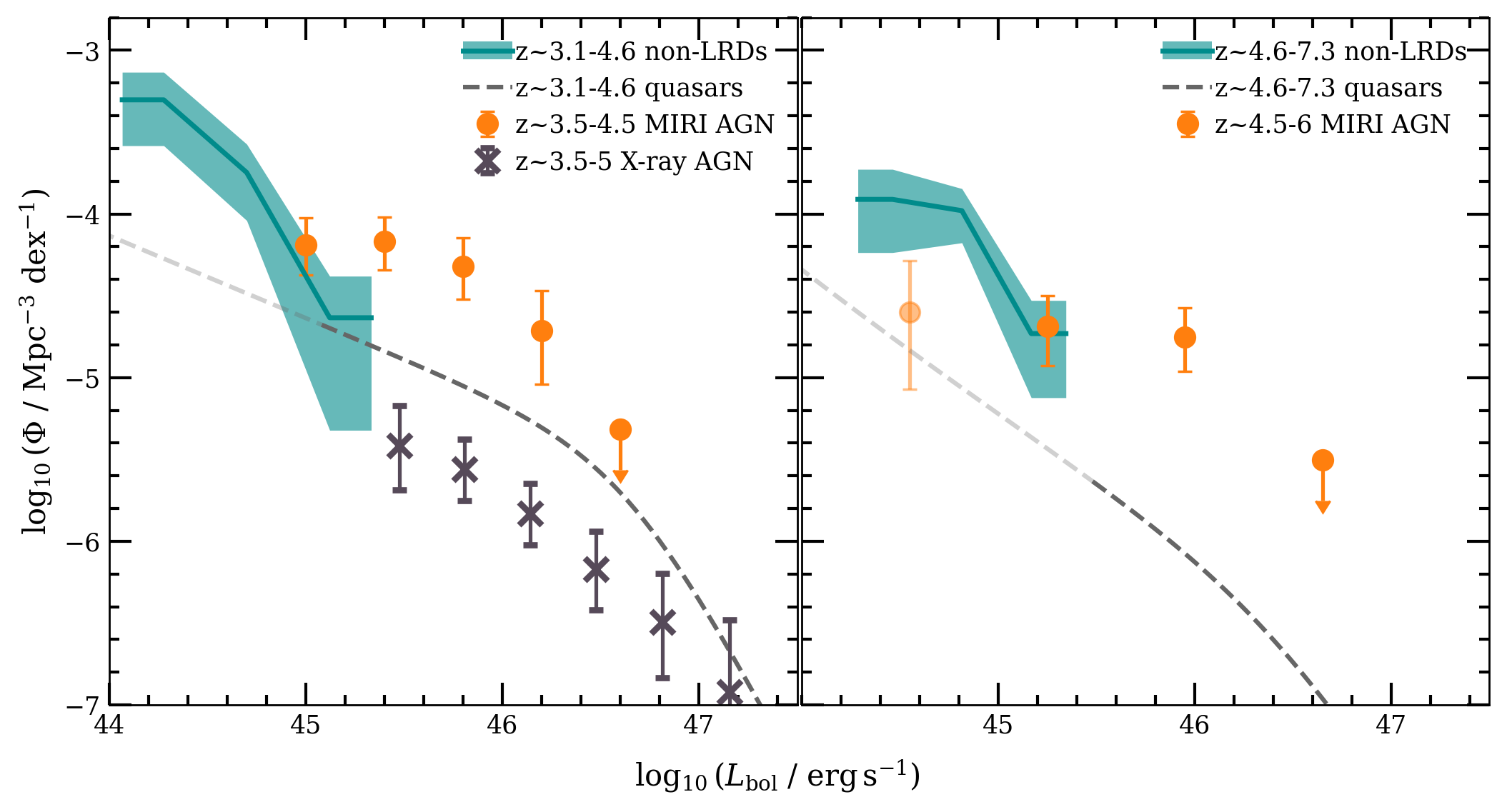}
    \caption{
    Bolometric luminosity function for our non-LRDs at $3.1<z<4.6$ (left) and $4.6<z<7.3$ (right), compared to quasars \citep[fit A of][]{Shen2020}, MIRI-selected AGN \citep{Bulichi2026} in their nearest redshift bin ($3.5<z<4.5$ and $4.5<z<6$), and, in the left panel, X-ray AGN at $3.5<z<5$ \citep{Aird2015}, converted with the \citet{Hopkins2007} bolometric correction (Section~\ref{sec:disc_bol_lf}). We lighten the \citet{Shen2020} curve fainter than the faintest UV data in their compilation ($M_{1450} = -21$ and $-22$, i.e., $\log_{10}(L_{\rm bol}/{\rm erg\,s^{-1}}) = 45.08$ and $45.46$), and the faintest MIRI point at $4.5<z<6$ because it uses a large completeness correction. Arrows are upper limits.
    }
    \label{fig:bol_lf}
\end{figure*}

In the compact blue quadrant (Figure \ref{fig:lrd_selection}), only one non-LRD per redshift bin sits above the \halpha\ luminosity floor.
Both are LBDs according to their PRISM slopes.
EGS-50052 ($z=5.24$, CEERS 2782 in \citealt{Kocevski2023}) is the most point-like non-LRD at $4.6<z<7.3$ ($f_{\rm ps}=0.86$). It is blue in the rest-frame optical, and its broad \halpha\ luminosity is five times that of the next most compact non-LRD. Its low-redshift counterpart, EGS-15825 ($z=3.67$), has the most luminous broad \halpha\ of any non-LRD at $3.1<z<4.6$ ($\log_{10}(L_{{\rm H}\alpha}/{\rm erg\,s^{-1}})=43.02$, FWHM $\approx5000\,{\rm km\,s^{-1}}$). It therefore sets the bright end of our low-redshift bolometric luminosity function (Figure~\ref{fig:bol_lf}). These two sources are the closest analogs in our sample to unobscured quasars, though \citet{Mascia2026} include EGS-50052 among the compact blue emitters that they interpret as LRDs viewed at low column density. 
Such sources could also be LRDs that have evolved to lower column density \citep{Matthee2026,Naidu2026}.

EGS-50052 also shows the clearest two-component forbidden lines in our sample.
We interpret this second forbidden-line component (FWHM $\sim800$\,km\,s$^{-1}$) as an outflow. 
EGS-15825 likewise prefers another component but has no \oiii\ coverage. Only three gold sources pass the same test, each at lower significance: the non-LRDs EGS-9809 ($z=5.68$) and EGS-8488 \citep[$z=8.68$,][]{Larson2023}, and the LRD EGS-55604 \citep[$z=6.98$,][]{Wang2025}.

Among the extended red non-LRDs, not every source looks consistent with being a host-diluted LRD. Most notably, EGS-9809 is compact in F444W, which includes its broad H$\alpha$, but extended at rest-frame 5100\,\AA. Of the gold sources at $4.6<z<7.3$, it is the reddest in both the rest-frame UV and optical slopes and it has the largest gap between UV and optical luminosity. It also has an outflow and very broad \halpha.
A reddened continuum, a luminous broad line, an extended host, and a fast \oiii\ outflow together resemble the dust-reddened quasars at lower redshift \citep{Glikman2012,Zakamska2016,Perrotta2019}.
There are therefore clear outflows at both extremes of the non-LRD population, but they are rare overall at our depth and line coverage.

Still,
X-ray and variability studies suggest that the JWST $z\gtrsim3$ broad-line population may differ from local AGN. Stacks of JWST broad-line AGN remain undetected in deep Chandra data \citep{Maiolino2025,Comastri2026}, and the limited multi-epoch data show little variability  \citep{Kokubo2025,Liu2026v}. We address the X-ray behavior of this sample in Paper II. 

The non-LRDs may be a mixed class. For most of the extended ones, host-diluted LRDs and host-diluted regular AGN yield the same observables here. Because our selection is built from features that host light suppresses, it cannot distinguish these two interpretations; MIRI photometry and X-ray constraints (Paper II) and deeper spectroscopy are needed to do so.

\subsection{Comparison to the Wider AGN Census}
\label{sec:disc_literature}
Unlike the quasar selections that defined the pre-JWST $z>3$ census
(Section~\ref{sec:intro}), our BL selection requires neither compactness nor a blue rest-UV color. We therefore compare our sample
first to UV-selected quasars, then to AGN selected at other wavelengths via the
bolometric luminosity function.

\subsubsection{UV-selected quasars}
\label{sec:disc_quasars}
Removing the host dims $M_{1450}$ by $2.2$ magnitudes on average (arrows in Figure~\ref{fig:lfs}), so the bright end of a total-light UV luminosity function for a sample like ours \citep[e.g.,][]{Matthee2024,Taylor2025} is set by the hosts rather than the AGN. In point-source $M_{1450}$, our brightest BLAGN bin at $4.6<z<7.3$ is roughly three orders of magnitude more abundant than the faintest, host-negligible SHELLQs quasars \citep{Matsuoka2018}, and our brightest source is three and a half magnitudes fainter.

At $z\sim4$, HSC quasars reach $M_{1450}\approx-22$ \citep{Akiyama2018}, within half a magnitude of our brightest point source at $3.1<z<4.6$. The gap in number density is correspondingly smaller than at $z\sim6$: the faintest HSC bin is $\sim$1.6\,dex below our brightest point-source bin, consistent with UV selection missing host-dominated and reddened AGN at the faint end. At $z\gtrsim5$, wide-area JWST grism surveys \citep[e.g., COSMOS-3D;][]{Lin2026} will close the remaining gap. At $3<z<5$, however, broad \halpha\ lies beyond ground-based $K$ band and \textit{Euclid}/NISP, and \textit{Euclid} photometric LRD selection currently reaches only $z\lesssim3.6$ \citep{Bisigello2026}.

The redshift evolution offers a second comparison. The \citet{Kulkarni2019} quasar density is integrated to $M_{1450} < -20.1$, the \citet{Bulichi2026} MIRI AGN density above $\log_{10}(L_{\rm bol}/{\rm erg\,s^{-1}}) = 44.8$, and ours is defined by the \halpha\ floor (Table~\ref{tab:z_evolution}), so their relative normalization is not so meaningful, but the shapes are. The quasar density falls by ${\sim}1.2$\,dex between the centers of our two redshift bins, and the MIRI AGN density by a factor of $\sim$3 from $3.5<z<4.5$ to $4.5<z<6$. Meanwhile, ours is a factor of $\sim$1.7 higher in the high-redshift bin, a $1.4\sigma$ difference between the two bins, and the non-LRD density alone differs between the bins by only $0.3\sigma$, consistent with flat to $z=7.3$.
Neither of our populations declines toward high redshift at anything close to the quasar rate, whether or not we include the broad components below $800\,{\rm km\,s^{-1}}$.
Faint broad-line AGN therefore follow neither the quasar population nor the galaxy population \citep{Madau2014,Bouwens2021,Weaver2023,Stefanon2021} in a simple way.

\subsubsection{The bolometric luminosity function}
\label{sec:disc_bol_lf}
To compare against AGN selected at other wavelengths, we convert our non-LRD \halpha\ LF to a bolometric one (Figure~\ref{fig:bol_lf}), converting $L_{\rm H\alpha,broad}$ to $L_{5100}$ with \cite{Greene2005} and using $L_{\rm bol} = 10.33\,L_{5100}$ \citep{Richards2006}. While the substantial uncertainty on LRD bolometric corrections \citep{Greene2026} may extend to (a subsample of) these objects, the specific choice of standard AGN $L_{\rm bol}/L_{\rm H\alpha,broad}$ does not change our qualitative conclusions relative to the quasar and X-ray luminosity functions. It may matter more for the comparison to MIRI-selected AGN.
Converting instead with the \citet{Shen2020} luminosity-dependent $B$-band correction, or with $L_{\rm bol}=130\,L_{\rm H\alpha}$ \citep{SternLaor2012}, shifts every offset quoted below by at most $0.3$\,dex.
We compare to the \citet{Shen2020} bolometric luminosity function, the X-ray-selected AGN of \citet{Aird2015}, converted with the \citet{Hopkins2007} bolometric correction that \citet{Aird2015} adopt ($L_{\rm bol}/L_{2-10\,\rm keV} \approx 20$--$110$, over $L_{\rm bol} = 10^{44}$--$10^{47}\, \rm erg\,s^{-1}$), and the MIRI-selected AGN of \citet{Bulichi2026} from the MEOW survey \citep{Leung2026}, whose $L_{\rm bol}$ is the intrinsic accretion-disk luminosity from the CIGALE fitting.

We use the non-LRDs because they are the closest we can come to a sample of ``normal'' AGN. However, misclassification can go in both directions. A host-dominated LRD can be counted as a non-LRD (Section~\ref{sec:disc_interp}) and a normal compact red AGN as an LRD (Section~\ref{sec:lrd_space}). The non-LRD luminosity function is therefore our best available estimate of the normal AGN luminosity function, but does not provide a strict upper or lower limit on it.

Three features of Figure~\ref{fig:bol_lf} stand out.
First, our non-LRDs probe $\log_{10}(L_{\rm bol}/{\rm erg\,s^{-1}}) \sim 44$--$45.3$, fainter than nearly all of the UV-selected quasars that dominate the \citet{Shen2020} fit at these redshifts. Only our brightest bin at $3.1<z<4.6$ reaches the faintest UV-selected quasars in the \citet{Shen2020} compilation, and there the two agree.

Second, even this subsample of the BLAGN sits up to ${\sim}1$\,dex above the extrapolated quasar LF and, at $3.1<z<4.6$, above the \citet{Aird2015} X-ray-selected AGN. 
Both offsets are conservative with respect to the gold cuts: the excluded non-LRDs would add to the faintest low-redshift bin and raise it. 
The X-ray comparison rests on our brightest low-redshift bin ($\log_{10}(L_{\rm bol}/{\rm erg\,s^{-1}})=44.9$--$45.3$, two sources), the only one that reaches the luminosities of the X-ray data. However, its offset depends on the hard X-ray bolometric correction. Extrapolating the two faintest \citet{Aird2015} points to the center of this bin, it sits $0.6$\,dex above them with the \citet{Hopkins2007} correction and $0.8$\,dex above with the corrections of \citet{Lusso2012} and \citet{Duras2020}, which place the faintest X-ray point inside the bin. Our alternative \halpha\ conversions change this by $-0.13$ to $+0.04$\,dex, so across all combinations the offset is $0.5$--$0.8$\,dex, with a consistent sign but only $0.7$--$1.2\sigma$ significance for two sources. An offset in this direction is expected if a substantial fraction of JWST broad-line AGN are X-ray weak or heavily absorbed \citep{Yue2024,Ananna2024}.

Third, our $4.6 < z < 7.3$ non-LRD density matches the \citet{Bulichi2026} MIRI-selected AGN luminosity function at $4.5<z<6$ where they overlap, and our fainter bins sit ${\sim}0.6$--$0.7$\,dex above its faintest point, which we lighten because of its low completeness. Mid-infrared selection is designed to recover both obscured and unobscured AGN, so a complete MIRI census should sit above a broad-line census by a factor of $1/(1 - f_{\rm obsc})$, where $f_{\rm obsc}$ is the obscured fraction. X-ray studies at $z > 3$ favor high obscured fractions \citep{Vito2018}, as does \citet{Bulichi2026} when comparing this MIRI LF to the quasar one, finding $f_{\rm obsc} \approx 0.87$ at $3.5<z<4.5$ and $0.96$ at $4.5<z<6$ for $\log_{10}(L_{\rm bol}/{\rm erg\,s^{-1}}) = 45.5$--$46$. At $3.1<z<4.6$ the MIRI LF does sit above our brightest non-LRD bin, by ${\sim}0.45$\,dex at $\log_{10}(L_{\rm bol}/{\rm erg\,s^{-1}}) \approx 45.1$, which corresponds to $f_{\rm obsc} \approx 0.65$ if the two bolometric corrections agree. At $4.6<z<7.3$, we instead find comparable densities from broad-line non-LRDs alone, suggesting one or more of the following. 

First, the MIRI selection may be incomplete at these luminosities, even after correction. At $L_{\rm bol} \lesssim 10^{45}\,{\rm erg\,s^{-1}}$, host stellar and dust emission increasingly dilutes the mid-infrared colors used to identify AGN, and \citet{Bulichi2026} already estimate only $12$--$21\%$ completeness at $\log_{10}(L_{\rm bol}/{\rm erg\,s^{-1}}) = 44.2$--$44.9$ and $4.5<z<6$. 
Second, the obscured fraction at these luminosities and redshifts may be substantially lower than those measured or extrapolated at higher luminosity.

Third, the high-redshift non-LRDs may be increasingly contaminated by LRD-like objects that fail our LRD selection.
At $4.6<z<7.3$ the non-LRDs are dominated by extended red sources (Section~\ref{sec:disc_interp}). Four of the nine are compact in F444W and all nine have point-source fractions that rise steeply with wavelength across 5100\,\AA, as expected for a red point source with a bluer extended host. If these are LRDs whose rest-optical light is diluted by their hosts, they would raise our non-LRD density relative to MIRI in two ways: only some LRDs are recovered by mid-infrared AGN selection \citep{Bulichi2026}, and a standard AGN bolometric correction would overestimate their $L_{\rm bol}$ \citep{Greene2026}. 

Another possibility is that there is substantial disagreement between our \halpha-based $L_{\rm bol}$ and the CIGALE-based $L_{\rm bol}$ of \citet{Bulichi2026}. Because our luminosity function is steep, even a small offset would substantially change the implied $f_{\rm obsc}$ at fixed $L_{\rm bol}$.
These explanations are not mutually exclusive, but our sample offers a direct way to separate them, because it is selected independently of its infrared properties and lies within the MINERVA and PRIMER footprints. Measuring what fraction of our non-LRDs a MIRI selection recovers, as a function of $L_{\rm bol}$ and host contribution, calibrates the completeness of mid-infrared AGN selection in exactly the regime where Figure~\ref{fig:bol_lf} shows the tension. 
With the available MIRI imaging, we carry out an initial version of this test in Paper II. 

Even the non-LRDs alone, with the most exclusive definition of a non-LRD we can make, sit above the extrapolated quasar luminosity functions and, at $4.6<z<7.3$, at or above the faint end of the MIRI-selected AGN. 
Where the quasar luminosity function is directly measured, at the bright end of our $3.1<z<4.6$ sample, the two agree.
The non-LRDs are a deliberately conservative subset that, pending a better understanding of their nature (including through Paper II), is the best available candidate for a ``normal'' AGN luminosity function at these redshifts.
Moderate-luminosity broad-line AGN at these redshifts are therefore more abundant than pre-JWST extrapolations implied, independent of how LRDs are counted.
In future work, our measurements will anchor forward
models of the early black hole population, from semi-empirical models that
populate galaxies with black holes \citep[e.g.,][]{Volonteri2017} to joint fits with mid-infrared and X-ray selections that
test orientation, obscuration, and host dilution.

\section{Summary}
\label{sec:conclusions}
JWST spectroscopy has uncovered broad-line AGN at $z>3$ at luminosities well below those of quasar samples. Turning these detections into new constraints on black hole growth requires measurements of how many there are at a given luminosity, what fraction of galaxies host one, and how the answers change across cosmic time. These numbers have been out of reach not for lack of sources but for lack of an invertible selection.

We have therefore presented a broad-line selected AGN sample in RUBIES, a survey whose targeting depends on catalog quantities and can therefore be inverted, and combined it with an empirical characterization of our own broad-line selection to measure completeness-corrected luminosity functions, LRD fractions, and active fractions over $3.1<z<7.3$. Our main results are as follows.

\begin{itemize}
    \item We identify \total broad-line AGN over $3.1<z<8.7$ with $\rm FWHM>600\,km\,s^{-1}$, and base our population analysis on the gold sample of 82 sources at $3.1<z<7.3$. 
    \item A two-dimensional space of rest-optical point-source fraction and color recovers essentially every source selected by the major literature photometric LRD selections, with no rest-UV information required.
    \item Above a matched \halpha\ luminosity floor ($\log_{10}(L_{\rm H\alpha}/\rm erg\,s^{-1})=42.33$), the completeness-corrected LRD fraction among broad-line AGN is $0.51\pm0.09$. It is $0.38\pm0.18$ at $3.1<z<4.6$ and $0.56\pm0.10$ at $4.6<z<7.3$, and $0.33\pm0.18$ and $0.45\pm0.09$ under the spectroscopically pure \citet{Hviding2025} selection. LRDs make up roughly half of broad-line AGN with no significant redshift evolution. Among compact broad-line AGN, the LRD fraction is $0.87\pm0.13$ and $0.96\pm0.04$ in the two bins. Thus, if the compact blue AGN are LRDs seen along less obscured sightlines, a covering factor of $\gtrsim0.75$--$0.9$ is required.
    \item Toward lower redshift, the LRD density falls by a factor of 2.6 ($1.9\sigma$) while the non-LRD density stays flat and the active fraction falls from $0.012\pm0.005$ to $0.0031\pm0.0014$. The LRD decline is driven by the most luminous LRDs (point-source $M_{5100}<-20.7$), which are a factor of $8$ rarer at $3.1<z<4.6$, while fainter LRDs persist at roughly their high-redshift density.
    \item The LRD fraction shows no significant trend with broad \halpha\ luminosity, although the five most luminous broad-line AGN at $4.6<z<7.3$ are all LRDs. At $3.1<z<4.6$, non-LRDs are overrepresented at low FWHM, so samples with broader minimum widths should return more LRD-dominated populations. Selections that measure color or compactness in F444W, which includes \halpha\ at $4.9<z<6.6$, produce spurious trends with redshift and \halpha\ luminosity. Both effects account for part of the spread in published LRD fractions.
    \item We present completeness-corrected luminosity functions in broad \halpha\ luminosity, $M_{1450}$, and $M_{5100}$ for all BLAGN, the non-LRDs, and the LRDs (Table~\ref{tab:lfs}), measuring the continuum luminosities from a point-source component to remove host starlight. At $4.6<z<7.3$, our brightest broad-line AGN are roughly three orders of magnitude more abundant and three and a half magnitudes fainter than the faintest SHELLQs quasars. Even the non-LRDs alone sit up to ${\sim}1$\,dex above the extrapolated quasar bolometric luminosity function, tentatively above the X-ray-selected AGN at $3.1<z<4.6$, and, at $4.6<z<7.3$, match or exceed the faint end of the MIRI-selected AGN luminosity function. This implies that mid-infrared selection is incomplete at these luminosities, that the bolometric corrections are inaccurate, that the obscured fraction is lower than extrapolated from brighter AGN, or that the high-redshift non-LRDs include LRDs whose rest-optical light is diluted by their hosts.
\end{itemize}
We report the effective volumes underlying these numbers (Table~\ref{tab:blagn_properties}), so that other volume-corrected quantities can be derived from this sample. The sample is also unusually well positioned for questions we do not address here. The first is what the non-LRDs are. They include close analogs of unobscured and dust-reddened quasars, but most of the extended ones could be either LRDs seen with a larger host contribution or host-diluted ordinary broad-line AGN. The selection alone cannot distinguish these options. The second is the hosts themselves. The deep multi-wavelength imaging in EGS and UDS, now including MINERVA medium bands and MIRI, makes this one of the few high-redshift AGN samples where stellar masses, star formation rates, and morphologies can be measured for a population with a known selection function. The third is that a sample selected purely on broad emission lines is a ground truth against which other selection methods can be tested, including the completeness of mid-infrared AGN selection in the regime where our non-LRDs meet the MIRI luminosity function. We begin to address these questions in Paper II.

\begin{acknowledgments}
HT thanks Michael Strauss for helpful discussions on completeness corrections for the luminosity function.

HT acknowledges support by the National Science Foundation Graduate Research Fellowship Program under Grant DGE-2039656. 
Any opinions, findings, and conclusions or recommendations expressed in this material are those of the authors and do not necessarily reflect the views of the National Science Foundation.

REH acknowledges support by the German Aerospace Center (DLR) and the Federal Ministry for Economic Affairs and Energy (BMWi) through program 50OR2403 `RUBIES'.

AdG acknowledges funding by the European Union (ERC, FIRST-GIANTS, 101221926). AdG is supported by the Lise Meitner Excellence program of the Max Planck Society.

The data products presented
herein were retrieved from the Dawn JWST Archive (DJA). DJA is an initiative
of the Cosmic Dawn Center (DAWN).
This work is based on observations made with the NASA/ESA/CSA James Webb Space Telescope. The data
were obtained from the Mikulski Archive for Space Telescopes at the Space
Telescope Science Institute, which is operated by the Association of Universities for Research in Astronomy, Inc., under NASA contract NAS 5-03127 for JWST. These observations are associated with programs \#1345, \#1837, \#2234, \#2514, \#2750, \#3990, and \#4233. Support for program \#4233 was provided by NASA through a grant from the Space Telescope Science Institute,
which is operated by the Association of Universities for Research in Astronomy, Inc., under NASA contract NAS 5-03127.

We acknowledge the following software packages, which were instrumental in this work: \texttt{Astropy} \citep{Astropy2013,Astropy2018,Astropy2022}, \texttt{Matplotlib} \citep{Matplotlib2007}, \texttt{NumPy} \citep{Numpy2011}, \texttt{pandas} \citep{pandas}, \texttt{pysersic} \citep{Pasha2023}, and \texttt{unite} \citep{unite}.
The authors used Claude (Anthropic) to assist with some aspects of code development. All AI-assisted content was verified by the authors, who take full responsibility for the accuracy and integrity of this work.
\end{acknowledgments}

\appendix

\section{The Broad-Line Sample}
\label{app:bl_fits}

\begin{figure}[h]
    \centering
    \includegraphics[width=0.9\columnwidth]{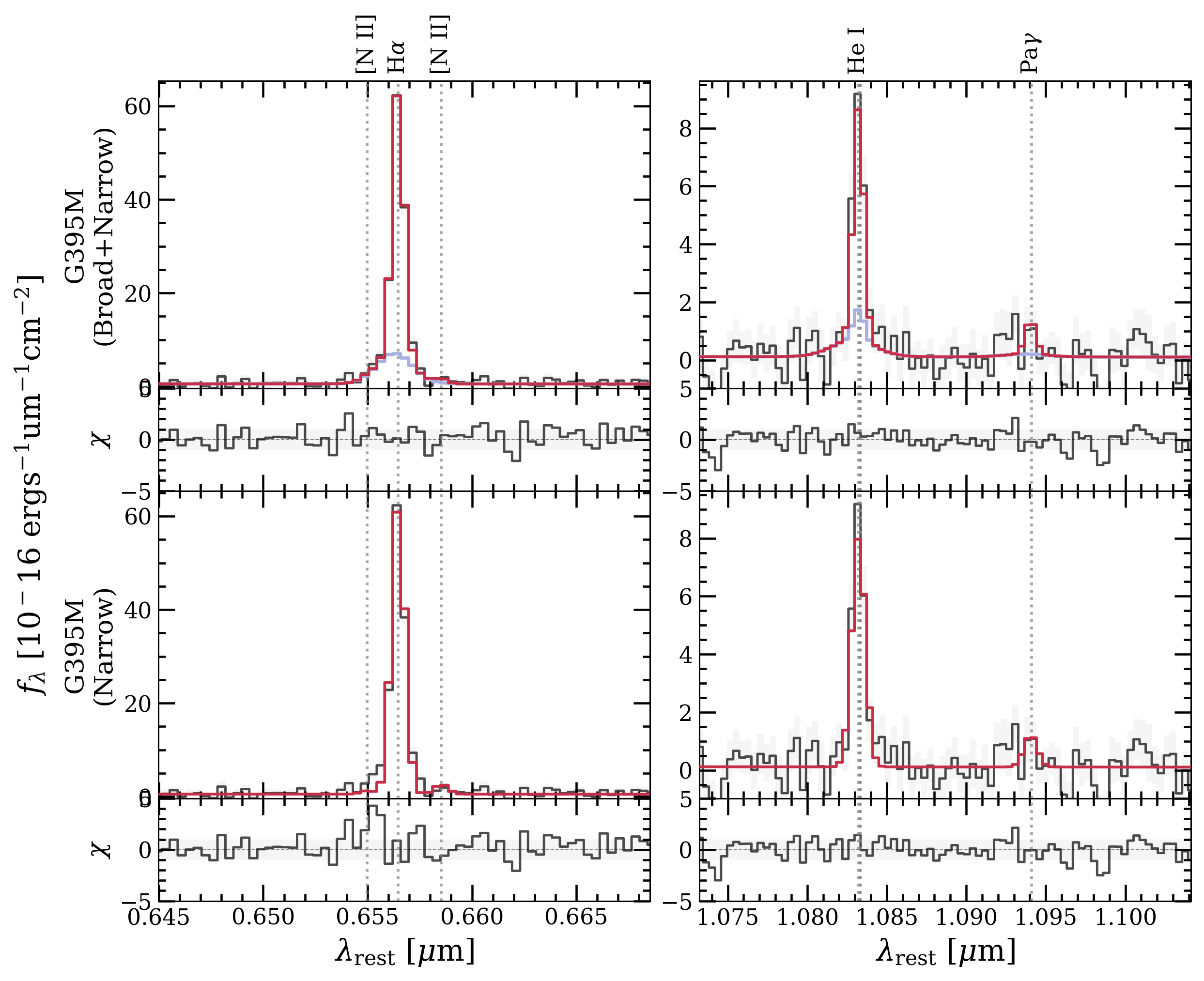}
    \caption{Narrow+broad (top) and narrow-only (bottom) fits to the G395M spectrum of RUBIES-UDS-39136 ($z=3.47$), a non-LRD with a broad component of $\rm FWHM = 880^{+190}_{-140}\,km/s$, below the $1200\,\rm km/s$ threshold of \citetalias{Hviding2025}. The data are in black, with the total model in red and the broad component in blue; the residual panels below each fit show $\chi$. Left: \halpha\ and \nii, where the narrow-only fit leaves residuals in the \halpha\ wings that the broad component removes. Right: \hei$\lambda$10833 and Pa$\gamma$, which share the broad FWHM and add constraining power. The source also has a PRISM spectrum and further rest-NIR lines that are included in the fit but not shown.}
    \label{fig:example_fit}
\end{figure}

\begin{figure*}[h]
    \centering
    \includegraphics[width=1\linewidth]{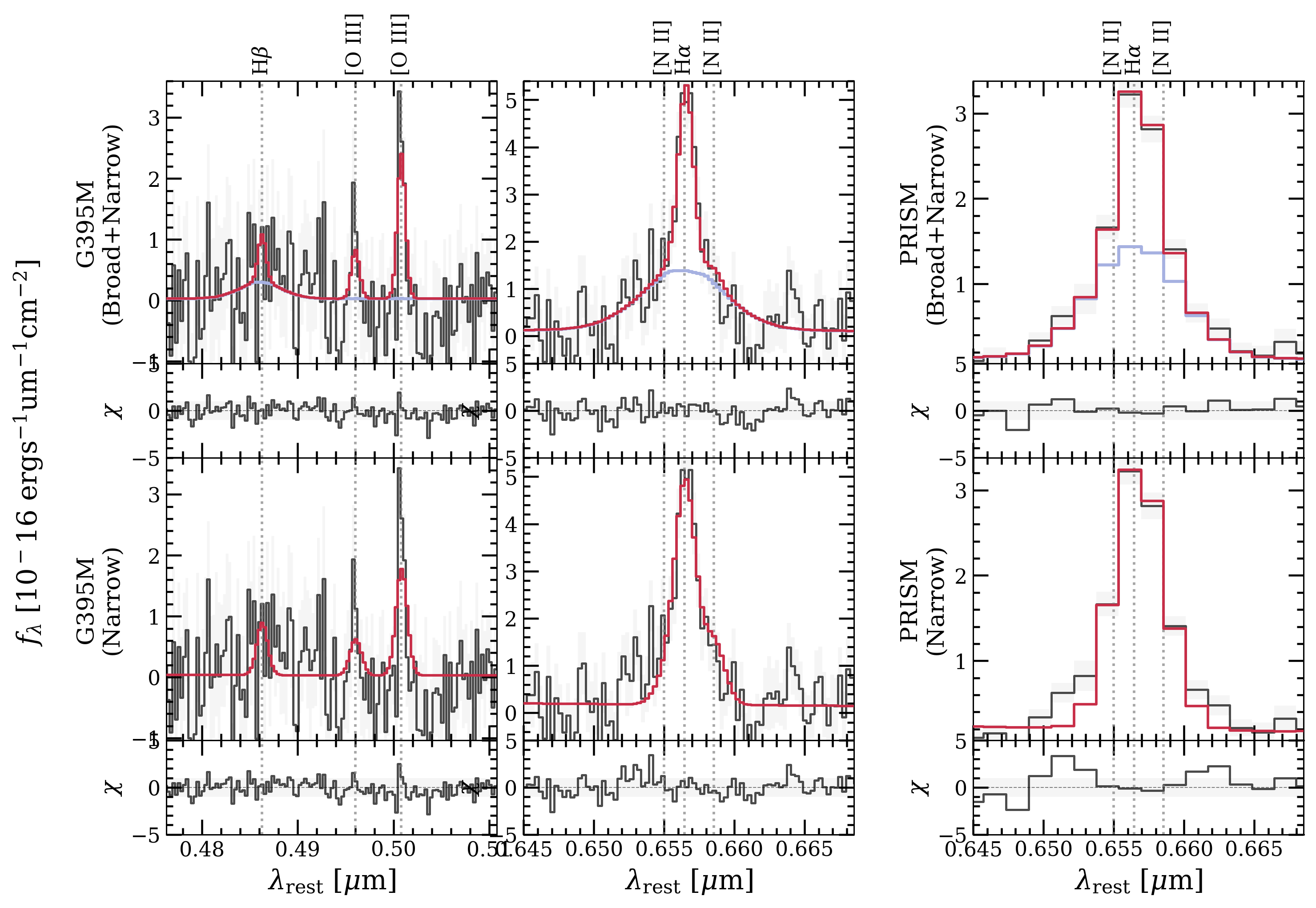}
    \caption{As Figure~\ref{fig:example_fit}, for the LRD RUBIES-UDS-166271 ($z=5.08$), fit jointly in G395M (left and center: H$\beta$ and \oiii, \halpha\ and \nii) and PRISM (right: H$\alpha$). The broad component has $\rm FWHM = 3240^{+450}_{-380}\,km/s$. At this S/N the broad wings of \halpha\ are only marginally visible in the G395M residuals of the narrow-only fit, while the narrow-only fit leaves coherent residuals on both sides of the PRISM line profile.
    The narrow-only fit also fails to provide a good fit to the G395M \oiii.
    }
    \label{fig:example_fit_prism}
\end{figure*}

Figures~\ref{fig:example_fit} and \ref{fig:example_fit_prism} show two additional examples of our fits. RUBIES-UDS-39136 ($\rm FWHM \approx 880\,km/s$) is one of the low-FWHM sources that falls below the $1200\,\rm km/s$ threshold of \citetalias{Hviding2025}, and RUBIES-UDS-166271 ($\rm FWHM \approx 3200\,km/s$) is an LRD whose broad line detection leverages the joint grating--PRISM fitting. Neither one is in the \citetalias{Hviding2025} sample. 

Figures~\ref{fig:ha_gallery_1} and \ref{fig:ha_gallery_2} show the broad line and F444W cutout of every BL source in the sample, ordered by broad H$\alpha$ luminosity. Most panels show G395M H$\alpha$. For the five sources whose H$\alpha$ falls in the G395M detector gap or outside its wavelength range, we show PRISM H$\alpha$ instead. The three sources at $z>8.3$ have no H$\alpha$ coverage, so we plot their G395M H$\beta$.

\begin{figure*}
    \centering
    \includegraphics[width=1\linewidth]{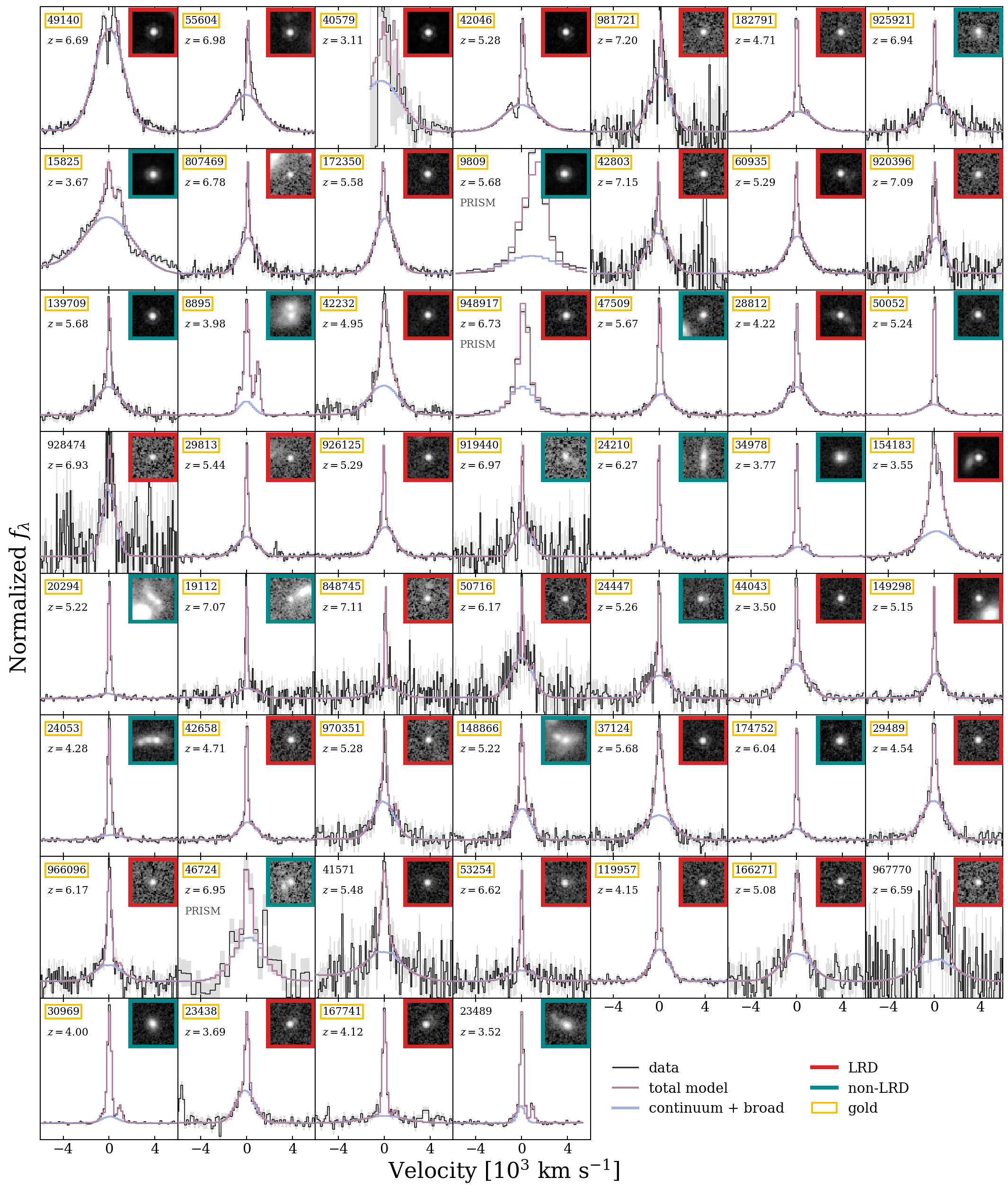}
    \caption{Broad-line fits for the full sample, ordered by decreasing broad H$\alpha$ luminosity (this figure and Figure~\ref{fig:ha_gallery_2}). Each panel shows the data (black, with $1\sigma$ uncertainties in gray), the total model (mauve), and the continuum plus broad component (lavender), in velocity relative to the line at the systemic redshift. We indicate in gray text if panels show PRISM \halpha\ or G395M H$\beta$ rather than G395M H$\alpha$. While we show G395M H$\alpha$ when possible, some fits rely on the evidence for the broad component in the PRISM.
    The inset in each panel is the F444W cutout with an asinh stretch.
    The inset panels are outlined in red for LRDs and teal for non-LRDs. Sources in the gold sample have a yellow box around their ID. }
    \label{fig:ha_gallery_1}
\end{figure*}

\begin{figure*}
    \centering
    \includegraphics[width=1\linewidth]{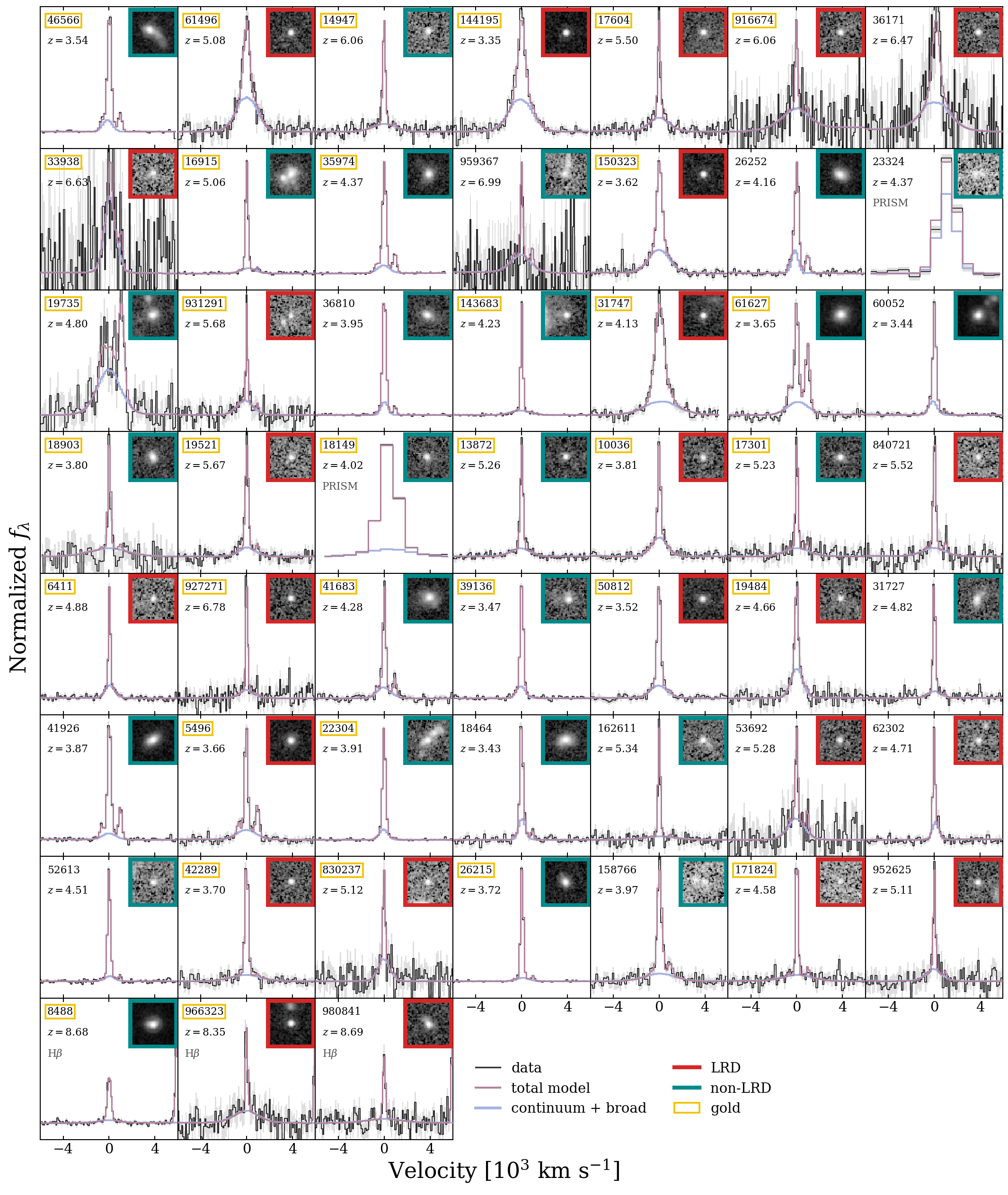}
    \caption{Continuation of Figure~\ref{fig:ha_gallery_1}, for the remaining sources.}
    \label{fig:ha_gallery_2}
\end{figure*}

\subsection{Comparison to Previous RUBIES Samples}
\label{app:bl_comparison}

We compare our sample to the broad-line AGN samples of \citetalias{Hviding2025} and \citet{Taylor2025}, which use different reductions and fitting choices for selecting BLAGN in RUBIES.

35 of our broad-line sources are not in \citetalias{Hviding2025}. Of the 35, 12 have a measured broad FWHM below $1200\,\rm km/s$, which is the broad threshold used in \citetalias{Hviding2025}. Conversely, only 9 of the \citetalias{Hviding2025} sources (11\%) failed our $\Delta\rm WAIC$ cut; these are all noisier spectra, with none presenting a major concern about false negatives in our sample. One further source, RUBIES-UDS-57040, has no robust redshift in our parent catalog and so is not in our fits.
The \citet{deGraaff2026} LRD sample uses the same v4 reductions as this work, and contains 33 RUBIES sources at $3.1<z<7.3$. We select 31 of them as broad-line sources. The two exceptions, RUBIES-UDS-40800 and RUBIES-UDS-972343, fail our $\Delta\rm WAIC$ cut and are also not in the \citetalias{Hviding2025} broad-line sample. Of the 31, 27 are also \citetalias{Hviding2025} LRDs.
Seven of the 21 sources that fail our gold cuts are in the \citetalias{Hviding2025} broad-line sample, and four of them, RUBIES-UDS-36171, RUBIES-UDS-53692, RUBIES-EGS-952625 and RUBIES-UDS-967770 (Figure~\ref{fig:nongold_967770}), are \citetalias{Hviding2025} LRDs.

67 of our sources are not in \citet{Taylor2025}, while 19 \citet{Taylor2025} sources are absent from our sample. Four of these (RUBIES-UDS-147411, RUBIES-UDS-63139, RUBIES-UDS-48507, and RUBIES-EGS-45599) have no grade-3 redshift in our parent catalog and so are excluded from our fits. Of the other 15, twelve fail our $\Delta\rm WAIC$ cut. Of the three that pass it, two are removed by our FWHM or flux fraction requirements, and one is RUBIES-UDS-46885, which we remove as an outflow (Appendix~\ref{app:outflows}). The remaining sources have broad narrow-line profiles (i.e., no clear evidence for two separate components) and/or relatively strong \nii\ emission.
None of these cases raise significant concern about our selection.

\subsection{Data Quality Checks}
\label{app:data_quality}
After the cuts of Section~\ref{sec:sample_cuts}, we check each candidate for data quality problems that affect the fits and refit ones that are flagged. We flag two problems. The first is unmodeled features in the G395M spectrum, typically from overlapping traces, quantified by $>8\sigma$ features in the continuum. The second is disagreement between the two dispersers that the fit's single flux scale and pixel offset cannot reconcile: a flux-scale posterior pinned at its prior bound or with a median above 1.6, a systematic PRISM residual across H$\beta$ and \oiii, or, near H$\alpha$, a line-centroid offset or a line-to-continuum ratio that is an outlier relative to the rest of the sample ($>3\sigma$ and $>2\sigma$, respectively). We refit flagged sources with the affected G395M pixels masked, without the PRISM spectrum, or both, and they are retained only if the refit passes all of the cuts above.
Of the 23 flagged sources, 12 pass on refitting and 11 fail.

We also require that the detection not rely on the edges of the G395M spectrum, outside its nominal range. 
We remove sources for which more than half of the $\chi^2$ improvement of the narrow+broad over the narrow-only model comes from extended pixels. This requirement removes two further sources, for a total of 13 sources removed by the data quality checks.

\subsection{The \halpha\ Luminosity Floor}
\label{app:ha_floor}

\begin{figure}
    \centering
    \includegraphics[width=0.5\linewidth]{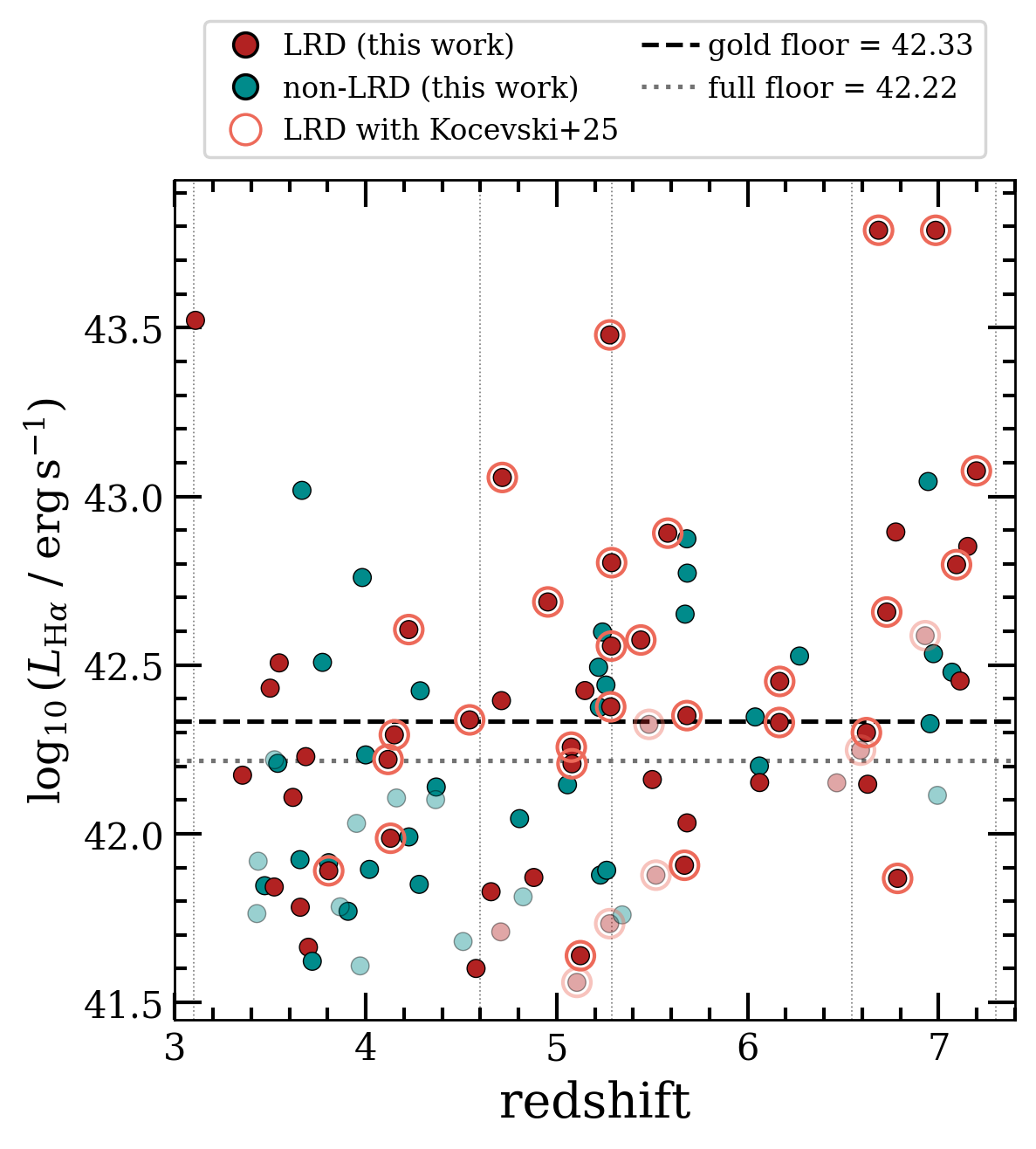}
    \caption{Broad \halpha\ luminosity vs. redshift for every BLAGN at $3.1<z<7.3$. Filled points show our LRD (red) and non-LRD (teal) classification, with sources that fail the gold cuts lightened. Orange outlines mark sources that also satisfy the \citet{Kocevski2025} criteria with our 5100\,\AA\ compactness. Dotted vertical lines mark the redshift sub-bins of Figure~\ref{fig:z_evolution}, the dashed line is the gold floor, $\log_{10}(L_{\rm H\alpha}/{\rm erg\,s^{-1}}) = 42.33$, and the dotted line is the floor for the full selection, $42.22$ (Appendix~\ref{app:gold_full}). Only gold sources above the gold floor enter Figure~\ref{fig:z_evolution} and Table~\ref{tab:z_evolution}.}
    \label{fig:ha_floor}
\end{figure}

Our sensitivity to a broad line of fixed luminosity generally falls with redshift, so each sub-bin has a different $L_{\rm H\alpha}$ depth. If LRDs and non-LRDs differ systematically in $L_{\rm H\alpha}$, this changing depth alone would shift the LRD fraction with redshift, and every number density would fall with redshift as the survey becomes shallower.

We therefore cut each sub-bin at the same luminosity. To do so, we use the $50\%$ completeness limit from the injection-recovery tests (Section~\ref{sec:lf_completeness}), with the gold cuts applied to the recovered fits, at the highest redshift we simulate, $z=7.3$: $\log_{10}(L_{\rm H\alpha}/{\rm erg\,s^{-1}})=42.33$. Every sub-bin is at least as complete above this floor. Figure~\ref{fig:ha_floor} shows the floor with the sample's $L_{\rm H\alpha}$ vs. $z$. It removes 22 of the 31 gold sources at $3.1<z<4.6$ and 19 of the 51 at $4.6<z<7.3$, leaving 9 and 32. At $6.55<z<7.3$, where the floor is set, four of the 15 gold sources fall below it, and the faintest source above it is $0.12$\,dex brighter. The floor for the full selection is $0.12$\,dex fainter (Appendix~\ref{app:gold_full}).

\subsection{The Gold Sample}
\label{app:gold_full}
Our population analysis uses the gold sample (Section~\ref{sec:sample_cuts}), with the same cuts applied to the injections.

\begin{figure*}
    \centering
    \includegraphics[width=1\linewidth]{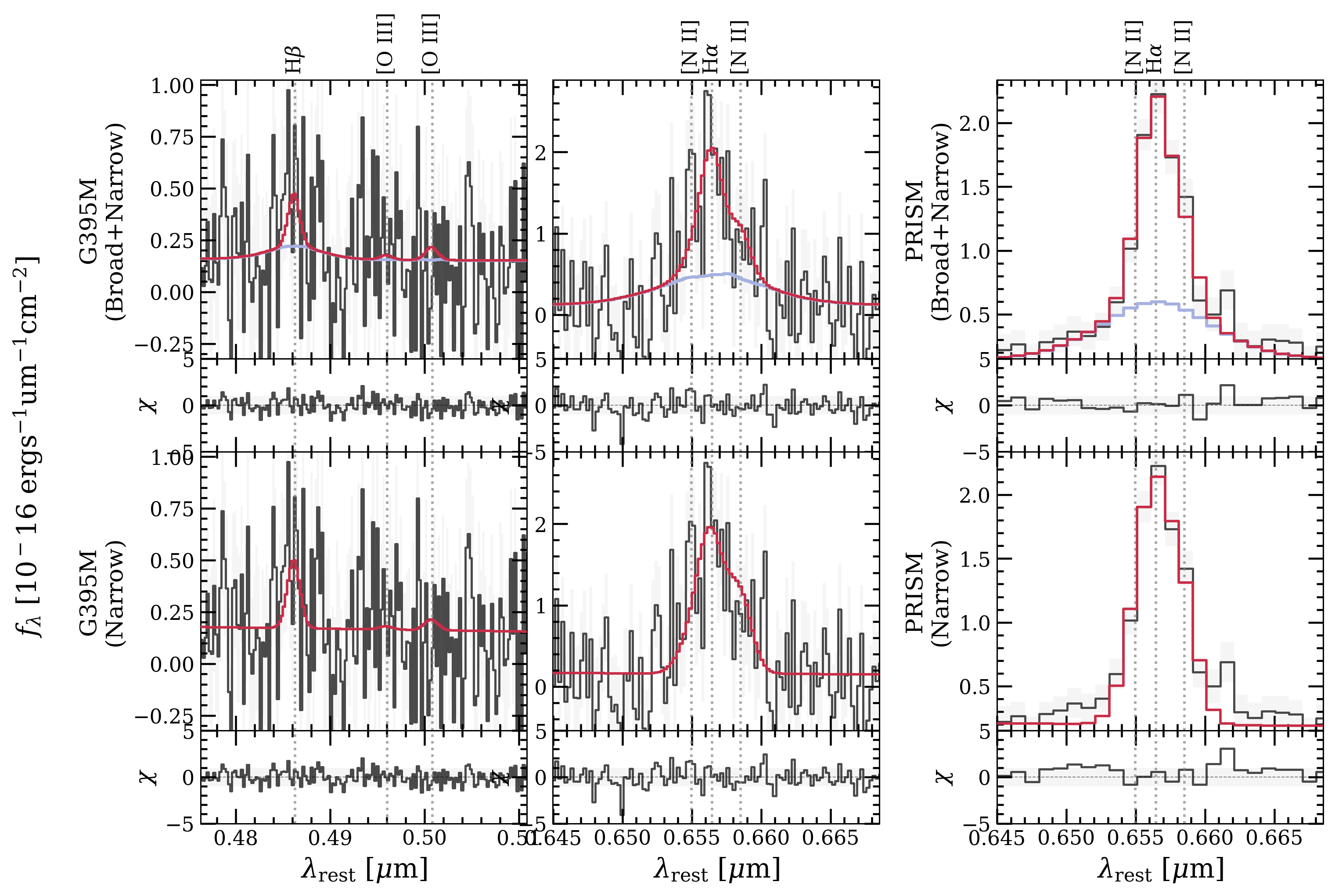}
    \caption{As Figure~\ref{fig:example_fit_prism}, for RUBIES-UDS-967770 ($z=6.59$), an LRD in both our sample and \citetalias{Hviding2025} that fails the gold cuts. The broad component has $\rm FWHM = 4460^{+400}_{-680}\,km/s$, and its flux is detected at $4.4\sigma$, but $\Delta{\rm WAIC}=14.8$ is below the gold threshold of 19.3. Nearly all of the preference comes from PRISM, where the narrow-only fit underpredicts both wings of H$\alpha$.
    Even the narrow-only fit has a FWHM of 958 km/s.
    }
    \label{fig:nongold_967770}
\end{figure*}

\begin{figure}
    \centering
    \includegraphics[width=0.8\columnwidth]{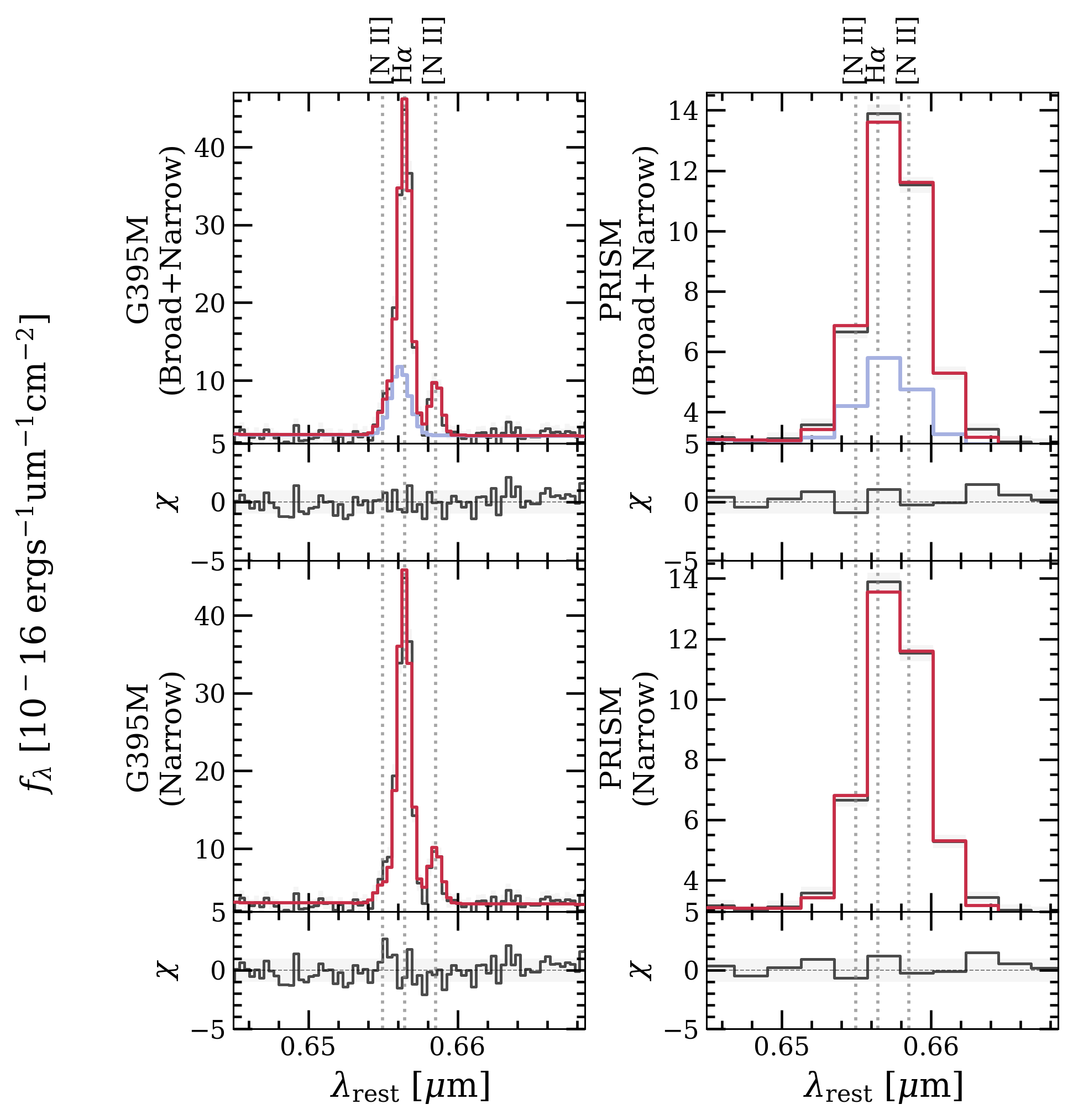}
    \caption{As Figure~\ref{fig:example_fit}, for RUBIES-EGS-26252 ($z=4.16$), a non-LRD that fails all three gold cuts: $\rm FWHM = 600^{+130}_{-100}\,km/s$, broad-line flux at $3.7\sigma$, and $\Delta{\rm WAIC}=17.5$. It is fit jointly in G395M (left) and PRISM (right), both shown around \halpha\ and \nii. The broad component is a low base under the narrow \halpha\ line, and the narrow-only fit leaves only small residuals ($\chi\lesssim2.5$) on the blue side of \halpha\ in G395M and none in PRISM. Some non-gold sources are more convincing than this; this example is included to represent the more questionable ones.}
    \label{fig:nongold_26252}
\end{figure}

Figures~\ref{fig:nongold_967770} and \ref{fig:nongold_26252} show two of the 21 sources that fail the gold cuts. RUBIES-UDS-967770 is a \citetalias{Hviding2025} LRD that fails only the $\Delta{\rm WAIC}$ cut, because its broad-line preference comes from just a few PRISM pixels. RUBIES-EGS-26252 is a $600\,{\rm km\,s^{-1}}$ non-LRD that fails all three gold cuts. It is in the faintest non-LRD bin at $3.1<z<4.6$, and it carries 10\% of that bin's $1/V_{\rm eff}$ weight. 

\begin{figure*}
    \centering
    \includegraphics[width=0.7\linewidth]{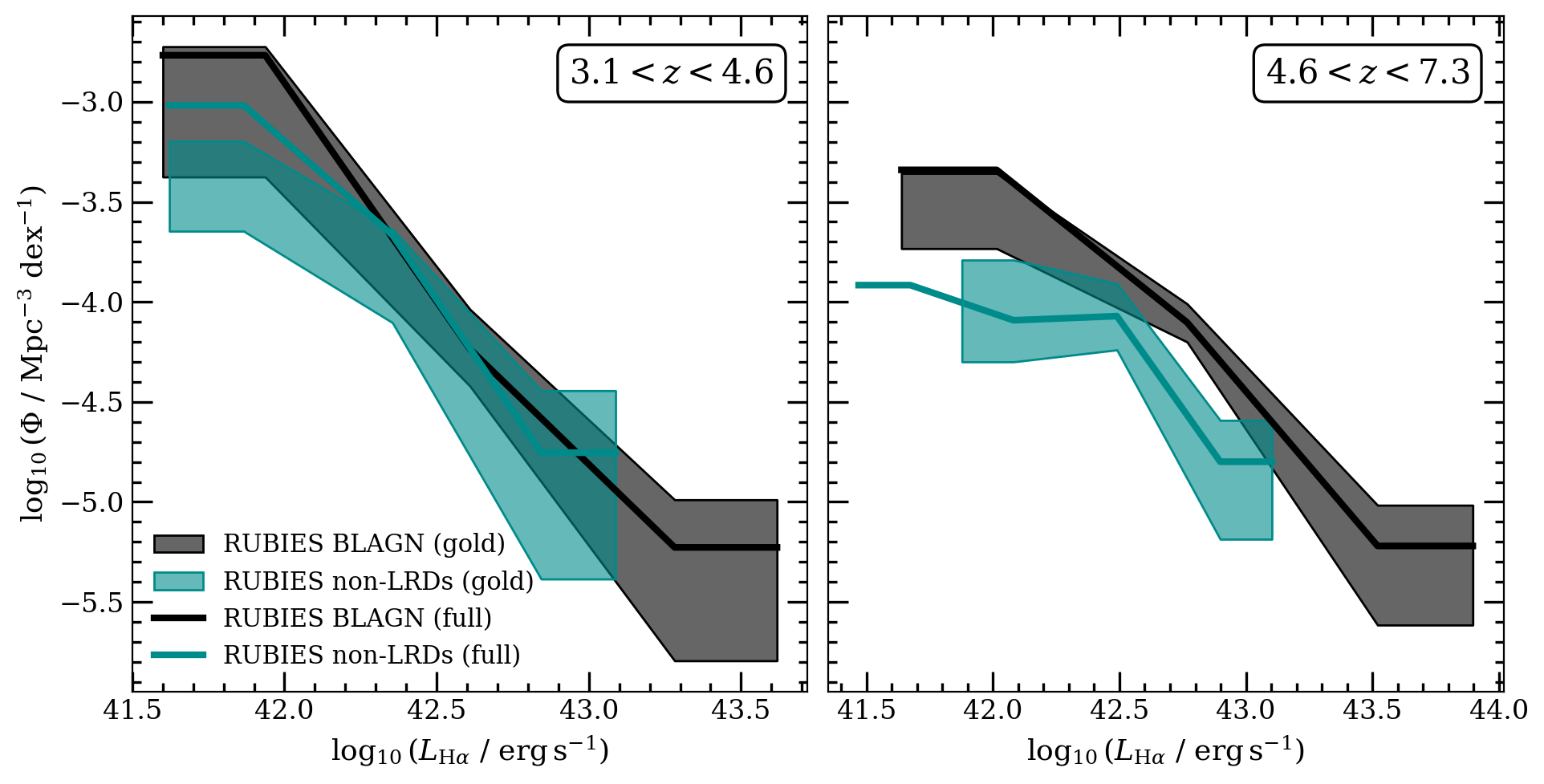}
    \caption{Broad \halpha\ luminosity functions at $3.1<z<4.6$ (left) and $4.6<z<7.3$ (right) for the gold sample and the full sample (lines in the same colors), which adds the 21 sources that fail the gold cuts. The full sample uses its own completeness, from injections with the full selection cuts, and is evaluated on the gold bins (Table~\ref{tab:lfs}), plus one bin below the gold range wherever it has at least two sources there.}
    \label{fig:ha_lf_gold_full}
\end{figure*}

Figure~\ref{fig:ha_lf_gold_full} compares the broad \halpha\ luminosity functions of the gold and full samples. We compute the full sample version with its own completeness, applying the full selection cuts to the injections, and evaluate it on the gold bins of Table~\ref{tab:lfs}. All but one of the 21 sources that fail the gold cuts have $\log_{10}(L_{\rm H\alpha}/{\rm erg\,s^{-1}})<42.35$, so they enter only the faintest one or two bins of each luminosity function; the exception, RUBIES-UDS-928474 ($\log_{10}(L_{\rm H\alpha}/{\rm erg\,s^{-1}})=42.59$), enters the second bin at $4.6<z<7.3$. Including them raises the all-BLAGN luminosity functions by at most $0.17$\,dex, in the faintest bin at both $3.1<z<4.6$ ($0.8\sigma$) and $4.6<z<7.3$ ($1.1\sigma$). Because the looser cuts also raise the injection recovery, the brighter bins, which gain no sources, fall by $\leq0.06$\,dex. At $4.6<z<7.3$, where eight of the 11 non-gold sources are LRDs, the non-LRD luminosity function changes by $\leq0.12$\,dex, and two non-gold non-LRDs add one bin below the gold range.

The one significant change is the faintest non-LRD bin at $3.1<z<4.6$, which goes from 8 to 15 sources and rises by $0.35$\,dex ($2.1\sigma$). All nine non-gold sources at $3.1<z<4.6$ are non-LRDs, and six of them have broad components of $600$--$800\,{\rm km\,s^{-1}}$, the regime where outflows and other non-AGN broadening are most relevant (Section~\ref{sec:sample_cuts}). We therefore consider the full sample faint end at $3.1<z<4.6$ to be an upper limit on the non-LRD luminosity function rather than our best estimate.

We then repeat the redshift evolution of Section~\ref{sec:z_evolution} with the full selection, applied to both the sample and the injections (Table~\ref{tab:zevo_gold_full}).
With the full selection, the $50\%$ completeness limit at $z=7.3$ is $\log_{10}(L_{\rm H\alpha}/{\rm erg\,s^{-1}})=42.22$.
Above the fainter floor, the LRD fraction rises more steeply, the non-LRD density falls, and the total density is flat.
The higher LRD density at high redshift is therefore robust to full vs. gold cuts, while the LRD fraction, the total density, and the non-LRD density depend on a few faint low-redshift non-LRDs.

\begin{table}
\centering
\caption{Redshift evolution above the \halpha\ floor for the gold and full selections. Density ratios are high- to low-redshift, and significances are of the high- minus low-redshift difference.}
\label{tab:zevo_gold_full}
\begin{tabular}{lccccc}
\hline
Selection (floor) & $f_{\rm LRD}$, $3.1<z<4.6$ & $f_{\rm LRD}$, $4.6<z<7.3$ & $n_{\rm LRD}$ ratio & $n_{\rm non\text{-}LRD}$ ratio & $n_{\rm all}$ ratio \\
\hline
Gold (42.33) & $0.38\pm0.18$ & $0.56\pm0.10$ ($0.9\sigma$) & 2.6 ($1.9\sigma$) & 1.2 ($0.3\sigma$) & 1.7 ($1.4\sigma$) \\
Full (42.33) & $0.39\pm0.18$ & $0.57\pm0.09$ ($0.9\sigma$) & 2.7 ($2.1\sigma$) & 1.3 ($0.5\sigma$) & 1.9 ($1.7\sigma$) \\
Full (42.22) & $0.29\pm0.15$ & $0.59\pm0.09$ ($1.7\sigma$) & 1.9 ($1.5\sigma$) & 0.54 ($-0.8\sigma$) & 0.93 ($-0.2\sigma$) \\
\hline
\end{tabular}
\end{table}

\section{Contaminants}
\label{app:contaminants}
Here we consider the contaminants that could survive the broad-line cuts of Section~\ref{sec:sample_cuts}.

\textit{Outflows.} An outflow is the alternative the model comparison is designed to catch. For the \flagged outflow-flagged sources, $\Delta\rm WAIC$ cannot distinguish a broad component confined to the permitted lines from one present in the forbidden lines as well. Narrow-line coverage and S/N largely drive this ambiguity, so it reflects an absence of preference rather than the detection of an outflow. When the data can tell the two apart, an outflow is rarely preferred: only nine sources favor the narrow+outflow model, and only one of those shows significant evidence of an outflow (Appendix~\ref{app:outflows}). Given how few significant outflows we find, we do not consider an outflow the likely explanation for most of the outflow-flagged sources. Outflows are also typically narrower than our broad components: those driven by star formation reach only 300--600\,km/s \citep{Freeman2019}, and AGN-driven ones are largely $<1000\,\rm km/s$; both are typically blueshifted \citep{Leung2019,Forster2019}. Non-gold sources are outflow-flagged at about twice the rate of gold sources (9 of 21 vs.\ 16 of 84), as expected if the flag tracks S/N. Still, restricting to the unflagged gold sources leaves our key results qualitatively unchanged (Appendix~\ref{app:confident_only}, Table~\ref{tab:confident_only}).

\textit{Transient stellar sources.} The minimum broad velocity does not exclude broad Balmer emission from transient sources such as Type IIn supernovae, which reach FWHMs of $\sim$1000\,km/s or more \citep{Baldassare2016}. Instead, this contaminant is significantly limited by duty cycle: the broad Balmer emission fades within a few years, so reproducing a significant fraction of a broad-line sample this way would require a luminous Type IIn supernova rate far above what the star formation rates of these hosts can supply \citep{Maiolino2025}. In addition, the \halpha\ floor above which we measure LRD fractions and number densities ($\log_{10}(L_{\rm H\alpha}/{\rm erg\,s^{-1}})=42.33$; Section~\ref{sec:z_evolution}) lies above the broad \halpha\ luminosities of these supernovae.

\subsection{Outflow Tests}
\label{app:outflows}
Here, we discuss the one broad-line source dropped from the sample because of its active preference for an outflow, as well as how that step and the outflow flagging affect our results.

A preference for the narrow+outflow model in $\Delta\rm WAIC$ is not sufficient evidence of an outflow. When the narrow forbidden lines are weak or fall outside the grating, the narrow+outflow model reduces to the narrow+broad model with looser constraints and therefore can be preferred without any real broadening in the forbidden lines. 
We therefore remove a source only when the broadening is actually detected in the forbidden lines, and otherwise retain it as flagged.

Nine sources prefer the narrow+outflow model over the narrow+broad one. Four of them, RUBIES-EGS-9809, RUBIES-EGS-8488, RUBIES-UDS-40579 and RUBIES-EGS-15825, prefer the narrow+outflow+broad model, so they are unflagged; we discuss the outflows in RUBIES-EGS-9809 and RUBIES-EGS-15825 in Section \ref{sec:disc_interp}. For the other five, we do three tests.
First, we refit all four models with longer chains (8 chains of 2000 warm-up and 2000 samples) and with the outflow velocity offset limited to the same $200\,\rm km/s$ allowed for the broad component, such that the two models have the same freedom. Every source still prefers the narrow+outflow model once the offsets are matched. For most of them $\Delta\rm WAIC$ changes by $\lesssim3$, demonstrating that the extra offset freedom does not drive the outflow preference.

Second, for the remaining sources we fit one second component and let the strength of its forbidden lines vary, $F_{\rm forb,2}/F_{\rm forb,n} = f_{\rm forb}\,F_{\rm H\alpha,2}/F_{\rm H\alpha,n}$, with a uniform prior on $0\leq f_{\rm forb}\leq1$. At $f_{\rm forb}=0$ the second component is only in the permitted lines (narrow+broad), and at $f_{\rm forb}=1$ it has the same line ratios as the narrow component (narrow+outflow). Third, because a source with $f_{\rm forb}$ near unity could still host both a BLR and an outflow, we require that the narrow+outflow+broad fit show no significant (${>}3\sigma$) broad \halpha\ component confined to the permitted lines. We use the broad-component flux rather than $\Delta\rm WAIC$ for this step, because for these fits the WAIC difference between the two nested models is dominated by Monte Carlo noise.

The results are as follows.  
For three sources (RUBIES-UDS-148866, RUBIES-UDS-167741 and RUBIES-EGS-41683) the forbidden lines do not constrain $f_{\rm forb}$, so the data provide no positive evidence of an outflow and they are kept as flagged.
Lastly, we retain and flag RUBIES-UDS-30969. It has $f_{\rm forb}=0.91^{+0.07}_{-0.15}$ and narrowly misses the first step ($\Delta\rm WAIC=-11.7$ with matched offsets), and its narrow+outflow+broad fit has broad \halpha\ at $2.8\sigma$.

\begin{figure*}
    \centering
    \includegraphics[width=0.8\linewidth]{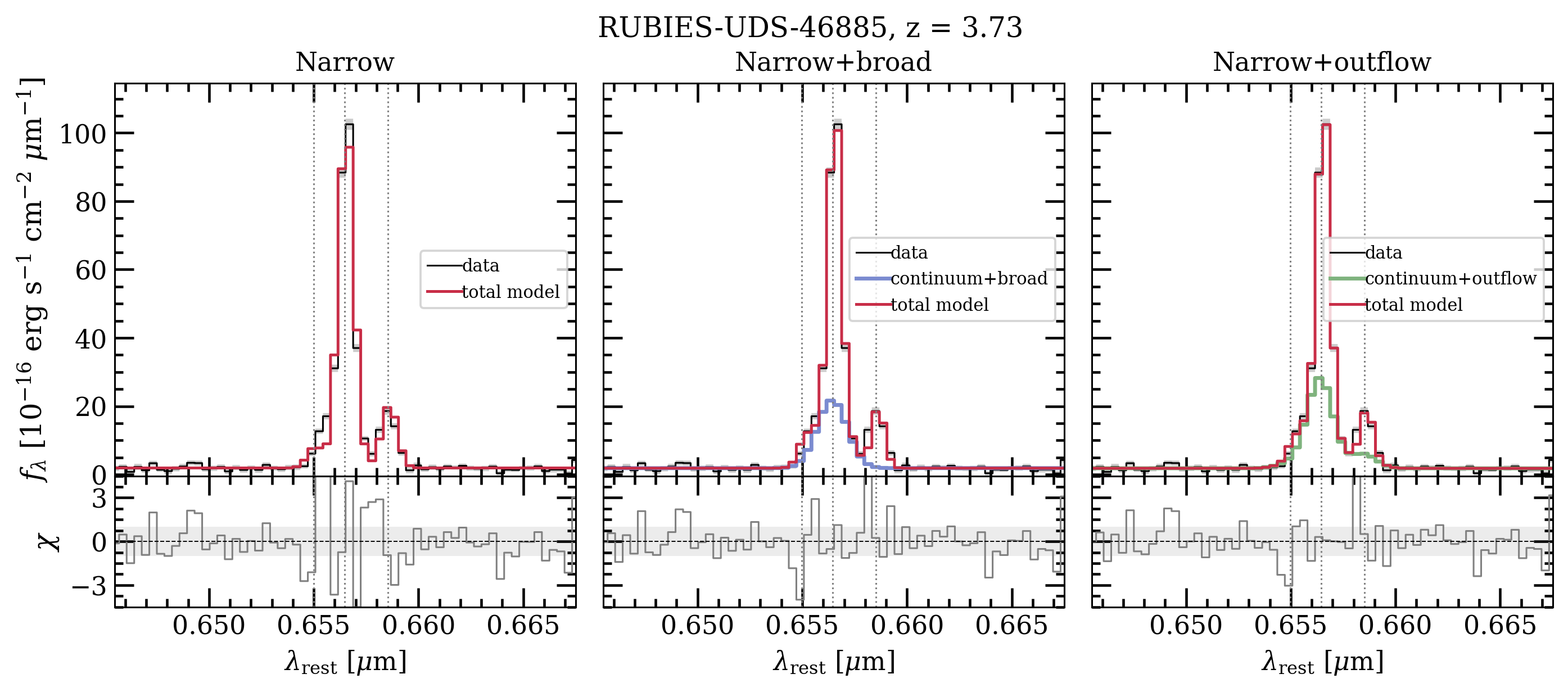}
    \caption{G395M fits to RUBIES-UDS-46885, the one source removed as an outflow. Columns show the narrow-only (left), narrow+broad (middle) and narrow+outflow (right) models from the converged long-chain fits.  The data and $1\sigma$ uncertainties are in black and gray, the total model in red, and the continuum plus the broad (blue) or outflow (green) component alone in color. Lower panels show the residuals in units of the uncertainty, with the $\pm1$ band shaded. The narrow+broad model leaves a residual between \halpha\ and \nii$\lambda6585$ that the outflow component, which includes broad \nii, removes.}
    \label{fig:outflow_46885}
\end{figure*}

Only RUBIES-UDS-46885 ($z=3.73$) passes all three checks. It prefers the narrow+outflow model at $\Delta\rm WAIC=-45.0$ with converged, matched-offset fits; its forbidden lines carry most of the second component, $f_{\rm forb}=0.90^{+0.07}_{-0.13}$; and the narrow+outflow+broad fit finds no significant permitted-only component in addition to the outflow (broad \halpha\ at $2.4\sigma$). Figure~\ref{fig:outflow_46885} shows why: the narrow+broad fit cannot reproduce the shoulder between \halpha\ and \nii$\lambda6585$, which the outflow component reproduces with broad \nii~emission. Its second component is also narrow for a BLR, $737\,\rm km/s$ in the narrow+broad fit. We therefore remove it from the sample but note that \citet{Taylor2025} include it as a broad-line AGN. Because the FWHM of its broad component is below the threshold of the gold sample, this removal does not affect our population results.

\subsection{Results for the Unflagged Sample}
\label{app:confident_only}

The remaining \flagged outflow-flagged sources cannot be distinguished from outflows. Whether an outflow can be ruled out depends mostly on whether \oiii\ falls in the grating coverage. \oiii\ is by far the strongest narrow forbidden line in our spectra and it falls outside G395M below $z=4.6$. The test then rests on \nii, which is blended with broad H$\alpha$, and on the weaker \sii\ and \siii\ lines. We quantify this from the narrow+broad fits by predicting for each source how strongly the forbidden lines would respond if its broad component were actually an outflow. Of the 38 sources where that signal would be detected at ${\geq}10\sigma$, 36 are at $z>4.6$, and all 38 are unflagged. Overall, $89\%$ of sources at $z>4.6$ are unflagged.

Still, we recompute our main results with only the 66 unflagged gold sources at $3.1<z<7.3$, to understand the maximum effect of this potential contaminant.
Our injection-recovery completeness does not include the outflow flag, which acts mainly through redshift, so unflagged-only number densities are biased low, providing a conservative lower bound. 

The change is minimal at $4.6<z<7.3$.
Evaluated on the same bins, the luminosity functions fall by $\leq0.02$\,dex, except the faintest non-LRD \halpha\ bin, which loses one of its five sources ($0.20$\,dex, $0.6\sigma$).
At $3.1<z<4.6$, where the flagged fraction is higher, the luminosity functions fall by up to $0.76$\,dex, which is comparable to the uncertainties.
The largest changes are in the faintest bins, where more than half of sources are flagged, but no change exceeds $1.2\sigma$.

\begin{deluxetable*}{ccccccccccccc}
\tabletypesize{\scriptsize}
\tablewidth{0pt}
\setlength{\tabcolsep}{3pt}
\tablecaption{Redshift evolution for the gold and unflagged-only samples\label{tab:confident_only}}
\tablehead{ & \multicolumn{6}{c}{Gold sample} & \multicolumn{6}{c}{Unflagged only} \\ \colhead{$z$} & \colhead{$N$} & \colhead{$n_{\rm BLAGN}$} & \colhead{$n_{\rm LRD}$} & \colhead{$n_{\rm non\mbox{-}LRD}$} & \colhead{$f_{\rm LRD}$} & \colhead{$f_{\rm act}$} & \colhead{$N$} & \colhead{$n_{\rm BLAGN}$} & \colhead{$n_{\rm LRD}$} & \colhead{$n_{\rm non\mbox{-}LRD}$} & \colhead{$f_{\rm LRD}$} & \colhead{$f_{\rm act}$}}
\startdata
$3.1$--$4.6$ & 9 & $4.5\pm1.8$ & $1.7\pm0.9$ & $2.8\pm1.5$ & $0.38\pm0.18$ & $3.1\pm1.4$ & 7 & $3.1\pm1.3$ & $1.5\pm0.9$ & $1.6\pm1.0$ & $0.48\pm0.22$ & $2.2\pm1.0$ \\
$4.6$--$7.3$ & 32 & $7.7\pm1.5$ & $4.3\pm1.0$ & $3.4\pm1.0$ & $0.56\pm0.10$ & $11.8\pm4.6$ & 31 & $7.4\pm1.4$ & $4.3\pm1.0$ & $3.0\pm0.9$ & $0.59\pm0.10$ & $11.2\pm4.3$ \\
$4.6$--$5.29$ & 11 & $10.7\pm3.4$ & $6.1\pm2.5$ & $4.6\pm2.3$ & $0.57\pm0.16$ & $10.3\pm4.3$ & 10 & $9.4\pm3.2$ & $6.1\pm2.5$ & $3.3\pm2.0$ & $0.65\pm0.16$ & $9.0\pm3.9$ \\
$5.29$--$6.55$ & 10 & $4.5\pm1.5$ & $2.1\pm1.0$ & $2.4\pm1.1$ & $0.46\pm0.16$ & $6.8\pm3.3$ & 10 & $4.5\pm1.5$ & $2.1\pm1.0$ & $2.4\pm1.1$ & $0.46\pm0.16$ & $6.8\pm3.3$ \\
$6.55$--$7.3$ & 11 & $9.8\pm3.2$ & $6.3\pm2.4$ & $3.5\pm2.1$ & $0.64\pm0.17$ & $26.0\pm15.4$ & 11 & $9.8\pm3.2$ & $6.3\pm2.4$ & $3.5\pm2.1$ & $0.64\pm0.17$ & $26.0\pm15.4$
\enddata
\tablecomments{As in Table~\ref{tab:z_evolution}, all quantities are above the \halpha\ floor and completeness-corrected. Number densities are in $10^{-5}\,{\rm cMpc^{-3}}$ and active fractions (integrated to $0.05\,L^*$) in units of $10^{-3}$. The unflagged-only values use the same completeness as the gold sample and are therefore lower limits.}
\end{deluxetable*}
\makeatletter\ifappendixon\if@two@col@app\twocolumngrid\else\onecolumngrid\fi\fi\makeatother

Table~\ref{tab:confident_only} gives the redshift evolution above the \halpha\ floor.
The lowest bin retains only seven sources, so its values are poorly constrained.
The LRD fraction remains flat across redshift, while the LRD density is a factor of 2.9 higher at $4.6<z<7.3$ ($2.2\sigma$), compared to 2.6 ($1.9\sigma$).
The total density, the non-LRD density, and the active fraction rise more steeply toward high redshift in the unflagged sample, because the outflow-flagged sources removed are mostly at $3.1<z<4.6$. This would make the discrepancy from quasars even stronger.
In short, restricting to unflagged sources does not change the conclusions that we already present as robust: the LRD fraction shows no significant evolution, and LRDs are more abundant at $4.6<z<7.3$.

\section{LRD Selection}
\label{app:lrd_selection}

Here we present example sources to illustrate the inclusive LRD selection of Section~\ref{sec:lrd-selection}, discuss the sources near the boundaries, quantify how line emission enters LRD selections, and relate the two selection properties to the broad \halpha\ equivalent width.

\begin{figure}
    \centering
    \includegraphics[width=0.5\linewidth]{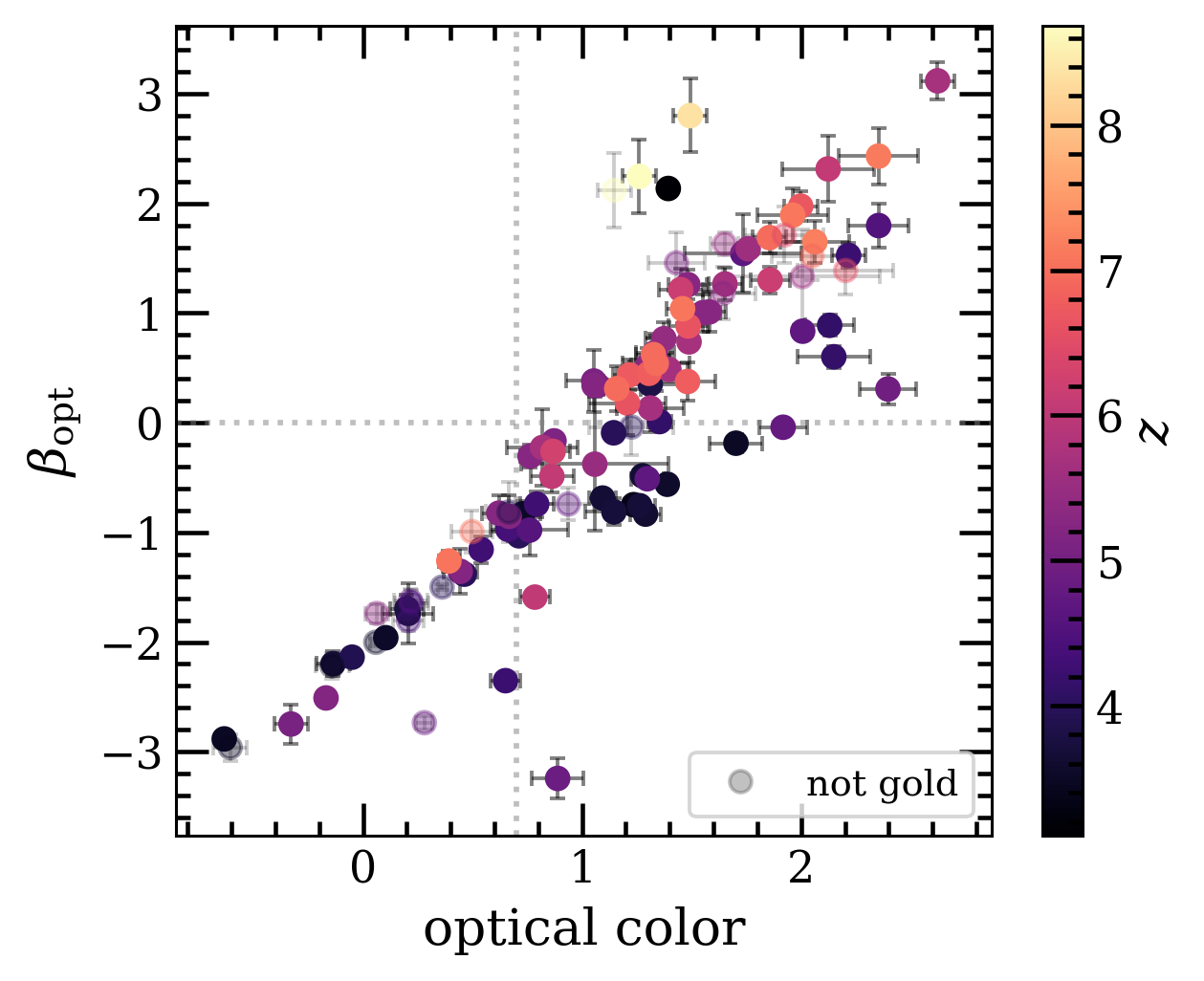}
    \caption{Photometric rest-optical slope $\beta_{\rm opt}$ \citep{Kocevski2025} vs. our optical color (F200W$-$F356W at $z<5$, F277W$-$F444W at $z\geq5$) for the broad-line sample, colored by redshift. Dotted lines mark our color cut (0.7) and the $\beta_{\rm opt}>0$ requirement of \citet{Kocevski2025}. Faded points fail the gold cuts.}
    \label{fig:beta_opt_color}
\end{figure}

Our optical color (F200W$-$F356W at $z<5$, F277W$-$F444W at $z\geq5$) is closely correlated to the photometric rest-optical slope $\beta_{\rm opt}$ used by \citet{Kocevski2025} (Figure~\ref{fig:beta_opt_color}; Spearman $\rho=0.89$ over all \total sources). On a linear fit, our color cut of 0.7 corresponds to $\beta_{\rm opt}\approx-0.8$, and $\beta_{\rm opt}=0$ to a color of $\approx1.2$, so our cut is the more inclusive of the two, as intended.
No source bluer than our cut has $\beta_{\rm opt}>0$, while 25 sources redder than it have $\beta_{\rm opt}<0$. 15 of these are in the LRD sample.
Redshift drives the most significant outliers. The three sources at $z>8$ have much steeper $\beta_{\rm opt}$ than their colors predict, since F277W samples the rest-frame UV near $3000$\,\AA\ at these redshifts. A second group at $4<z<5$, which is just below where we switch filter pairs, has redder colors than predicted by their $\beta_{\rm opt}$, because \halpha\ falls in F356W, reddening the F200W$-$F356W color (Appendix~\ref{app:color_compactness}).

\subsection{Example Sources}
\label{app:lrd_examples}

\begin{figure*}
    \centering
    \includegraphics[width=0.95\linewidth]{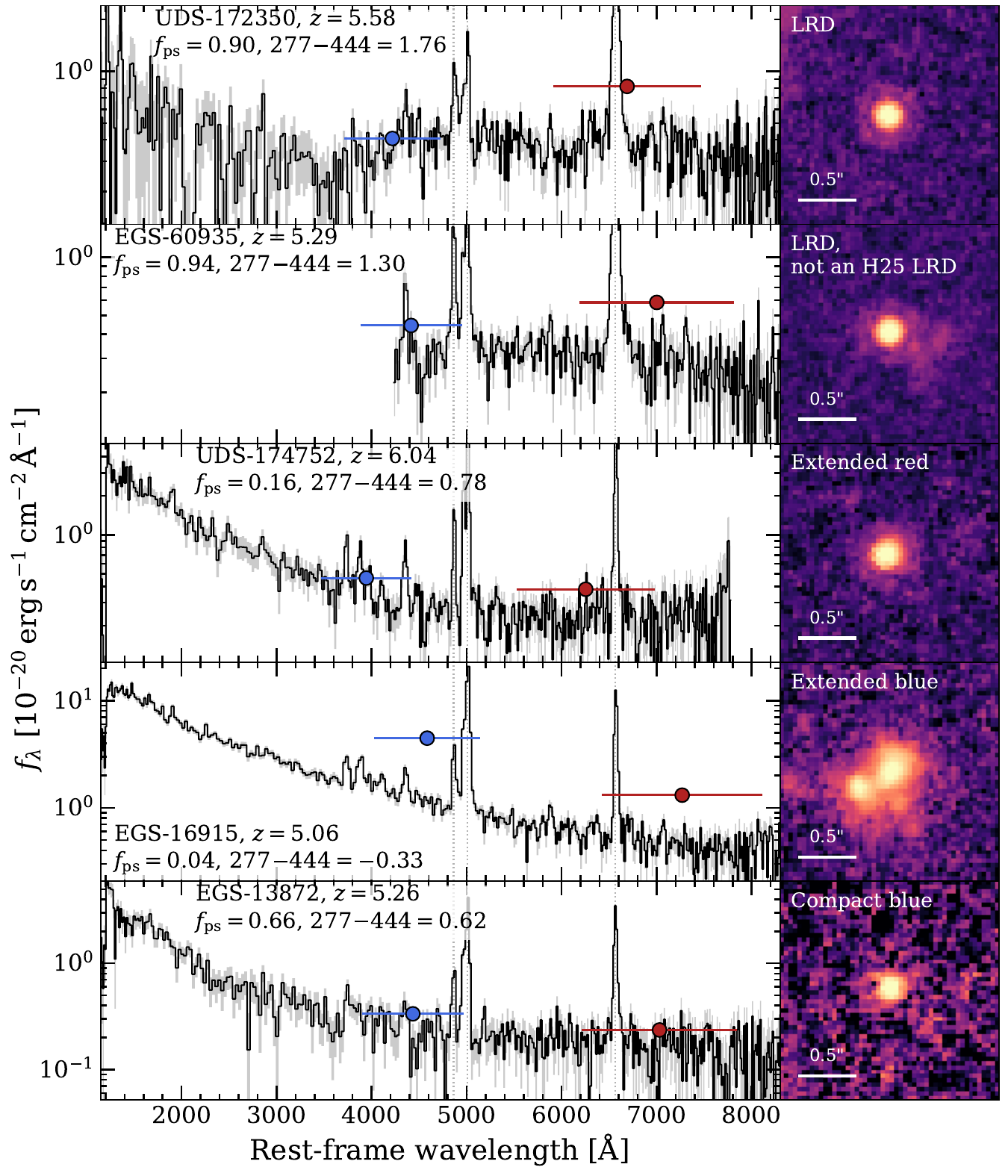}
    \caption{Example sources from each region of our LRD selection space (Figure~\ref{fig:lrd_selection}). Each panel shows the PRISM spectrum in observed $f_\lambda$ against rest-frame wavelength (black, with $1\sigma$ uncertainties in gray), with the two bands that define the optical color (F277W and F444W, as all five sources are at $z>5$) from the photometric catalog overplotted at their pivot wavelengths (horizontal bars span the filter width).  
    Dotted lines mark H$\beta$, \oiii\ and \halpha. The panel to the right of each spectrum shows the $2'' \times 2''$ F444W cutout on an asinh stretch, with a $0\farcs5$ scale bar. From top to bottom: an LRD selected by \citetalias{Hviding2025} and by all four literature photometric selections; one of our LRDs that is not in the \citetalias{Hviding2025} LRD sample; an extended red source; an extended blue source; and a compact blue source.}
    \label{fig:lrd_examples}
\end{figure*}

Figure~\ref{fig:lrd_examples} shows one source from each quadrant of the selection space, as well as an LRD not selected by \citetalias{Hviding2025}. RUBIES-UDS-172350 ($z=5.58$) is an unambiguous LRD: it is point-source dominated ($f_{\rm ps}=0.90$), has F277W$-$F444W$=1.76$, shows the characteristic V-shaped continuum, and is selected by all four literature photometric selections \citep{Greene2024,Kokorev2024,Kocevski2025,Barro2026}.

RUBIES-EGS-60935 ($z=5.29$) is point-source dominated ($f_{\rm ps}=0.94$), red (F277W$-$F444W$=1.30$), and selected by all four literature photometric selections, but it is not an \citetalias{Hviding2025} LRD or in their BL sample at all. Its PRISM spectrum covers only rest-frame wavelengths above $\approx4200$\,\AA, so a V-shaped continuum cannot be confirmed spectroscopically. \halpha\ falls in F444W, but replacing it with the adjacent continuum from the PRISM spectrum leaves the color well above our cut.

RUBIES-UDS-174752 ($z=6.04$) is red (F277W$-$F444W$=0.78$) and is selected by the \citet{Kokorev2024} and \citet{Barro2026} color criteria, but it is clearly extended ($f_{\rm ps}=0.16$). Its UV continuum is blue, and much of its red color comes from H$\alpha$, which falls in F444W at this redshift. If \halpha\ is replaced by the adjacent continuum in the PRISM spectrum, F277W$-$F444W becomes bluer by about 0.6\,mag, which takes it below our color cut. 

13 of our 18 extended red sources are selected by at least one literature color criterion (Section~\ref{sec:lrd_comparison}).
Although that represents a majority, the correlation between optical color and literature photometric selection is weaker than it is for the compact sources (Figure \ref{fig:lrd_selection}).

RUBIES-EGS-16915 ($z=5.06$; $f_{\rm ps}=0.04$, F277W$-$F444W$=-0.33$) is typical of the most populated non-LRD quadrant: an extended source with a blue UV continuum and strong narrow lines. RUBIES-EGS-13872 ($z=5.26$) is compact ($f_{\rm ps}=0.66$) but too blue to be selected by our color cut or the literature criteria. 

\subsection{Sources Near the Selection Boundaries}
\label{app:lrd_borderline}

We test how the sources closest to our selection boundaries affect our results by reassigning them and then recomputing the luminosity functions and the redshift evolution.
The first group is the five sources discussed in Section~\ref{sec:lrd_comparison}: the four LRDs selected by none of the literature criteria (RUBIES-UDS-171824, RUBIES-EGS-62302, RUBIES-EGS-6411 and RUBIES-EGS-931291) and RUBIES-EGS-50052, the one compact source that a literature criterion selects but our color cut does not.
All four LRDs are fainter in broad \halpha\ than the floor of Section~\ref{sec:z_evolution}, so reclassifying them as non-LRDs leaves the redshift evolution unchanged.
In the luminosity functions, RUBIES-UDS-171824 has the largest $1/V_{\rm eff}$ weight of any source at $3.1<z<4.6$, and as a non-LRD it would raise the faintest $M_{1450}$ and $M_{5100}$ bins there by $1.4$ and $0.6$\,dex. The other three change the non-LRD luminosity functions at $4.6<z<7.3$ by $\leq0.5$\,dex.
Counting RUBIES-EGS-50052 as an LRD is much less impactful, raising the LRD fraction at $4.6<z<7.3$ from $0.56$ to $0.59$ and changing the non-LRD luminosity functions by $\leq0.04$\,dex.

The second group is the sources whose $f_{\rm ps}$ at 5100\,\AA\ is within $1\sigma$ of our compactness cut and whose color passes our cut: five LRDs and four non-LRDs.
All above the floor are at $z>4.6$.
Moving the five LRDs out lowers the LRD fraction at $4.6<z<7.3$ to $0.51\pm0.10$, and moving the four non-LRDs in raises it to $0.67\pm0.09$, both within ${\sim}1\sigma$ of the fiducial value.
The LRD density is then up to a factor of 3.1 ($2.4\sigma$) higher at $4.6<z<7.3$, but the non-LRD luminosity functions change by $\leq0.3$\,dex ($\leq0.9\sigma$).
Our results are therefore robust to the treatment of individual sources near the selection boundaries, apart from the faint end of the low-redshift non-LRD luminosity functions.

\subsection{Line Emission in LRD Selections}
\label{app:line_contamination}

Broad \halpha\ falls in F444W at $4.9<z<6.6$, and H$\beta$+\oiii\ at $z\gtrsim6.8$, so selections that measure redness or compactness in F444W select more sources as LRDs in this window (Section~\ref{sec:disc_selection}).
Here we quantify this effect for both our own selection and for the literature criteria, using the \halpha\ floor of Section~\ref{sec:z_evolution}.
First, if we measure compactness in F444W rather than at 5100\,\AA, the LRD fraction is $0.38\pm0.18$ at $3.1<z<4.6$ and $0.70\pm0.09$ at $4.6<z<7.3$, a $1.6\sigma$ rise, compared to $0.9\sigma$ at 5100\,\AA.
This change is concentrated at $5.29<z<6.55$, where the fraction rises from $0.46\pm0.16$ to $0.78\pm0.14$, while the low-redshift bin does not change.

To approximate the effect in color, we remove the line contribution from the photometry with the PRISM spectra, subtracting from each band the difference between its synthetic photometry with and without the emission lines.
With the \citet{Barro2026} color criteria alone, the fraction rises at $3.1\sigma$, but that becomes $2.0\sigma$ with line-free colors.
With our compactness at 5100\,\AA, these become $1.4\sigma$ and $1.0\sigma$, consistent with the $0.9\sigma$ difference we find with our own selection.
Likewise, with the \citet{Hainline2025} slope criteria using line-subtracted colors, plus our compactness, the LRD fraction changes by $+0.1\sigma$.
Line emission therefore accounts for much, if not all, of the apparent rise of the photometric LRD fraction with redshift.

\subsection{Compactness, Color, and Broad \halpha\ Equivalent Width}
\label{app:color_compactness}

Our LRD selection uses compactness and rest-optical color (Section~\ref{sec:lrd_space}). \citetalias{Hviding2025} showed that the three defining LRD features (a V-shaped continuum, a dominant point source, and broad Balmer lines) are strongly correlated. Namely, more than 80\% of V-shaped sources that show one of the other two features show both, suggesting some common physical origin. 
Similarly, we analyze how compactness and color relate to one another and to the broad \halpha\ equivalent width and luminosity, using Spearman rank correlations over the gold sample in each redshift bin.

Compactness and optical color are strongly correlated in both redshift bins. The two LRD criteria therefore select largely the same sources. We can also see this effect in Figure~\ref{fig:lrd_selection}, where most sources are either in the compact, red quadrant or the extended, blue one.

The incidence of these two LRD properties also rises with $\rm EW(H\alpha_{broad})$, most clearly at $3.1<z<4.6$, where both compactness and color correlate significantly with equivalent width and the LRDs have significantly higher equivalent widths than the non-LRDs. At $4.6<z<7.3$ the LRDs still tend to have higher equivalent widths, but only marginally so, and the correlations with compactness and color are weak. 

The host dilution interpretation predicts that equivalent width rises with compactness and color (Section~\ref{sec:disc_interp}): added host continuum lowers $f_{\rm ps}$, flattens the rest-optical color, and lowers the broad-line equivalent width. The lower equivalent widths of the non-LRDs are consistent with this, but LRDs may also just be intrinsically high-EW sources \citep[e.g.,][]{Greene2024}.

On the other hand, the broad \halpha\ luminosity does not distinguish LRDs from non-LRDs in either redshift bin and is not correlated with compactness. It appears to track color, with redder sources being more H$\alpha$-luminous at $4.6<z<7.3$.
However, selection drives part of the color trends. Above $z\approx3.8$, broad \halpha\ falls in the red band of the optical color, and luminous broad \halpha\ can redden rest-optical colors by up to 0.8\,mag \citep{Hviding2025}.

\section{UV and Optical Decomposition}
\label{app:decomposition}

Our UV and optical luminosity functions use the point source component rather than the total light (Sections~\ref{sec:morphology} and \ref{sec:lf_lfs}). Here we compare to two alternative approaches. The total photometry is the \citet{Weibel2024} catalog flux interpolated to rest-frame 1450 and 5100\,\AA. Our adopted decomposition scales this flux by $f_{\rm ps}$, interpolated between \texttt{pysersic} point-source+\sersic\ fits in the two NIRCam filters on either side of the rest wavelength (Section~\ref{sec:morphology}). For the third model, we do not model the host. Instead, we scale the empirical PSF to the brightest central pixel of each cutout in the same two filters and interpolate. Because this assigns all of the central light to the point source, it approximates a maximal point-source flux that does not depend on the \sersic\ fit.

\begin{figure}
    \centering
    \includegraphics[width=0.6\linewidth]{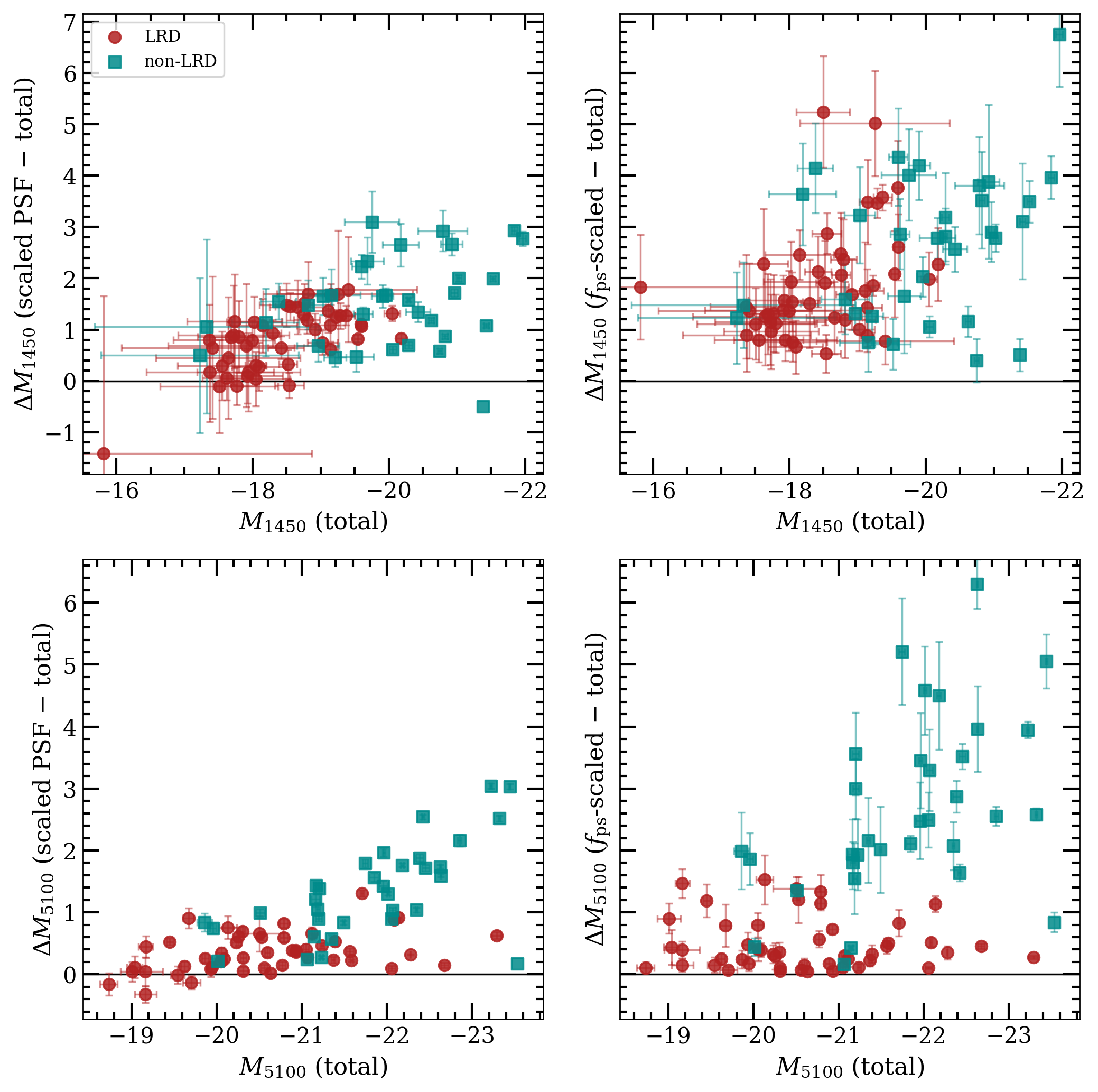}
    \caption{Difference between each point source estimate and the total photometry as a function of the total absolute magnitude, at rest-frame 1450\,\AA\ (top) and 5100\,\AA\ (bottom), for all $3.1<z<7.3$ BLAGN. The left column is the peak-pixel scaled PSF and the right is our adopted $f_{\rm ps}$-scaled photometry. Red circles and cyan squares mark LRDs and non-LRDs respectively. Positive $\Delta M$ means the point source is fainter than the total. Error bars on $\Delta M$ combine the scaled-PSF and total-photometry uncertainties in quadrature for the scaled PSF, and are the $f_{\rm ps}$ uncertainty alone for the $f_{\rm ps}$-scaled values.}
    \label{fig:opt-uv-comparison}
\end{figure}

Both point source estimates are fainter than the total photometry, especially toward the bright end, where hosts rather than AGN dominate the light (Figure~\ref{fig:opt-uv-comparison}; Section~\ref{sec:disc_quasars}).
At 5100\,\AA, the median shift is $0.35$\,mag and $2.5$\,mag for LRDs and non-LRDs, respectively.
For compact sources, the two estimates agree.
For extended sources, the scaled PSF is ${\sim}1.0$\,mag brighter, as expected for a maximal estimate.
However, the scaled PSF is not a strict upper bound.
For about a quarter of the sample (mostly LRDs) the $f_{\rm ps}$-scaled flux is brighter.

The rest-UV decomposition is more uncertain. The point source is a smaller fraction of the rest-UV light (median $f_{\rm ps}=0.18$ vs. $0.48$ at 5100\,\AA), and for most sources its $f_{\rm ps}$ is less than $2\sigma$ above zero.
This finding is consistent with \citet{Zhuang2026}, who find that the extended component supplies $\sim50\%$ of the LRD flux in F200W but $\sim75\%$ in F090W, meaning the host dominates the rest-UV even for sources that are point-like in F444W.
Rest-frame 1450\,\AA\ is also blueward of our bluest filter for every source at $3.1<z<4.6$, and Ly$\alpha$ contributes for $z\gtrsim5.5$.

The implied point source continuum slopes provide a weak check on whether the point sources have AGN-like continua.
At $4.6<z<7.3$, the $f_{\rm ps}$-scaled fluxes in the filters bracketing 5100\,\AA\ give non-LRDs an inverse-variance-weighted slope of $\beta=-1.2$ ($f_\lambda\propto\lambda^\beta$), close to the \citet{VandenBerk2001} quasar composite ($-1.56$) but with large per-source uncertainties, while LRDs are red ($\beta\approx+0.7$). On the other hand, the scaled-PSF fluxes give $\beta\approx+0.1$ for LRDs and $+0.2$ for non-LRDs. At $3.1<z<4.6$ both classes are redder in either estimate, perhaps because the bluer bracketing filter is then near rest-frame 4000\,\AA.

If we substitute the scaled PSF for $f_{\rm ps}$, the UV and optical luminosity functions shift brighter. On the bins of Table~\ref{tab:lfs}, the brightest UV bin rises by $0.6$\,dex in both redshift bins. In the optical, the brightest bin changes by $\lesssim0.1$\,dex, because it is dominated by compact LRDs, for which the two estimates agree. This test places an approximate bound on how much brighter the AGN continuum LFs could be if the decomposition assigned too much light to the host.

For the opposite direction, we refit sources in both filters bracketing 5100\,\AA\ with a double \sersic\ plus point source model, which gives the host additional freedom to absorb central flux. In one variant, we restrict the additional \sersic\ component to be compact. For the LRDs, $f_{\rm ps}$ at 5100\,\AA\ decreases by at most $4\%$ from our adopted value in either variant. A model without a point source is strongly disfavored. The point source is clearly required for 20\% of non-LRDs, while a double \sersic\ fits as well as the default model for the others, despite the additional freedom. For these sources, the decomposition therefore cannot bound their $f_{\rm ps}$ from below. However, attributing more of their continuum to the host would make the AGN-only broad \halpha\ equivalent widths implausibly large.
Our non-LRD point sources are near the faint end of the continuum luminosities
used to calibrate the broad H$\alpha$--$L_{5100}$ relation at low redshift
\citep{Greene2005}, where the decomposition is also least certain; we examine
how the continuum and line luminosities relate in Paper II.

RUBIES-UDS-148866 is the one obvious failure of the rest-UV decomposition. Its \texttt{pysersic} total flux in F090W and F115W is 4--5 times higher than the catalog flux, and its fitted point source fraction would place it 1.7\,mag fainter than any other source. We therefore adopt its fitted point-source fluxes directly (Section~\ref{sec:morphology}). 

\begin{figure}
    \centering
    \includegraphics[width=0.5\columnwidth]{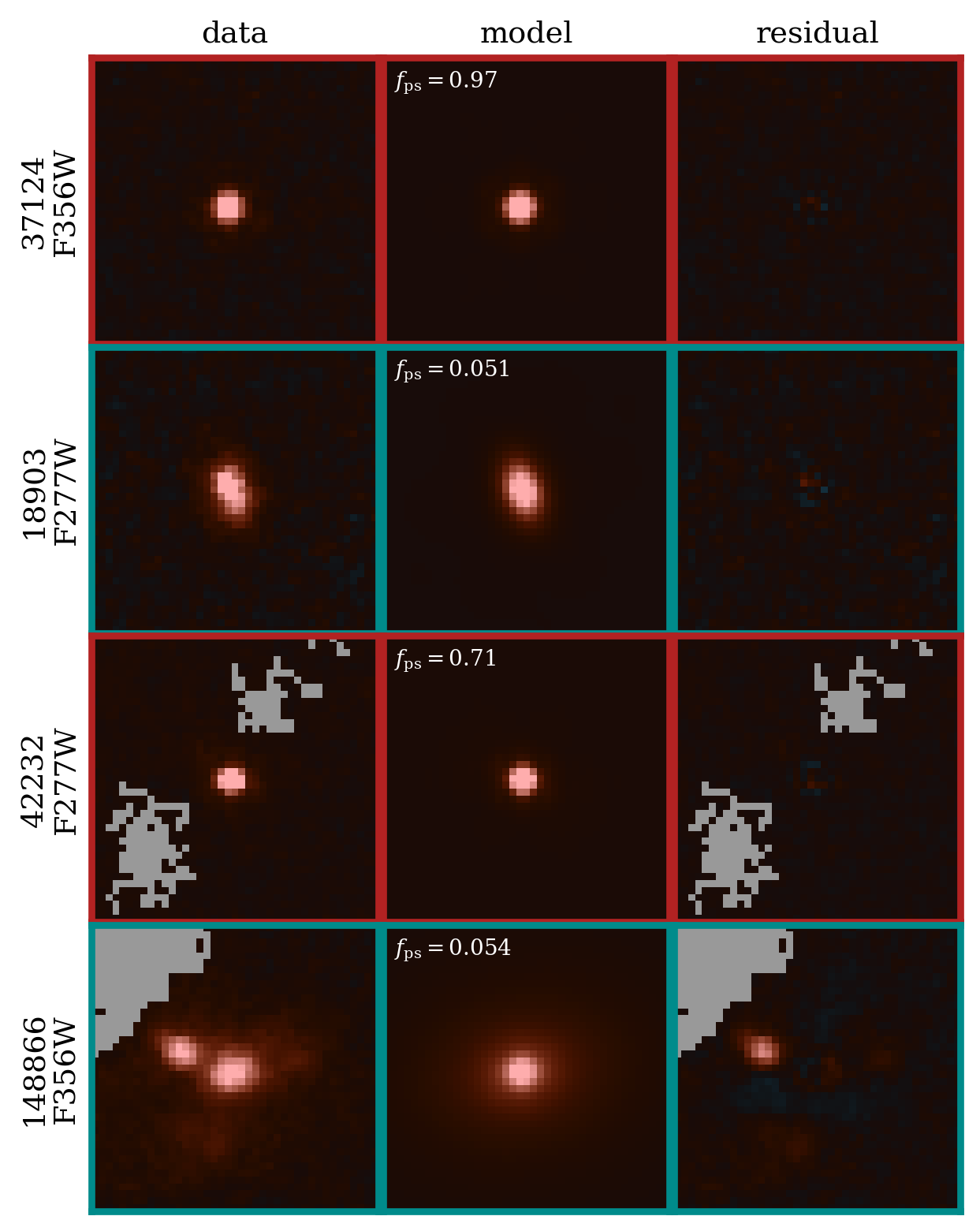}
    \caption{Example \texttt{pysersic} point-source+\sersic\ decompositions. Each row is one source in its dominant bracketing filter, showing the data, the model, and the residual (data$-$model) on a common stretch per row. From top: RUBIES-EGS-37124 (LRD, F356W), RUBIES-EGS-18903 (non-LRD, F277W), RUBIES-EGS-42232 (LRD, F277W), and RUBIES-UDS-148866 (non-LRD, F356W).}
    \label{fig:decomp_examples}
\end{figure}

\section{LRD Fraction versus Luminosity}
\label{app:lrd_fraction_luminosity}

\begin{figure*}
    \centering
    \includegraphics[width=\linewidth]{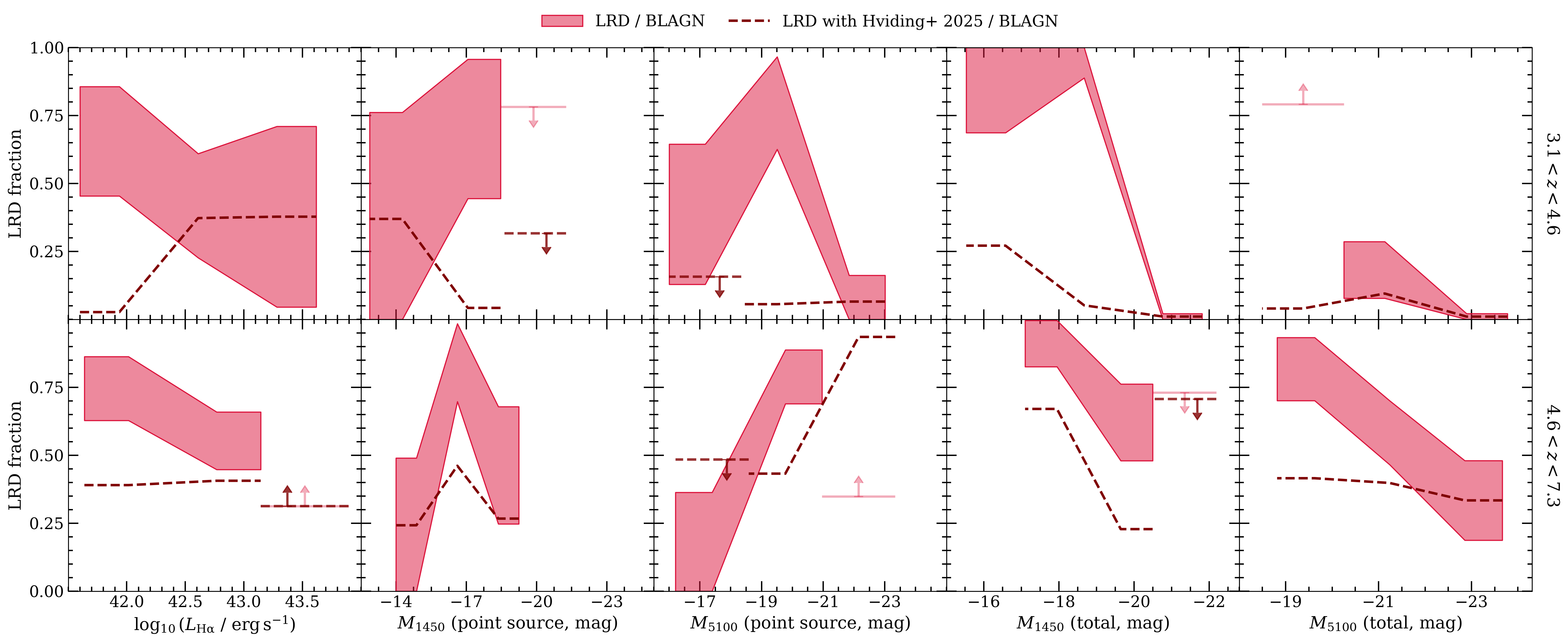}
    \caption{Completeness-corrected LRD fraction for the gold sample at $3.1<z<4.6$ (top) and $4.6<z<7.3$ (bottom), vs. broad \halpha\ luminosity, point-source $M_{1450}$ and $M_{5100}$, and total (BLAGN+host) $M_{1450}$ and $M_{5100}$. Shaded bands show the $1\sigma$ uncertainty range using our LRD selection. The dashed line shows the fraction of \citetalias{Hviding2025} LRDs among our BLAGN, as in Figure~\ref{fig:z_evolution}. Uncertainties use the Poisson uncertainty in the $1/V_{\rm eff}$ weights of the sources in each bin. In bins where LRDs or non-LRDs have no sources, a bar and arrow mark the $3\sigma$ limit, computed from the \citet{Gehrels1986} zero-count limit and the mean $1/V_{\rm eff}$ of the missing class (of the sources present in the bin, for \halpha).}
    \label{fig:lrd_fraction_luminosity}
\end{figure*}

Figure~\ref{fig:lrd_fraction_luminosity} shows the completeness-corrected LRD fraction in three equal-width bins of broad \halpha\ luminosity, of point-source $M_{1450}$ and $M_{5100}$ from the \texttt{pysersic} decomposition (Appendix~\ref{app:decomposition}), and of total (BLAGN+host) $M_{1450}$ and $M_{5100}$. We also include the fraction of \citetalias{Hviding2025} LRDs among our BLAGN, representing the spectroscopically pure extreme of the selections we compare (Section~\ref{sec:lrd_comparison}).

In \halpha, our LRD fraction is consistent with being flat in each redshift bin. At $3.1<z<4.6$ the \citetalias{Hviding2025} fraction is near zero in the faintest bin, which is below the matched-depth \halpha\ floor (Section~\ref{sec:z_evolution}). A single source carries about half of the weight. At $4.6<z<7.3$ both selections are flat within the uncertainties, and the three most luminous sources are LRDs in both.

Using point-source magnitudes, the most luminous $M_{5100}$ bin at $4.6<z<7.3$ is LRD-dominated according to both selections. With total photometry, the trend reverses, since the brightest sources in total light are non-LRDs that have luminous hosts. At $4.6<z<7.3$ the \citetalias{Hviding2025} fraction is roughly constant in total $M_{5100}$. At $3.1<z<4.6$ the two selections agree at the bright end but diverge at faint total magnitudes. All eight sources in the faintest total $M_{5100}$ bin are LRDs in our selection, but only two are \citetalias{Hviding2025} LRDs. The other six are compact and moderately red (optical color 0.7--1.3). Two have no PRISM spectrum, preventing \citetalias{Hviding2025} selection, and the four with PRISM spectra fail their V-shaped cut. At low redshift and low luminosity, our inclusive selection therefore adds a population of faint, compact, moderately red BLAGN without a clear V shape.

\subsection{Total-Light Luminosity Functions}
\label{app:total_light_lfs}

\begin{figure*}[h]
    \centering
    \includegraphics[width=0.75\linewidth]{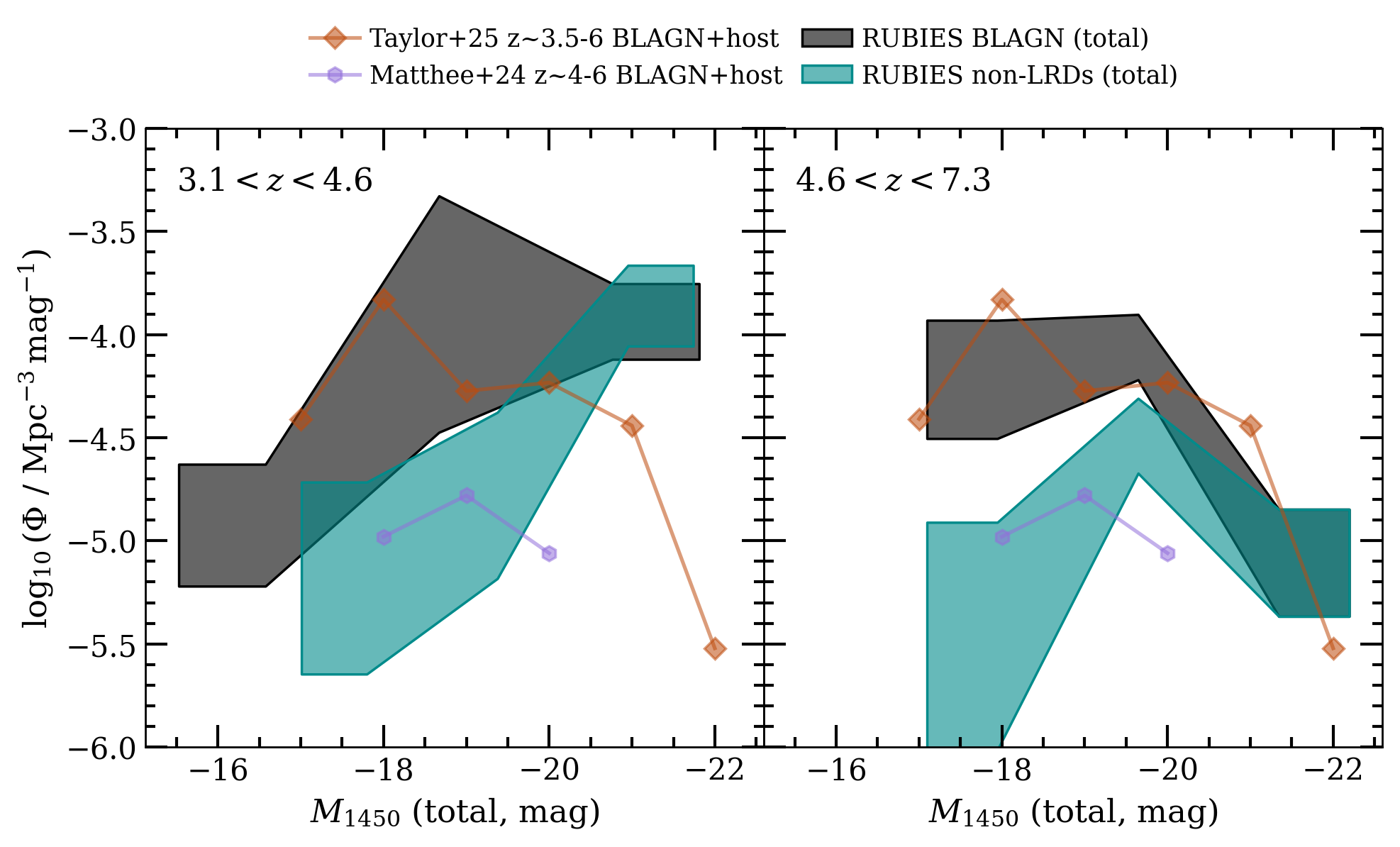}
    \caption{Total-light (host+AGN) UV luminosity functions at $3.1<z<4.6$ (left) and $4.6<z<7.3$ (right) for our BLAGN sample (black) and the non-LRD subsample (teal), binned and completeness-corrected as in Figure~\ref{fig:lfs}. We compare to the BLAGN+host UV LFs of \citet[][$3.5<z<6$]{Taylor2025} and \citet[][$z\sim4$--6]{Matthee2024}, shown in both panels at their own redshifts. \citet{Lin2026} do not publish a UV LF.}
    \label{fig:total_light_lfs}
\end{figure*}

Figure~\ref{fig:total_light_lfs} shows the UV LFs from the total photometry of Appendix~\ref{app:decomposition}, matching the literature approach. Because our bins are $1.3$--$2.1$\,mag wide, we compare each of our bins to the mean of the literature points in that bin. Without decomposition, the brightest bin edge moves $0.5$ ($3.1<z<4.6$) and $3$ ($4.6<z<7.3$)\,mag brighter than in Figure~\ref{fig:lfs}. The bright end is set by non-LRDs with luminous hosts: 12 of the 13 sources in the brightest bin at $3.1<z<4.6$ and all four at $4.6<z<7.3$ are non-LRDs (Section~\ref{sec:disc_quasars}).

Our total-light UV LF is $0.4$\,dex above that of \citet{Taylor2025} in the two brighter bins at $3.1<z<4.6$ and $0.4$\,dex below it in the faintest, and agrees with it to within $0.35$\,dex at $4.6<z<7.3$. At $3.1<z<4.6$ on the magnitude bins of \citet{Taylor2025}, the two LFs agree to within $0.03$\,dex at $-20.5<M_{1450}<-18.5$, and the excess is confined to $-21.5<M_{1450}<-20.5$. The two samples share much of the RUBIES parent sample, and five of the seven sources in that range are also in \citet{Taylor2025}. The excess instead comes from our completeness correction: three UV-bright non-LRDs with faint broad \halpha\ ($\log_{10}L_{\rm H\alpha}/{\rm erg\,s^{-1}}<41.9$) are near our line detection limit and carry $70\%$ of the density in that range. Our LF sits $0.9$--$1.3$\,dex above \citet{Matthee2024} in both redshift bins, consistent with the lower line sensitivity of the slitless sample.

In the optical, the brightest bin edge moves by less than 1\,mag. Our LRDs' total-light optical LF at $4.6<z<7.3$ agrees with the \citet{Ma2026a} and \citet{Kokorev2024} LRD LF to within $0.1$\,dex for $M_{5100}<-20$ and sits $0.5$\,dex above it in our faintest bin. At $3.1<z<4.6$ it is within $0.35$\,dex in the two brighter bins and $1.3$\,dex above in the faintest, but the comparison LF is at $z>4.5$.

\section{Magnitude Limit of the Photometric Sample}
\label{app:mag_limit}

Repeating the analysis with F444W$\,<\,$27 rather than 28 (relevant for the photometric sample, the injection hosts, $C_i(z)$, and the BL sample) moves every luminosity function bin by $\leq0.18$\,dex, except the faintest all-BLAGN bins at $3.1<z<4.6$, which fall by $0.28$--$0.48$\,dex ($\leq0.7\sigma$) because UDS-171824 carries half of the $1/V_{\rm eff}$ weight in the faintest \halpha\ bin. Above the \halpha\ floor, every density in the redshift evolution changes by $\leq0.01$\,dex and the LRD fraction difference stays at $0.9\sigma$.

\section{Recovery and Line Width}
\label{app:fwhm_recovery}

\begin{figure*}
    \centering
    \includegraphics[width=0.85\linewidth]{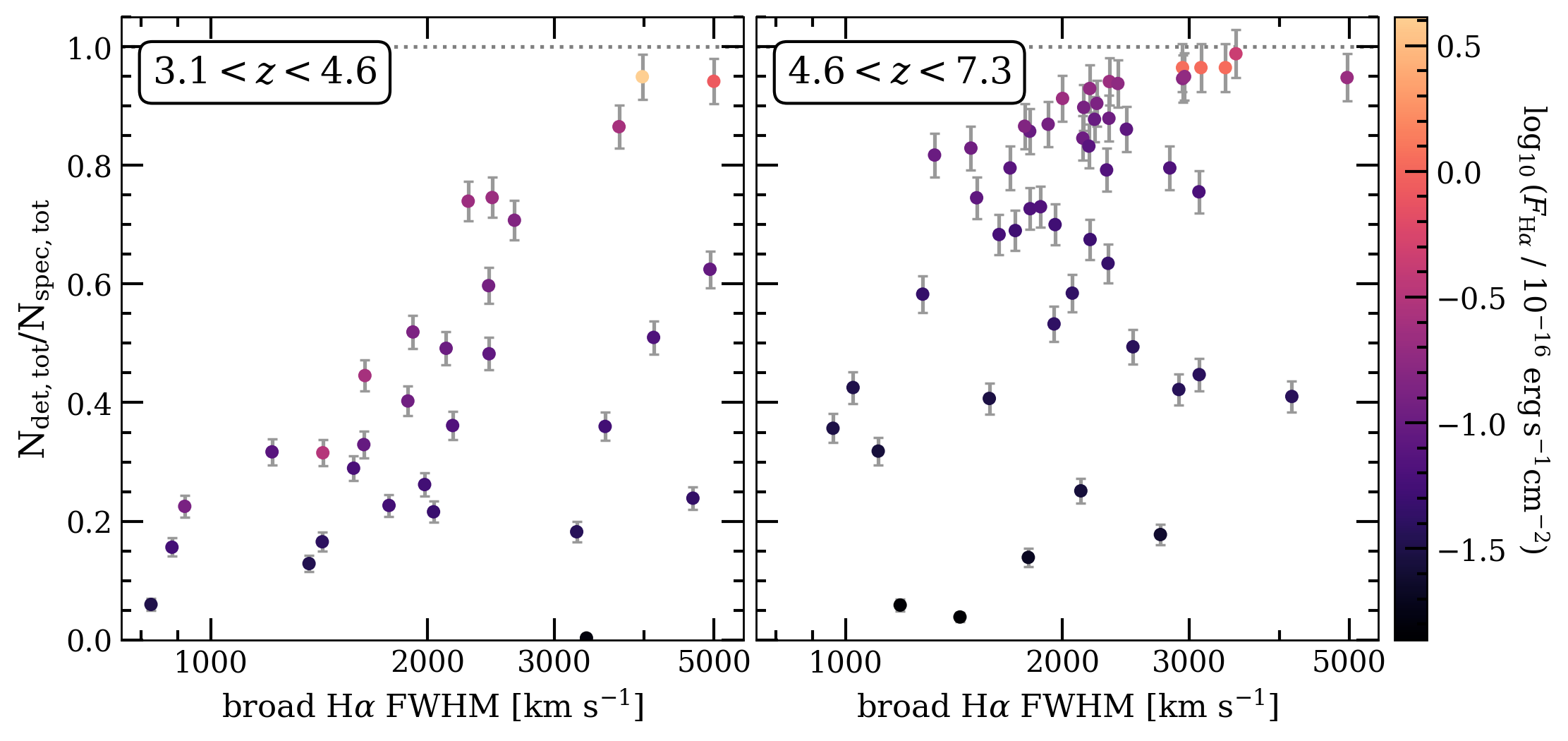}
    \caption{Recovery fraction $N_{\rm det}/N_{\rm spec}$ vs. broad \halpha\ FWHM for each gold BLAGN at $3.1<z<4.6$ (left, 31 sources) and $4.6<z<7.3$ (right, 51 sources). Points are colored by the injected broad \halpha\ flux. Error bars are $\sqrt{N_{\rm det}}/N_{\rm spec}$. The dotted line marks completeness of unity.}
    \label{fig:fwhm_recovery}
\end{figure*}

Each broad component is injected at its own FWHM into the other spectra in its redshift bin, so $V_{\rm eff}$ accounts for any dependence of recovery on line width (Section~\ref{sec:lf_bl_selfunc}). Figure~\ref{fig:fwhm_recovery} shows this dependence for the gold sample. At $4.6<z<7.3$, recovery is nearly determined by flux: the scatter around the recovery--flux relation in Figure~\ref{fig:completeness} (right) is only $0.03$. At $3.1<z<4.6$, recovery also rises with FWHM, and the scatter around the same relation is $0.15$. 
A logistic fit of recovery against flux and FWHM can further quantify this difference. At $3.1<z<4.6$, doubling the FWHM raises recovery by as much as multiplying the flux by $2.1$, while at $4.6<z<7.3$ it is equivalent to a factor of only $1.05$. The narrower broad components at $3.1<z<4.6$ are harder to separate from narrow \halpha\ and \nii~(Section~\ref{sec:sample_cuts}), leading to bias against them in our uncorrected sample, but $V_{\rm eff}$ upweights them accordingly.

\section{Cosmic Variance}
\label{app:cosmic_variance}

Our luminosity function uncertainties do not include a cosmic variance term, but we check the importance of such a term in two ways.
First, we recompute the broad \halpha\ luminosity function separately for EGS and UDS. Each field then has its own area, parent counts, injection and recovery, and targeting fit. We then use the bins of the combined luminosity function. The two fields agree within $1.5\sigma$ in every bin with at least two sources per field. Their integrated densities differ by $0.40$\,dex at $3.1<z<4.6$ (UDS higher, $0.8\sigma$) and by $0.18$\,dex at $4.6<z<7.3$ (EGS higher, $0.6\sigma$). The offset reverses sign between redshift bins, so there is no systematic field offset. 

Because the numbers are small for this test, we also estimate the cosmic variance more directly, as $\sigma_{\rm cv} = b\,\sigma_{\rm DM}$ \citep[e.g.,][]{Moster2011}. Here $\sigma_{\rm DM}$ is the linear-theory rms dark matter fluctuation in the survey volume, and $b$ is the linear bias of the host halos. We compute $\sigma_{\rm DM}$ from the actual EGS and UDS footprints, projected to the comoving distance at the bin center and extended radially over the full redshift bin. We use the \citet{Eisenstein1998} power spectrum, treating the two fields as independent. This gives $\sigma_{\rm DM} = 0.024$ at $3.1<z<4.6$ and $0.015$ at $4.6<z<7.3$. 

The host halo mass is the main uncertainty. We assign halo masses from stellar masses with the \citet{Behroozi2013} stellar-to-halo mass relation and use biases from \citet{Tinker2010}, both computed with \textsc{colossus} \citep{Diemer2018}.
For host stellar masses of $10^{7}$--$10^{10}\,M_\odot$, we find $\sigma_{\rm cv} = 0.05$--$0.10$ at $3.1<z<4.6$ and $0.05$--$0.12$ at $4.6<z<7.3$. These are below the Poisson uncertainty in every \halpha\ luminosity function bin, which is $0.20$--$0.71$. Adding $\sigma_{\rm cv}$ in quadrature would inflate our errors by at most $17\%$. Cosmic variance would only become comparable to Poisson noise if the typical host had $M_\star \gtrsim 10^{10.4}\,M_\odot$ at $z>4.6$. We consider such massive hosts unlikely for the bulk of the sample (see Paper II).
We therefore neglect cosmic variance but note that it may be relevant for the most luminous sources if they live in massive halos.

\section{Robustness of the Targeting Probabilities}
\label{app:targeting}

Our targeting probabilities (Section~\ref{sec:lf_rubies_selfunc}) are empirical rates, measured in each catalog and priority from which parent-catalog sources received a spectrum. We consider this the best description of the RUBIES targeting, but we also try several alternatives to test how robust our results are to this choice. We vary the model in four ways: how sources are grouped into priorities, perturbations to the rates of the highest- and lowest-probability sources, the survey geometry, and the definition of a targeted source. Each variant changes only $p_{{\rm targ},i}$, while the BL recovery term is held fixed. We recompute the luminosity functions, the LRD fractions, and the redshift evolution above the \halpha\ floor, which we hold at $\log_{10}(L_{\rm H\alpha}/{\rm erg\,s^{-1}})=42.33$ (Appendix~\ref{app:ha_floor}). 

\subsection{Priority Grouping}
\label{app:targeting_grouping}

Our fiducial approach groups sources by catalog and priority, so that each census source is in a weight bin based on the integer part of $W$. Pooling each priority over the three catalogs, rather than measuring it in the catalog each source was targeted from, changes every luminosity function bin by $\leq0.12$\,dex. Within each census priority, RUBIES ranked sources by their fractional $W$ \citep{deGraaff2025}. Splitting each census priority into steps of 0.33 in $W$ changes every bin by $\leq0.09$\,dex ($\leq0.25\sigma$). 
To compare the groupings directly, we measure the rates from a random four-fifths of the parent sources and check how well they predict which of the remaining fifth received a spectrum. Each of these changes degrades our predictions compared to the fiducial approach. 

Instead, using coarse 1-mag cells in F444W and F150W$-$F444W color yields the largest differences. They raise the brightest \halpha\ bin at $3.1<z<4.6$, which has two sources, by $0.53$\,dex ($2.2\sigma$), and the $4.6<z<7.3$ non-LRD luminosity functions by up to $0.31$\,dex ($1.4\sigma$). Because these cells mix priorities, they lower the mean $p_{\rm targ}$ of our LRDs at $3.1<z<4.6$ from $0.55$ to $0.36$, and that of our non-LRDs at $4.6<z<7.3$ from $0.42$ to $0.34$. Above the \halpha\ floor, the LRD fractions therefore move in opposite directions, to $0.45$ and $0.47$ in our two redshift bins. However, even in this variant, the LRD fraction is constant with redshift.

\subsection{The Highest and Lowest Targeting Probabilities}
\label{app:targeting_extremes}

RUBIES allocated shutters deterministically for a given pointing \citep{deGraaff2025}, so the highest-priority sources might be expected to have $p_{\rm targ}\approx1$. The measured rates are below this: 0.89 and 1.0 for Priority 0 and 0.69 and 0.51 for Priority 1 in our two redshift bins. This is because each source could be observed only from the pointings and dither positions in which it fell on a usable shutter. Setting Priority 0 to $p_{\rm targ}=1$, or measuring it per catalog, has no effect, since it contains only nine sources per bin and our BL sources include only three of them. Setting both Priorities 0 and 1 to $p_{\rm targ}=1$ is an extreme bound, since it clearly contradicts the measured Priority 1 rate. It moves 32 sources, 22 of them at $4.6<z<7.3$, and lowers the $4.6<z<7.3$ luminosity functions by $\leq0.20$\,dex ($\leq1.0\sigma$). The $4.6<z<7.3$ LRD fraction above the floor falls from $0.56$ to $0.52$.

At the other extreme, the low-weight census sources have small targeting rates, so they carry large $1/V_{\rm eff}$ weights. Seventeen of our BL sources at $3.1<z<4.6$ and two at $4.6<z<7.3$ have $p_{\rm targ}<0.3$. Scaling all of their rates by $\pm30\%$ changes the luminosity functions by $\leq0.06$\,dex ($\leq0.35\sigma$), and drawing an independent random factor for each source within $\pm30\%$ changes them by $\leq0.11$\,dex. Thus, even large, unjustified changes to $p_{\rm targ}$ do not significantly move the resulting population numbers.

\subsection{Survey Geometry}
\label{app:targeting_geometry}

Our denominator counts every parent source in the RUBIES footprint, but only some of these sources fell on an openable shutter. If we instead measure the rates using only sources in valid shutters, the luminosity functions rise by $\leq0.19$\,dex ($\leq0.8\sigma$). This rise is driven by high-priority sources disproportionately landing in valid shutters. We do not adopt this alternative, because \citet{deGraaff2025} chose the pointings to maximize the number of high-priority sources. Valid shutters are therefore not a representative sample of the sky, and restricting the denominator to them would build this biased preference into our number densities.

The related concern is that the same preference could place the pointings on overdensities. We test this by comparing the surface density of parent sources inside and outside the footprint, normalized by sources at $z_{\rm phot}<2$ and measured in $3.5'$ cells. Inside the footprint, the density in our redshift bins is higher by only $0.020\pm0.009$\,dex at $3.1<z<4.6$ and $0.019\pm0.011$\,dex at $4.6<z<7.3$. The excess is larger for the high-priority classes: $0.07\pm0.04$\,dex for red sources at $3.1<z<4.6$ and $0.12\pm0.03$\,dex for high-redshift candidates at $4.6<z<7.3$. Dividing each source's weight by the overdensity of its class changes the luminosity functions by $\leq0.08$\,dex ($\leq0.3\sigma$).

\subsection{Redshift Success}
\label{app:targeting_zsuccess}

We count a parent source as targeted if it has a spectrum with a robust (grade 3) redshift, so $p_{\rm targ}$ implicitly includes each priority's average redshift success. Counting all observed sources without a robust redshift as targeted, including spectra that were never graded, is an upper bound, which applies if a BLAGN with a spectrum always gets a robust redshift. 
It raises $p_{\rm targ}$ by a median of $0.18$\,dex at $3.1<z<4.6$ and $0.07$\,dex at $4.6<z<7.3$, and lowers the faintest $3.1<z<4.6$ \halpha\ bin by $0.40$\,dex ($0.9\sigma$; Appendix~\ref{app:mag_limit}). 

In summary, every variant except the coarse color--magnitude cells, which ignore the priority classes, changes every luminosity function bin by $\leq1\sigma$. Across all variants, the LRD fraction above the floor is $0.34$--$0.45$ at $3.1<z<4.6$ and $0.47$--$0.59$ at $4.6<z<7.3$. Their difference is never significant, and the volume-averaged fraction is $0.46$--$0.54$, compared to $0.51\pm0.09$.

\bibliography{papers.bib}
\bibliographystyle{aasjournal}

\end{document}